\documentclass[11pt]{article}
\usepackage[a4paper,margin=2.4cm]{geometry}
\usepackage[T1]{fontenc}
\usepackage{amsmath}
\usepackage{newtxtext,newtxmath}
\usepackage{bm}
\usepackage{graphicx,booktabs,array,multirow}
\usepackage{xcolor}
\usepackage[font=small,labelfont=bf,labelsep=period,justification=justified]{caption}
\usepackage{subcaption}
\usepackage{tikz}
\usepackage{quantikz}
\usepackage[numbers,sort&compress,super]{natbib}
\usepackage{xr-hyper}
\usepackage[colorlinks=true,linkcolor=black,citecolor=black,urlcolor=black]{hyperref}
\usepackage{microtype}
\newcommand{\Tr}{\operatorname{Tr}}

\providecommand{\Re}{\operatorname{Re}}
\providecommand{\Im}{\operatorname{Im}}
\renewcommand{\Re}{\operatorname{Re}}
\renewcommand{\Im}{\operatorname{Im}}
\hypersetup{pdfauthor={Yucel Yildirim},pdfcreator={pdfLaTeX},pdfproducer={pdfTeX}}

\usepackage{longtable,placeins}



\hypersetup{pdftitle={Which errors matter: recovering and certifying spin-orbit multiplets from quantum-selected spaces}}
\title{\Large\bfseries Which errors matter: recovering and certifying spin--orbit multiplets from quantum-selected spaces}
\author{Y\"ucel Y\i ld\i r\i m\\[2pt]
\small Department of Mechanical Engineering, Faculty of Engineering and Natural Sciences,\\
\small Istanbul Bilgi University, Ey\"upsultan 34060, Istanbul, T\"urkiye\\
\small \texttt{yucel.yildirim@bilgi.edu.tr}}
\date{}
\begin{document}
\maketitle

\begin{abstract}\noindent
A spin--orbit excitation carries two energy scales: where the multiplet sits, and how it splits. We show that these scales respond differently to the choice of a selected configuration space, and that the difference decides what quantum-selected configuration interaction can deliver. Using 196,608 occupation measurements from a thirty-qubit circuit on IBM Kingston, source-matched relativistic Hamiltonians for LiIrF$_6$ with up to 145,422,675 determinants, and local $d^4$ and $d^5$ operators of eight related iridium, osmium and ruthenium compounds, including the oxide Ba$_2$YIrO$_6$, we find that a selected space can improve the excitation centroid while distorting the splitting by tens of millielectronvolts. The mechanism is the anisotropic part of the omitted-space correction, which we use to predict the sign of the splitting error in all nine eligible test operators. Complete occupation blocks with a multi-state second-order correction, or a fixed full-space continuation, recover centroid, splitting and pair-defect targets of 0.01, 0.01 and 0.001~meV. Candidate-specific eigenvalue intervals with verified root counts then certify these differences for stored bromide matrices, whereas a residual-norm test applied to the selected spaces is too weak by more than two orders of magnitude. Complete-active-space parents and magnetic response calculations separate the remaining numerical, representation and model errors.
\end{abstract}

\section*{Introduction}
In sampled configuration spaces of about 820,000 determinants, one of five seeds from a repaired natural-orbital proposal gives the LiIrF$_6$ triplet splitting with the wrong sign, and all five seeds from a tempered proposal do, although every projected solve has converged to $10^{-7}E_h$. Where a spin--orbit excitation lies and how it splits are different measurements, and they are also different calculations. The position of the multiplet records the cost of promoting a local electronic state, while its internal structure records weaker crystal fields, correlation and symmetry breaking. A method that moves all excited levels by nearly the same amount misplaces the excitation but preserves the splitting; a method that lowers one level more than its neighbours does the opposite. The distinction becomes practical as soon as the working Hilbert space is chosen from a finite set of measured electronic occupations.

Quantum-selected configuration interaction~\cite{Kanno2023} and sample-based quantum diagonalization~\cite{Robledo2025} divide the work in an attractive way: a quantum processor proposes configurations, and a classical computer diagonalizes the Hamiltonian in the space they span. Measurement gives direct access to occupation probabilities, and the projected solve keeps the molecular or material Hamiltonian intact. What the result is worth still depends on which configurations are present, how the omitted ones act on the target states, and how much classical work the reconstruction needs. Selected configuration interaction has addressed these questions for fifty years through perturbative estimates and importance selection~\cite{Huron1973,Holmes2016,Sharma2017,Tubman2016,Garniron2019}. Quantum sampling changes where the proposal comes from; it does not remove the need for a controlled truncation.

Recent work has extended quantum-selected methods to excited states~\cite{Barison2025}, building on classical selected-CI excited-state benchmarks~\cite{Holmes2017Excited,Loos2018}, examined their sampling requirements~\cite{Reinholdt2025}, combined sampled spaces with perturbative recovery~\cite{Weaving2025Compact}, and computed band gaps of periodic materials~\cite{Duriez2026BandGaps}. Observable-directed selection~\cite{Reinholdt2025LR}, balanced-state optimization~\cite{Dash2021Balanced} and active acquisition~\cite{Miura2026Active} all use information beyond a ground-state energy. Relativistic quantum-selected calculations of energies and dipoles have been demonstrated on hardware~\cite{Sahoo2026RelativisticQSCI}, and spin--orbit selected CI with quasi-degenerate corrections is established classically~\cite{Lang2025SpinICE}. The question we address is the reliability of fine differences inside a relativistic multiplet: how they depend on the selection rule, what it costs to recover them, and when a stopping decision can be verified rather than trusted.

Two recent preprints sharpen the sampling comparison. Gaberle and Jattana test exact-state configurations in Heisenberg and Hubbard models and find model-dependent exponential configuration requirements~\cite{GaberleJattana2026}. Van Rossum and co-workers show why the classical diagonalization dimension must be controlled and examine orbital-basis sampling at fixed resources~\cite{vanRossum2026}. Here the additional target is the internal structure of a relativistic multiplet: the traceless omitted-space correction separates fine-splitting errors from common energy shifts, and independently verified candidate intervals test what a recovered spectrum supports. These are complementary questions, rather than a general claim that sampling limitations are new.

The $d^4$ configuration makes the question concrete. Strong spin--orbit coupling produces a $J=0$ singlet and a low-lying triplet~\cite{Khaliullin2013,JackeliKhaliullin2009}, the $d^4$ counterpart of the $J_{\rm eff}=1/2$ state of $d^5$ iridates~\cite{Kim2008Sr2IrO4}, and a noncubic environment separates an axial state from a transverse pair. Resonant inelastic x-ray scattering on osmium and iridium halides resolves structure far below the excitation energy itself~\cite{Warzanowski2023,ReigIPlessis2020IrHalides,Ament2011}. In a $d^5$ ion the corresponding structure is a ground Kramers doublet and an excited quartet whose splitting and transition weights are separately observable. These systems therefore test both near-degenerate state balance and the step from numerical energies to a physical response.

\begin{figure}[t]\centering
\includegraphics[width=\textwidth]{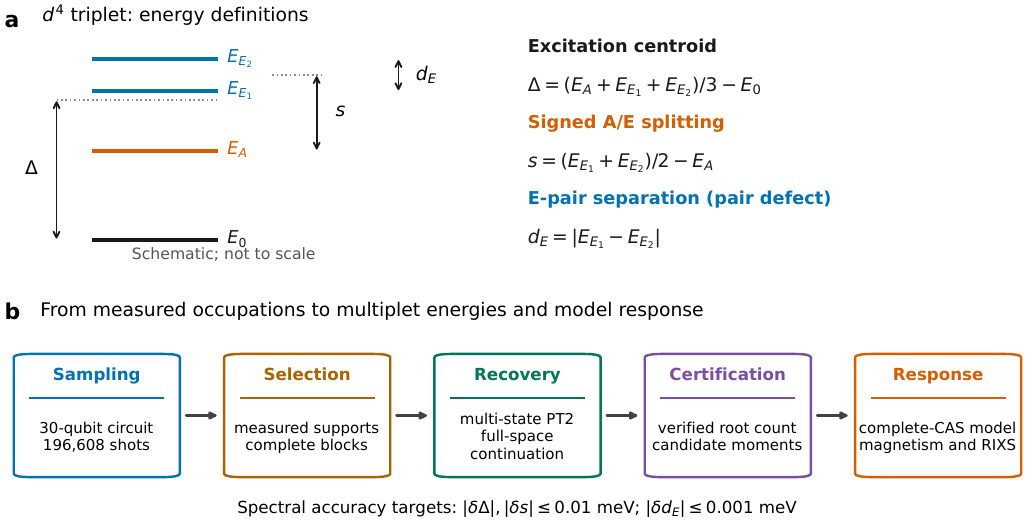}
\caption{\textbf{Energy differences and the route from measurement to certified multiplets.} \textbf{a}, The excitation centroid $\Delta$ locates the $d^4$ triplet. The signed $A/E$ splitting $s$ and the nonnegative $E$-pair separation $d_E=|E_{E_1}-E_{E_2}|$ describe its internal structure. The latter is the pair defect: it vanishes for an exactly degenerate $E$ pair. Levels are schematic and not to scale. \textbf{b}, The five stages connect measured occupations to selection, recovery and numerical certification, followed by a separate calculation of model response. Spectral reconstruction is assessed against the three stated accuracy targets; response calculations additionally test the physical model.}\label{fig:concept}
\end{figure}

We use LiIrF$_6$ to connect a measured sampling circuit to an explicit electronic Hamiltonian, and then test transfer on local $d^4$ and $d^5$ operators of eight related compounds, including the oxide Ba$_2$YIrO$_6$. The Li hierarchy keeps the same orbital and integral sources at twenty, twenty-six and thirty spin orbitals, which allows sampled supports, complete occupation blocks, perturbative corrections and full-space enrichment to be compared on one footing (Fig.~\ref{fig:concept}). Two further questions are kept separate: when a numerical approximation can certify its own fine-energy accuracy, and what numerical accuracy implies for a material spectrum. The companion studies of the same fluoride family provide the material context~\cite{YildirimMaterial1,YildirimMaterial2}.

\section*{Results}
\subsection*{A source-matched benchmark and the measured occupations}
The largest LiIrF$_6$ model has fourteen electrons in fifteen spatial orbitals: five ligand $\sigma$, five Ir $5d$ and five correlating $5d'$. One- and two-electron integrals and atomic mean-field spin--orbit terms~\cite{Hess1996} come from a single OpenMolcas calculation~\cite{Galvan2019}, and the Hamiltonian keeps every allowed spin-projection sector at fixed electron number, so the determinant dimensions are $\binom{2L}{14}$ for $L=10,13,15$ rather than those of a single $(N_\alpha,N_\beta)$ sector. We denote the 20-, 26- and 30-spin-orbital spaces by S20, S26 and S30. For the first triplet we define
\begin{equation}
\Delta=\frac{E_A+E_{E_1}+E_{E_2}}3-E_0,\qquad s=\frac{E_{E_1}+E_{E_2}}2-E_A,\qquad d_E=|E_{E_1}-E_{E_2}| ,
\label{eq:observables}
\end{equation}
with the axial state assigned by spin-transition strength in the declared local frame. For $d^5$ operators the excited-quartet centroid, the ordered two-doublet separation and the Kramers-pair defects play the same roles. Throughout we require simultaneous absolute errors of at most 0.01, 0.01 and 0.001~meV.

\begin{table}[b]\centering\small
\caption{\textbf{LiIrF$_6$ reference hierarchy from one orbital and integral source.} Energies in meV. The S30 reference has a largest independently tested residual of $2.84\times10^{-8}E_h$, and an independent restart reproduces its excitation spectrum to $8\times10^{-7}$~meV.}\label{tab:reference}
\begin{tabular}{lrrrr}\toprule
Spin orbitals & Determinants & $\Delta$ & $s$ & $d_E$\\\midrule
20&38,760&527.70077&5.77016&0.00034\\
26&9,657,700&516.09423&3.20420&0.00035\\
30&145,422,675&521.64333&3.11634&0.00035\\\bottomrule
\end{tabular}
\end{table}

The hierarchy itself already separates the two scales (Table~\ref{tab:reference}). Adding the first correlating orbitals changes the centroid by $-11.61$~meV, or 2.20\%, and the splitting by $-2.566$~meV, or 44.5\%. Completing the fifteen-orbital space then raises the centroid by 5.549~meV while reducing the splitting by 0.088~meV. The same source sequence therefore moves the position and the internal structure of the multiplet by very different relative amounts. Errors quoted below are differences from these independently repeated numerical references, not certified intervals; the formal certificates of the later section apply to the separately specified bromide matrices.

In particular, the S30 conservative pair-spacing residual sum is 0.001333~meV, above the 0.001~meV target. Restart agreement establishes numerical repeatability, not a rigorous enclosure at that tolerance. Table~\ref{tab:scope-summary} separates these endpoints.

\begin{table}[tbp]\centering\small
\caption{Scope of recovery and certification. Dimensions refer to the complete represented determinant matrix, not the selected support. All eigenvalue calculations are classical; the measured thirty-qubit proposal enters the LiIrF$_6$ recovery branch.}\label{tab:scope-summary}
\begin{tabular}{lll}\toprule
Operator and dimension & Input and task & Numerical endpoint\\\midrule
\parbox[t]{.27\linewidth}{LiIrF$_6$ VTZP\\38,760 / 9,657,700 /\\145,422,675}
&\parbox[t]{.28\linewidth}{Measured and classical proposals; selected-space and full-space recovery}
&\parbox[t]{.32\linewidth}{Agreement of $\Delta,s,d_E$ with repeated numerical references; residual diagnostics, not formal intervals}\\[7pt]
\parbox[t]{.27\linewidth}{Four family operators\\38,760 ($d^4$),\\15,504 ($d^5$)}
&\parbox[t]{.28\linewidth}{Classical sampled/unsampled controls and enrichment}
&\parbox[t]{.32\linewidth}{Matched within-operator spectral and projector comparisons}\\[7pt]
\parbox[t]{.27\linewidth}{K$_2$OsBr$_6$: 38,760\\K$_2$IrBr$_6$: 15,504}
&\parbox[t]{.28\linewidth}{Stored classical candidates, matrix moments and verified root counts}
&\parbox[t]{.32\linewidth}{Finite-matrix eigenvalue-derived enclosures under the stated arithmetic assumptions}\\\bottomrule
\end{tabular}\end{table}

The quantum input is a thirty-qubit local unitary cluster Jastrow circuit~\cite{Motta2023}. Jordan--Wigner occupations~\cite{JordanWigner1928} fill separate spin registers, orbital rotations use Givens networks~\cite{Kivlichan2018}, and a local Jastrow phase layer is interleaved between them. The circuit ran on IBM Kingston, a processor of the class used for utility-scale experiments~\cite{Kim2023Utility}, with 782 CZ gates at compiled depth 577 and 196,608 shots, using 61 seconds of quantum processor time. Its amplitudes came from a spin-free UHF/UCCSD preparation whose coupled-cluster iteration had not converged, so we treat it as a fixed experimental proposal and use separate classical proposals to ask whether a better preparation changes the outcome. The relativistic Hamiltonian enters only in the classical diagonalization that follows. Supplementary Figs.~\ref{SI-fig:lucj}--\ref{SI-fig:isa} give the logical construction, executed coupling graph and native-gate excerpt, with the full terminal measurement map in Supplementary Table~\ref{SI-tab:mapping}.

\begin{figure}[t]\centering
\includegraphics[width=\textwidth]{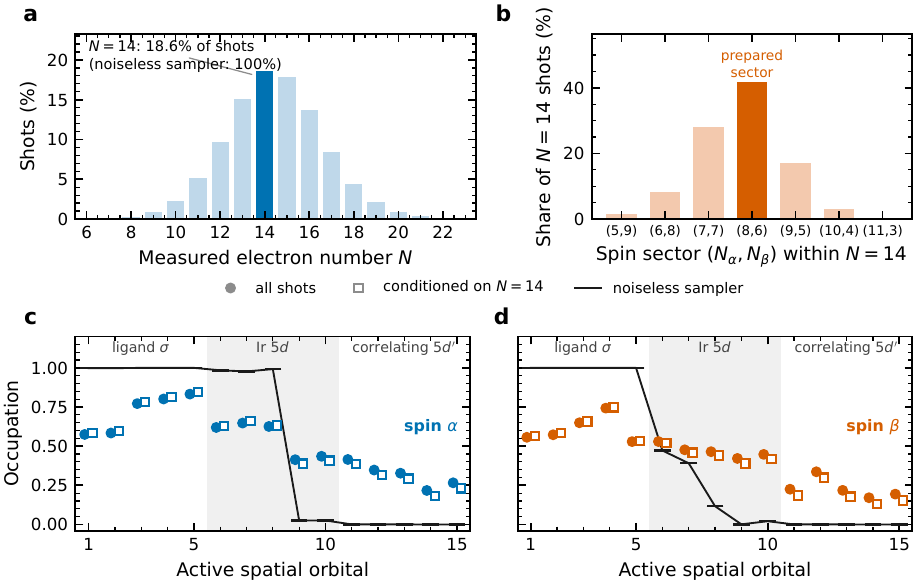}
\caption{\textbf{Directly measured occupations from the thirty-qubit circuit.} \textbf{a}, Distribution of the measured electron number over all 196,608 shots, with the intended $N=14$ sector highlighted; a noiseless simulation of the same sampler conserves $N=14$ exactly. \textbf{b}, Spin sectors within the $N=14$ shots; the prepared sector $(8,6)$ holds 15,270 of them. \textbf{c},~\textbf{d}, Orbital occupations for spin $\alpha$ and spin $\beta$, from all shots (filled), conditioned on $N=14$ (open) and from the noiseless sampler (line). Shading marks the Ir $5d$ orbitals. Pointwise Wilson 95\% intervals are smaller than the markers and are listed in the source data; no readout inversion is used.}\label{fig:hardware}
\end{figure}

Because the device measures occupations directly, $n_{p\sigma}=(1-Z_{p\sigma})/2$ and $N=\sum_{p\sigma}n_{p\sigma}$ are available without reconstruction (Fig.~\ref{fig:hardware}). The $N=14$ sector holds 36,577 of the shots, 18.6040\% with a pointwise Wilson interval~\cite{Wilson1927} of 18.4326--18.7766\%, and only 15,270 shots have the intended $(8,6)$ spin sectors. The measured mean $\langle N\rangle=14.41060$ sits close to fourteen with variance 4.88776. Conditioning on $N=14$ changes the orbital occupations as well as the accepted fraction: the mean absolute difference from a noiseless simulation of the same circuit falls from 0.30976 to 0.28788. Requiring both $N=14$ and no occupation in the correlating window retains 3,633 shots, 1.8478\% of the total. These are the quantum observables of this study; everything below is a classical eigenvalue problem in a space selected or initialized from them.

\subsection*{Fine structure follows the anisotropic part of the omitted-space correction}
Let $P$ be a retained configuration space, $Q=I-P$ and $R=QHP$. Eliminating $Q$ gives an energy-dependent correction that splits into a scalar and a traceless piece,
\begin{equation}
K(E)=-R^\dagger(QHQ-E)^{-1}R=c(E)I+K_0(E),\qquad \Tr K_0(E)=0 .
\label{eq:schur}
\end{equation}
Inside an isolated target manifold the scalar part moves the mean energy and the traceless part changes the internal structure, while the centroid also feels the ground-state correction. A scalar energy proxy therefore need not rank supports by their fine-structure accuracy. The variational principle does not rescue the situation: writing the error of level $n$ as $\varepsilon_n$,
\begin{equation}
\delta\Delta=\frac{\varepsilon_A+\varepsilon_{E_1}+\varepsilon_{E_2}}3-\varepsilon_0,\qquad
\delta s=\frac{\varepsilon_{E_1}+\varepsilon_{E_2}}2-\varepsilon_A ,
\end{equation}
so every level can improve monotonically under nested enlargement while these differences change sign. A small projected residual proves that the restricted solve has converged and says nothing about the omitted correction. Supplementary Fig.~\ref{SI-fig:trace-shape} gives an exactly solvable four-state realization of this distinction.

The effect is large in practice. Pooling spin strings by electron count and combining them into determinant products, three noiseless proposals (the fixed preparation, a repaired natural-orbital preparation and a tempered ensemble) use 192,512 samples per seed and five seeds. All 180 projected solves meet a $10^{-7}E_h$ residual threshold, and tempering raises the median number of distinct sampled strings from 123 to 1,179. At the largest repaired spaces, about 820,000 determinants, the median splitting error is still 1.345~meV with a 0.870--4.219~meV range across seeds; pair defects reach 13.3~meV and one seed has the wrong splitting sign. The tempered proposal has a median splitting error near 65~meV, with the wrong sign in all five seeds. More configurations do not lower the four target states evenly (Fig.~\ref{fig:recovery}a--c).

Sampling the exact states removes preparation error from the comparison and does not remove the imbalance. For the S26 operator, balanced Born samples drawn from the four exact low states generate the same selected arrays as their circuit counterparts at 119,996 and 239,996 determinants, and none of the exact-state arms reaches the three targets through 240k. At the 15k and 30k rungs the median balanced-proposal splitting errors, 0.983 and 0.257~meV, are larger than the 0.499 and 0.116~meV of a control that uses no samples at all. A five-operator extension gives direct examples of opposite trends: for K$_2$IrF$_6$ balanced Born proposals reduce the first-rung centroid error from 20.80517 to 3.94381~meV while increasing the splitting error from 1.56110 to 10.95870~meV, and K$_2$IrCl$_6$ moves from 34.18248 to 8.97121~meV in the centroid and from 0.00012509 to 3.01660~meV in the splitting.

A second limit concerns what any refinement can reach. If an invariant projector $\Pi$ satisfies $\Pi X_0=0$, then $\Pi H^jX_0=0$ for every $j\ge0$, so a residual or Krylov expansion confined to those vectors cannot recover the missing sector. Supplementary Note~\ref{SI-sec:counterexamples} gives a four-level example with zero selected residuals that misses the true first excitation. This leaves room for state preparation that changes sector coverage, which is the property future proposals should be judged on.

\subsection*{Balanced recovery in the LiIrF$_6$ hierarchy}
We address the imbalance by adding complete occupation blocks instead of isolated determinants. Each block holds all spin assignments with specified electron counts in declared near-degenerate orbital groups; ground-state and triplet residual scores receive equal total weight, and whole blocks are ranked under fixed dimension ceilings. The construction is invariant under orbital rotations inside each group, and whether those groups realize the full point-group symmetry is a property of the source operator rather than of the selector.

The five sampled starts contain 4,674--4,874 determinants and begin with different errors, but by 119,996 determinants their selected arrays are identical, and an unsampled start reaches the same support by 479,999. The ladder also shows why all three observables are needed: the splitting can improve and then worsen while the ground energy decreases monotonically (Supplementary Table~\ref{SI-tab:ladder}). At 719,998 determinants, 7.46\% of the full S26 space, all three variational targets are met.

The variational errors $(\delta\Delta,\delta s,\delta d_E)$ are $(-0.004287,+0.007720,+0.000411)$~meV. The smaller matrix-PT2 errors, approximately $(-7.76\times10^{-5},-1.72\times10^{-4},-1.14\times10^{-4})$~meV, are corrected estimates; they are neither variational eigenvalues nor rigorous enclosures.

\begin{figure}[t]\centering
\includegraphics[width=\textwidth]{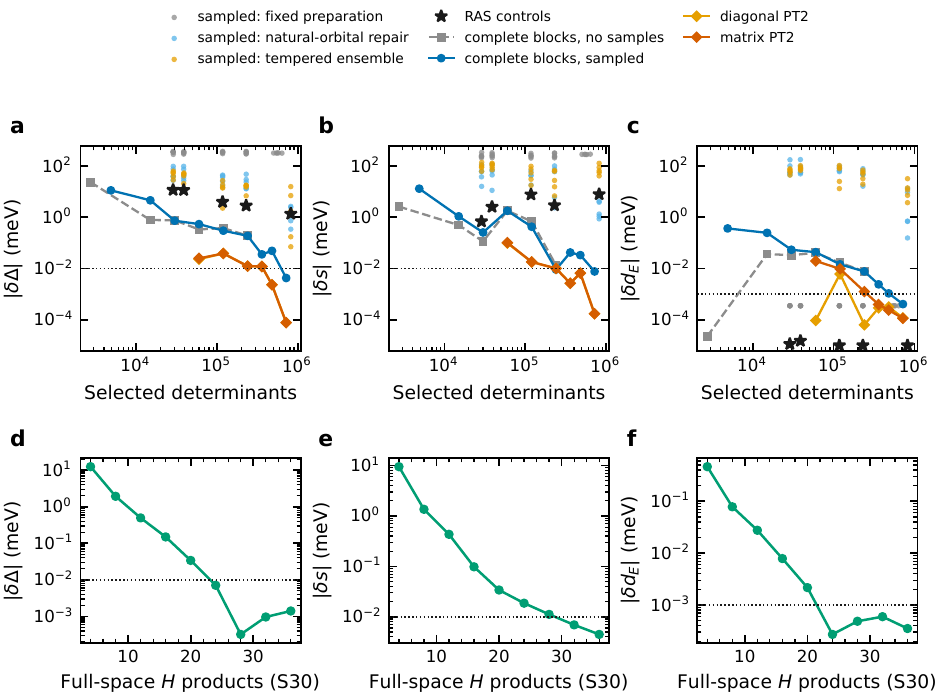}
\caption{\textbf{Observable-specific recovery at a fixed electronic Hamiltonian.} \textbf{a}--\textbf{c}, Centroid, splitting and pair-defect errors for the S26 operator against the number of selected determinants: single-excitation-expanded Cartesian sampled spaces from three proposals (five seeds each), restricted-active-space controls, complete-block selection with and without samples, and the two second-order corrections. Supplementary Fig.~\ref{SI-fig:accuracy-detail} gives the larger-format three-panel comparison. Dotted lines are the targets of Eq.~\eqref{eq:observables}; values below $10^{-5}$~meV are drawn at that floor. \textbf{d}--\textbf{f}, Fixed eight-step full-space continuation from the measured-sample-derived S30 candidate, against native Hamiltonian products. Selected determinants and dense Ritz vectors are different resources and are plotted separately.}\label{fig:recovery}
\end{figure}

A twelve-root Hermitian second-order correction resolves most of the remaining differential error. Its diagonal is the Epstein--Nesbet estimate~\cite{Epstein1926,Nesbet1955}, and diagonalizing the full matrix includes couplings among the retained roots and rotates their assignments consistently. At the largest rung the matrix correction gives $\delta\Delta=-7.76\times10^{-5}$~meV, $\delta s=-1.72\times10^{-4}$~meV and $\delta d_E=-1.14\times10^{-4}$~meV, against a reference splitting of 3.2042045754~meV. At 239,996 determinants the same estimator gives 0.0124, 0.0102 and 0.0013~meV, just outside the three limits, so Fig.~\ref{fig:recovery} shows the full nonmonotonic approach rather than the final point alone.

Two further controls separate representability from practical selection at twenty spin orbitals. A reference-assisted projector score retains the same known four-state span with 31,472 direct determinants, 18.8\% fewer than the full space, with centroid and splitting errors of 0.001475 and 0.000453~meV; because exact vectors enter the selection, this measures only whether a compact accurate space exists. In a reference-independent comparison, minimax and trace residual scores both first meet all three targets at 36,000 determinants, using 2,750 and 2,733 full Hamiltonian products. The minimax rule improves two final errors but has the larger pair-defect error and work count, and its expansion from 2,730 to 6,000 determinants reduces the residual norm from 0.197175 to $0.083822E_h$ while increasing the pair-defect error from $7.62\times10^{-6}$ to 3.16467~meV. A compact accurate space exists; the practical selector does not find it more cheaply than its comparator.

\subsection*{Recovering the thirty-qubit candidate}
With the full S30 reference available we can reconstruct directly from the measured occupations without changing the electronic model. Frequency thresholds of at least fifteen or ten occurrences retain 81 or 174 measured configurations, and spin completion yields 3,510 or 14,386 determinants. Their converged solves give splitting errors near $+82.4$ and $+86.0$~meV, centroid errors of $-10.0$ and $-16.1$~meV, and pair defects of 64.7 and 32.0~meV. These are properties of the selected spaces, not failures of the diagonalization.

A residual-refined intermediate with 216,698 determinants reduces the second splitting error from 85.9537 to 9.500685~meV. Eight fixed four-root full-space expansion steps then reach the original targets, with $\delta\Delta=+0.001406$, $\delta s=+0.004478$ and $\delta d_E=+0.000352$~meV (Fig.~\ref{fig:recovery}d--f). The step count was fixed before scoring against the reference, and no interaction parameter was adjusted. The resource distinction matters: the final Ritz basis holds 36 contracted vectors of 145,422,675 components each, so storing the vectors and their Hamiltonian images takes 167.53~GB for 36 full-Hamiltonian applications, and the remaining full eigenvector residual of about $3.71\times10^{-4}E_h$ is a different endpoint from the recovered energy differences.

A separate shell-completion route also reaches the three targets after full-space refinement. Its 675,630-determinant initial support turns out to be exactly the classical RAS(4,1) set of at most four ligand holes and one correlating particle, with byte-identical determinant arrays on independent enumeration. We recognized this equality after constructing the measured-sample support; it identifies the part of that route supplied by shell coverage and gives a classical comparator for it.

\subsection*{Different supports, nearly identical manifolds}
Transfer beyond the LiIrF$_6$ hierarchy is tested on four operators: Ba$_2$YIrO$_6$ and K$_2$RuCl$_6$ supply $d^4$ problems with 38,760 determinants, K$_2$IrF$_6$ and K$_2$IrCl$_6$~\cite{Khan2019IrCl} $d^5$ problems with 15,504. Each has five balanced-manifold starts, five ground-manifold starts and an unsampled control. All 44 final trajectories meet the joint targets, with largest absolute errors of 0.00217, 0.00331 and 0.00023~meV, first passing at 36,046 and 14,418 determinants, about 93\% of the full spaces.

The determinant lists nevertheless stay different. Between-seed Jaccard distances are only 0.0034--0.0325 times the median distance of a dimension-matched random-growth null, and a second null that grows complete spatial-occupation blocks gives nearly the same ratios. To find out what the unequal supports mean physically we compare complete low-energy manifolds rather than individual vectors: for orthonormal state matrices $U,V$ the principal angles satisfy $\cos\theta_i=\sigma_i(U^\dagger V)$~\cite{BjorckGolub1973}, and we use the projector distance $d_2=\max_i\sin\theta_i$ together with the mean overlap $r^{-1}\Tr(UU^\dagger VV^\dagger)$. Grouping whole ground and excited manifolds avoids attaching significance to phases or rotations inside a degenerate group.

\begin{figure}[t]\centering
\includegraphics[width=\textwidth]{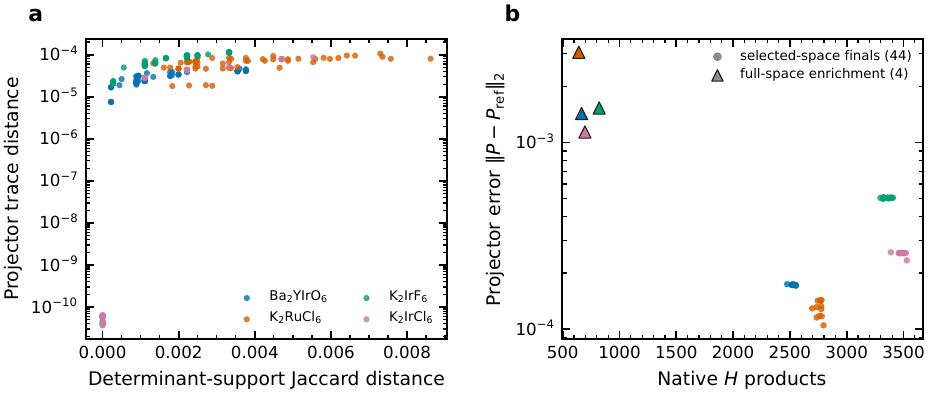}
\caption{\textbf{Unequal supports recover quantitatively close low-energy manifolds.} \textbf{a}, Determinant-support Jaccard distance against the trace distance between normalized low-manifold projectors, for all 220 within-operator final pairs of the four-operator family. \textbf{b}, Projector error against the exact reference versus native Hamiltonian products, comparing the 44 selected-space endpoints with the four full-space enrichment runs. The enrichment route is cheaper in Hamiltonian work and less accurate in the state projector.}\label{fig:family}
\end{figure}

All 528 final eigenvectors and 48 reference vectors were recontracted with their native Hamiltonians, and every twelve-root projected residual stays below the registered $10^{-10}E_h$ limit. Measured against the exact references, the smallest mean projector overlap in the low-energy manifold is 0.9999998008, and across the 220 within-operator final pairs the largest trace distance between normalized manifold projectors is $1.14\times10^{-4}$ (Fig.~\ref{fig:family}a), so expectations of any operator of norm at most one differ by at most $2.28\times10^{-4}$ for the corresponding uniformly mixed states. Missing determinant amplitudes impose a floor on this agreement: if $\Pi_S$ projects onto the retained support and $U_\star$ spans the exact target manifold, every rank-$r$ projector $P$ inside that support obeys
\begin{equation}
\|P-P_\star\|_2\ge\|(I-\Pi_S)U_\star\|_2 ,
\label{eq:supportfloor}
\end{equation}
and the final errors are only 1.022--1.048 times this floor. Tighter diagonalization of the same supports would buy almost nothing.

The comparison changes when the target is a spectrum rather than a state. Full-space block-residual enrichment reaches the same three spectral tolerances with 4.01--5.05 times fewer Hamiltonian products than the unsampled selected-determinant route once the starting solves are charged (Table~\ref{tab:work}), while its saved final projector errors, $1.14\times10^{-3}$--$3.04\times10^{-3}$, are larger than the $1.43\times10^{-4}$--$5.09\times10^{-4}$ of the selected-space endpoints (Fig.~\ref{fig:family}b). A cheaper spectral reconstruction and a more accurate low-energy state space are different outcomes in these data.

\begin{table}[b]\centering\small
\caption{\textbf{First joint spectral attainment on four identical source operators.} Starting solves are included. The enrichment columns count dense full-dimensional Ritz vectors, not determinants; reference construction, quantum preparation and certificate production are separate workloads.}\label{tab:work}
\begin{tabular}{lrrrr}\toprule
Operator&Selected determinants&Selected $H$ products&Enrichment $H$ products&Ritz vectors\\\midrule
Ba$_2$YIrO$_6$&36,046&2476&618&108\\
K$_2$RuCl$_6$&36,046&2696&534&48\\
K$_2$IrF$_6$&14,418&3320&821&156\\
K$_2$IrCl$_6$&14,418&3389&684&144\\\bottomrule
\end{tabular}
\end{table}

\subsection*{Predicting the error, and a fixed-budget remedy}
Equation~\eqref{eq:schur} suggests predicting centroid and splitting errors separately from a matrix approximation to the omitted resolvent. We froze the estimator, its scoring rules and two starts per operator before evaluating a ten-operator confirmation set: eight paired spin--orbit and crystal-field perturbations of four development compounds, plus K$_2$OsCl$_6$ and Cs$_2$IrF$_6$, which were excluded from algorithm development. Their material spectra were known, so this tests transfer of the algorithm rather than blind prediction of a new material.

\begin{figure}[t]\centering
\includegraphics[width=\textwidth]{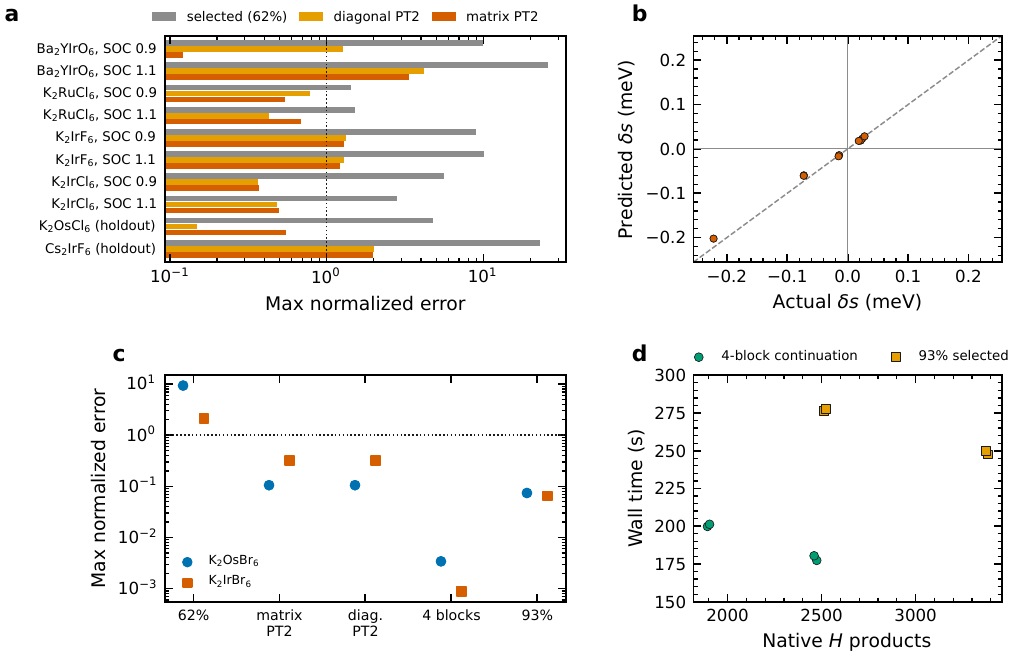}
\caption{\textbf{Prospective error prediction and a fixed-budget remedy.} \textbf{a}, Maximum normalized error of the ten-operator confirmation set at the registered support rung, for the raw selected space and after the two second-order corrections. Eight operators are spin--orbit (SOC) and crystal-field perturbations of four development compounds; the two holdout compounds were excluded from algorithm development. The dotted line is the joint target. \textbf{b}, Predicted against actual signed splitting error for the eligible cases. \textbf{c}, Algorithm-held-out bromides: all four routes meet the targets from matched starts, while the raw 62\% starts do not. \textbf{d}, Measured cost of the two converging routes, including the common prefix.}\label{fig:prediction}
\end{figure}

At the registered 62\% support rung the median worst-start maximum normalized error falls from 7.273 in the raw selected space to 0.622 after the matrix correction and 1.031 after the diagonal one, ratios of medians of 0.08549 and 0.14171 (Fig.~\ref{fig:prediction}a). Matrix correction passes the joint target in six of ten operators and the diagonal correction in five. The predicted sign of the splitting error agrees in all nine eligible operators and both starts, with the exclusion of errors below 0.01~meV fixed in advance (Fig.~\ref{fig:prediction}b).

Agreement among approximations is not a verified stopping rule, and the data say so. A controller built on internal agreement accepts thirty of eighty rung, operator and start combinations, including four whose splitting errors are about 0.013 and 0.012~meV. Those four come from two perturbed K$_2$IrF$_6$ operators in both starts, where positive diagonal denominators failed to control the coupling inside the omitted space; an exact small-matrix counterexample satisfies the same approximate rule while keeping a 0.5470~meV centroid error (Supplementary Note~\ref{SI-sec:counterexamples}).

Variational enrichment recovers all three targets for all ten operators and both starts. Its block-preconditioned implementation ties the stronger standard classical comparator once starting work is included, rather than reducing it. A separate fixed-budget experiment then saves endpoints and measures isolated-process resources for K$_2$OsBr$_6$ and K$_2$IrBr$_6$ with two starts each: twelve-root Davidson continuation~\cite{Davidson1975,Olsen1990} begins from the same 62\%-selected checkpoint and performs four fixed blocks. All four cases meet the three targets, with worst absolute errors of $3.41\times10^{-5}$, $1.77\times10^{-5}$ and $2.81\times10^{-6}$~meV (Fig.~\ref{fig:prediction}c), and independent contraction of 96 endpoint and 24 reference vectors reproduces the observables. Including the common prefix, the continuation uses 0.730--0.755 times the Hamiltonian work and 0.716--0.724 times the wall time of the 93\%-selected route, with peak memory 1.004--1.091 times as large (Fig.~\ref{fig:prediction}d). Both second-order corrections also meet the targets in these cases, so the continuation is an available variational alternative rather than a universally required extra stage.

\subsection*{Certified intervals with verified root indices}
A stopping decision needs to know which exact eigenvalues a candidate approximates and how far away they are. We obtain both for the stored bromide matrices by combining verified spectral counts with candidate-specific first and second moments. The proof target is the exact Hermitian completion of a saved binary64 lower triangle, which makes the numerical statement reproducible without attaching a rounding bound to the chemical model behind it.

Let $Y$ hold $k$ independent candidate vectors and choose $\sigma$ inside an independently verified gap above the lowest $k$ eigenvalues. With $G=Y^\dagger Y$, $J=Y^\dagger HY$, $S=\sigma G-J$ and $B=[(H-\sigma I)Y]^\dagger[(H-\sigma I)Y]$, and for positive $G$ and $S$, generalized Lehmann and Rayleigh--Ritz bounds~\cite{ZimmermannMertins1995,PollakMartinazzo2021Lower,Ireland2022Lower} give ordered intervals
\begin{equation}
\lambda_i(\sigma S-B,S)\le\lambda_i(H)\le\lambda_i(J,G),\qquad i=1,\ldots,k .
\label{eq:certificate}
\end{equation}
The eigenvalue inequality is standard inverse Rayleigh--Ritz theory~\cite{Temple1928,Kato1949,Parlett1998}; what matters here is applying it to stored candidates with explicit metric, root-count and rounding checks. The root count fixes the index assignment, outward bounds on the candidate moments and on the small generalized eigenvalues turn Eq.~\eqref{eq:certificate} into numerical intervals, and nonpositive metrics, source mismatches or unverified gaps make the verifier abstain.

\begin{figure}[t]\centering
\includegraphics[width=\textwidth]{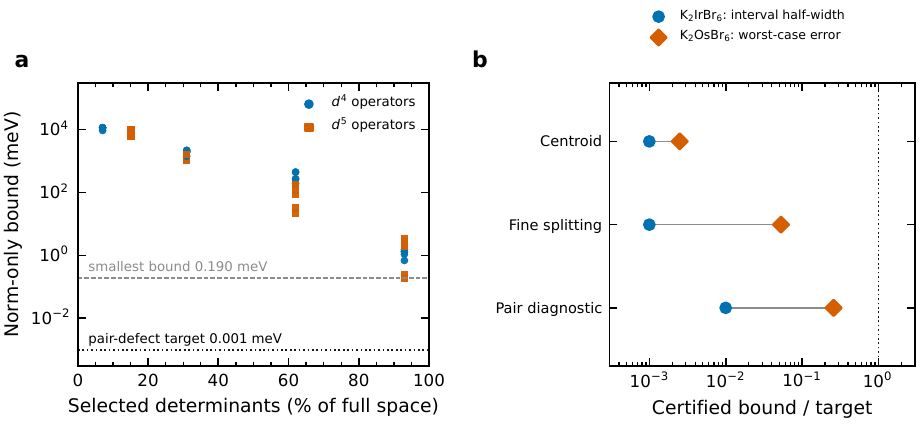}
\caption{\textbf{What can and cannot be certified.} \textbf{a}, A sufficient residual-norm bound evaluated at all eighty selected-space checkpoints, using the most favourable admissible gap. Its smallest value, 0.190~meV, exceeds the 0.001~meV pair-defect target by more than two orders of magnitude, so this test abstains everywhere. \textbf{b}, Candidate-specific certificates for the stored bromide matrices, normalized by the same targets: interval half-widths for K$_2$IrBr$_6$ and worst-case errors over all axial assignments for K$_2$OsBr$_6$. Verified root counts fix the indexing in Eq.~\eqref{eq:certificate}.}\label{fig:certificate}
\end{figure}

For K$_2$IrBr$_6$ the largest half-width among the ground and excited Kramers-pair defects is $9.96\times10^{-6}$~meV, and the quartet-centroid and ordered-doublet-separation half-widths are each below $10^{-5}$~meV. For K$_2$OsBr$_6$ a verified 122.255~meV interval above the lowest four roots supports worst-case errors below $2.50\times10^{-5}$, $5.30\times10^{-4}$ and $2.59\times10^{-4}$~meV for the triplet centroid, the all-label splitting and the pair diagnostic (Fig.~\ref{fig:certificate}b). The osmium splitting interval takes the union over all three possible axial assignments, so it resolves an absolute error target without identifying a physical axis.

The all-assignment interval $[-0.000244,+0.000310]$~meV includes zero and does not determine a physical splitting sign. Exact binary-rational steps concern pivot-sign decisions and small proof objects; the large numerical factorizations require the explicit factor and rounding allowances stated in Methods.

This construction also shows why a norm-only test is the wrong instrument here. A sufficient bound built from residual norms, the quadratic residual bound for Hermitian clusters~\cite{Mathias1998,LiLi2005Perturbed}, abstains at all eighty selected checkpoints even when the reference gap is supplied, its smallest allowance being 0.190480~meV against the 0.001~meV pair target (Fig.~\ref{fig:certificate}a). That is a statement about the test, not a lower bound on the actual error: two identically coupled blocks shifted by a scalar give selected residuals of norm one and exactly zero splitting error. Candidate moments keep the information about such common shifts that a norm estimate discards.

\subsection*{Completing the spin-state representation and its response}
\begin{figure}[t]\centering
\includegraphics[width=\textwidth]{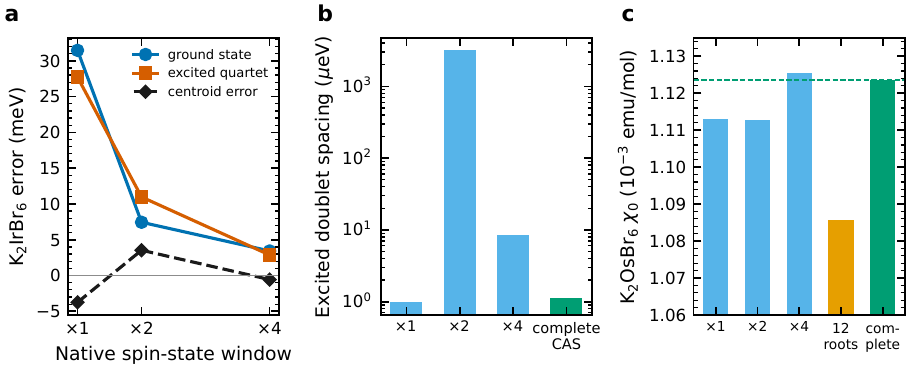}
\caption{\textbf{Completing the spin-state representation.} \textbf{a}, K$_2$IrBr$_6$ ground- and excited-state energy-lowering errors against the native spin-state window, with the centroid error that results from their incomplete cancellation. \textbf{b}, Ordered excited-doublet spacing for the same windows and for the complete CAS parent. \textbf{c}, K$_2$OsBr$_6$ powder susceptibility from native truncated sums, from the twelve converged roots, and from the complete-space Sternheimer response (dashed line).}\label{fig:parent}
\end{figure}

A similar imbalance appears when spin--orbit CI is assembled from a finite set of spin-free eigenstates. Keeping orbitals, geometry and embedding fixed while multiplying the native K$_2$OsBr$_6$ and K$_2$IrBr$_6$ spin-state windows by one, two and four, the ordered excited-doublet spacing of the iridium bromide moves through 0.000979, 3.171824 and 0.008371~meV, while each native Kramers pair stays degenerate to $7.1\times10^{-12}$~meV. Preserved Kramers degeneracy therefore does not indicate a converged separation (Fig.~\ref{fig:parent}a,b).

The complete ten-orbital CAS parent removes the state-window cutoff. All twelve target roots meet a $3\times10^{-12}E_h$ residual limit, and independent diagonal-plus-noise starting spaces reproduce every excitation energy to $6.2\times10^{-9}$~meV. The resulting K$_2$IrBr$_6$ quartet centre is 706.224318~meV with an ordered spacing of 0.001112~meV. Resolving the nonmonotonic native gaps into ground- and excited-state energy-lowering errors shows both improving with the window while their difference changes sign, from $-3.749$ to $+3.530$ to $-0.568$~meV. For K$_2$OsBr$_6$, completing only the represented multiplicities reaches a different limit: its fourteen-electron parent admits 210 spin-free septets, which the native windows omit, and a calculation restricted to singlets, triplets and quintets changes the first and next triplet centres by $+0.027$ and $-0.095$~meV relative to the full parent.

A magnetic response tests contributions beyond the lowest roots. Full-space Sternheimer equations~\cite{Sternheimer1954} give a K$_2$OsBr$_6$ electronic powder susceptibility of $1.1236\times10^{-3}$~emu/mol, confirmed by independent finite-field extrapolation to $9.7\times10^{-7}$ relative. Summing only the twelve converged low states gives a value 3.39\% smaller, and two successive native truncated sums differ from each other by 0.028\% while both lie about 1\% below the complete response (Fig.~\ref{fig:parent}c). Converged eigenpairs and a converged sum over intermediate states are different things.

\subsection*{Electronic energies and probe-dependent observables}
The certificates quantify errors of a specified electronic matrix. Their small widths make controlled changes to that matrix easier to resolve; they do not absorb those changes into a numerical error bar. The bromides illustrate this because both spectroscopic energies and several response channels are available.

\begin{figure}[t]\centering
\includegraphics[width=\textwidth]{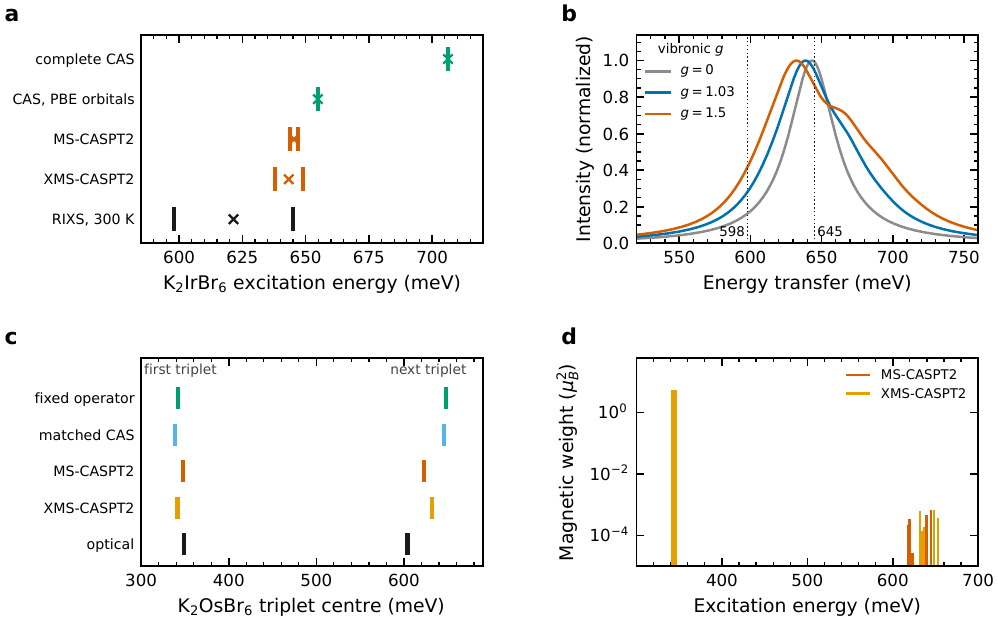}
\caption{\textbf{From a certified matrix to probe-dependent observables.} \textbf{a}, K$_2$IrBr$_6$ excited-doublet levels (vertical bars) and their centroids (crosses) from the complete CAS parent, from CAS with PBE orbitals and from two correlated treatments, compared with published 300~K scattering components. \textbf{b}, Finite-temperature fast-collision response of the reduced vibronic model at three external couplings $g$; dotted lines mark the published component positions. \textbf{c}, K$_2$OsBr$_6$ first and next triplet centres across source changes, with optical-derived energies for comparison. \textbf{d}, Magnetic transition weights of the correlated calculations, showing the strong first triplet and the weak next one.}\label{fig:materials}
\end{figure}

For K$_2$IrBr$_6$, changing the source orbitals from PBEh025 to PBEh010 or PBE gives quartet centroids of 706.224, 688.825 and 654.852~meV under independently converged full-space solves. Native ligand-active MS- and XMS-CASPT2 calculations~\cite{Finley1998,Shiozaki2011,Granovsky2011} with the same parent orbitals give 645.380 and 643.294~meV; a matched CAS-only calculation at the same window gives 702.476~meV, which separates a $-3.749$~meV window shift from a $-60.964$~meV same-window XMS correction at zero ionization-potential--electron-affinity shift~\cite{Ghigo2004}. Moving the shift from $0.25E_h$ to zero changes the centroid by a further $-1.783$~meV. Correlation therefore affects this centroid far more than the numerical errors certified above (Fig.~\ref{fig:materials}a).

Measured 300~K scattering components for this compound sit at 598(1) and 645(1)~meV~\cite{ReigIPlessis2020IrHalides}, and its structure and magnetism have been characterized separately~\cite{Khan2021IrBr}. Comparing their midpoint with an electronic centroid is a descriptive comparison, because a scattering maximum also depends on transition operators, vibrations, thermal populations and broadening. To gauge the vibronic part we use a cubic $t_{2g}$-hole model coupled to two $E_g$ modes~\cite{IwaharaFurukawa2023Vibronic,Plotnikova2016}, whose dimensionless coupling $g$ is an electron--phonon parameter and not a magnetic $g$ factor. Holding the electronic gap and a 24.5~meV phonon energy fixed, the strongest zero-temperature line moves by only 9.665~meV at $g=1.5$, far less than the difference between the uncorrelated electronic scale and the experimental components. A finite-temperature fast-collision calculation with canonical populations, a $2p_{3/2}$ intermediate projector and nine averaged Cartesian polarization channels puts the two strongest ground-doublet transitions at 633.806 and 664.863~meV for the XMS-centred case at $g=1.5$, with only 35.52\% of the population in the ground doublet at 300~K (Fig.~\ref{fig:materials}b).

For K$_2$OsBr$_6$ the fixed-parent candidate places the first and next triplet centres at 342.534 and 648.204~meV, against optical-derived energies of 349 and 604~meV~\cite{Warzanowski2023}. Correlated MS-CASPT2 gives 347.644 and 622.912~meV and XMS gives 341.443 and 631.674~meV, while a matched CAS window gives 338.912 and 645.308~meV, so window and correlation effects can be told apart instead of being assigned to a single material discrepancy (Fig.~\ref{fig:materials}c). The 250~K input geometry is cubic~\cite{Bertin2024Rotations}, and the charge positions retain all 48 octahedral operations while their fitted values retain only the identity; choosing $x$, $y$ or $z$ as the axial direction selects different members of the nearly degenerate triplet and gives $-0.0000658$, $-0.0002192$ or $+0.0002850$~meV, so the certified union interval includes both signs. Magnetic transition weights make the probe dependence explicit: summed ground-to-first-triplet weights are 16.05 and 16.61~$\mu_B^2$ for MS and XMS, against $6.0\times10^{-4}$ and $9.6\times10^{-4}$~$\mu_B^2$ for the next triplets (Fig.~\ref{fig:materials}d). A transition that is weak for a magnetic operator need not be weak in scattering or phonon-assisted optics.

\section*{Discussion}

A fixed-operator control strengthens the attribution of the benchmark's fine structure. Restricting the same VTZP Hamiltonian to at most two ligand holes changes the splitting from $5.770160$ to $5.639501$~meV, a shift of only $0.130659$~meV, and leaves a $5.829683$~meV difference from the companion two-hole VTZP result (Supplementary Note~\ref{SI-sec:source-crosswalk}). The determinant restriction therefore does not explain the discrepancy. Together with the native-input and orbital-invariant checks, this result separates model-construction differences from numerical solution error; boundary potentials and orbital optimization remain separate causes to resolve.

The quantity that links selection to fine structure is the anisotropic part of the omitted-space correction. Configuration probabilities rank occupation weight, while a small splitting is controlled by differences between nearby state corrections, and a favourable centroid can come from a common shift or from cancellation against the ground state. The exact-state Born controls, the nested S20 selector comparison and the finite spin-state window ladder reach this conclusion along three independent routes, and in each the diagnostic observable is the balance of a multiplet rather than the ground energy.

Complementary phase-resolved experiments test population transfer and intersite coherence in a separately specified LiIrF$_6$-derived bond model using dressed encodings~\cite{YildirimQuantumDynamics2026}.

Complete blocks and multi-state corrections restore that balance efficiently for the LiIrF$_6$ operator, but not uniformly: the family ladders need about 93\% of their full bases, and a stopping rule based on internal agreement makes four false acceptances. Full-space residual enrichment is a constructive alternative with measured work savings against selected-determinant expansion, at the cost of dense support, larger memory in the bromide comparison and weaker final projector accuracy.

The quantum data contribute a measured occupation distribution and concrete candidate supports. Conditioning on electron number changes both the accepted fraction and the ensemble being reconstructed. In the shell-completion route the resulting support coincides with a simple restricted-active-space definition, while the direct route needs substantial classical residual work before meeting the spectral targets. Future preparations should therefore be judged by their effect on the complete reconstruction at a stated accuracy, including whether they reach sectors that the starting classical space cannot, which the invariant-sector argument shows is the one thing a residual expansion cannot repair.

The certificate supplies a different kind of endpoint. Verified root counts, actual candidate moments and explicit arithmetic bounds attach intervals to the lowest states of the represented matrix, and they validate fine differences where a conservative norm estimate abstains. A numerical proof does not promote a fitted embedding, a finite orbital basis or an approximate correlation treatment into an experimental Hamiltonian; it gives a baseline precise enough to separate their effects. The correlation scale of K$_2$IrBr$_6$ and the response selection rules of K$_2$OsBr$_6$ would remain material questions even with exact diagonalization.

For larger problems the expensive components are full-space residuals and source-bound factorization. Semistochastic evaluation~\cite{Sharma2017}, screened complement treatments and more selective candidate verification could reduce those costs, provided their extra errors enter the same observable bounds. The present datasets give attainable tolerances, difficult source cases and matched comparators for that work. They also contain a warning in numbers: in the windowed K$_2$IrBr$_6$ calculations every Kramers pair stayed degenerate to $7.1\times10^{-12}$~meV while the excited-doublet spacing moved by more than three orders of magnitude between windows.

\section*{Conclusion}
Quantum occupation measurements become reliable spin--orbit multiplets once the selected space is balanced across the multiplet, the classical recovery work is counted, and the requested energy differences are verified. The LiIrF$_6$ hierarchy reaches sub-microelectronvolt agreement with the S26 reference after a twelve-root correction, and the S30 targets from a measured-sample candidate. Verification is where the gap is widest: at the eighty selected checkpoints a residual-norm test cannot certify anything finer than 0.190~meV, 190 times the pair-defect target, while candidate moments with verified root counts certify the specified K$_2$IrBr$_6$ fine-structure differences to better than $10^{-5}$~meV and all three K$_2$OsBr$_6$ observables formed from the lowest four roots inside their targets.

\section*{Methods}
\subsection*{Electronic operators and references}
The LiIrF$_6$ benchmark uses the explicitly defined six-Li-AIMP embedded [IrF$_6$]$^-$ source of Supplementary Note~\ref{SI-sec:source-crosswalk}, distinct from the companion material boundary construction, and the spin-orbital Hamiltonian
\begin{equation}
H=E_{\rm core}+\sum_{pq\sigma}h_{pq}a^\dagger_{p\sigma}a_{q\sigma}
+\frac12\sum_{pqrs\sigma\tau}(pq|rs)a^\dagger_{p\sigma}a^\dagger_{r\tau}a_{s\tau}a_{q\sigma}
+\sum_{pq\sigma\tau}h^{\rm SO}_{p\sigma,q\tau}a^\dagger_{p\sigma}a_{q\tau},
\label{eq:H}
\end{equation}
with orbitals ordered as ligand $\sigma$ (0--4), Ir $5d$ (5--9) and correlating $5d'$ (10--14); the first ten, thirteen and fifteen spatial orbitals define the three models. Integral, orbital and spin--orbit file hashes bind the source used by the circuit to these references. Family operators have separately identified orbital sources and are compared within each operator. In the supplied convention the spin--orbit term is $H_{\rm SO}=-2\sum_a(\mathrm{i}\,\mathrm{AMFI}_a)\otimes s_a$ with $s_a=\sigma_a/2$, after transformation into the active orbitals; native levels in a matched finite window fix its sign and normalization. Block-Davidson solves~\cite{Davidson1975,Olsen1990}, built on the PySCF configuration-interaction contractions~\cite{Sun2020}, include all spin sectors at fixed electron number, residual norms are tested explicitly, and perturbed independent starting spaces check the reference spectra. For a $d^4$ operator with a declared axis, the axial state maximizes $a_n=|\langle0|S_z|n\rangle|^2/\sum_a|\langle0|S_a|n\rangle|^2$; where no physical axis is established, all three assignments enter the interval calculation.

\subsection*{Sampling circuit and conditioning}
The one-layer spin-unbalanced local unitary cluster Jastrow state is
\begin{equation}
|\Psi\rangle=\mathcal U(K_f)\,\mathcal U(K)\,e^{\mathrm{i}\mathcal J}\,\mathcal U(-K)|\mathrm{HF}\rangle,
\qquad \mathcal U(K)=\exp\Big(\sum_{pq\sigma}K^\sigma_{pq}a^\dagger_{p\sigma}a_{q\sigma}\Big),
\end{equation}
with the Jastrow operator coupling nearest neighbours within each spin register and opposite-spin pairs at orbital indices divisible by four. The executed thirty-qubit circuit contains 782 CZ, 2,252 $\sqrt X$, 2,083 $R_z$ and 101 $X$ gates at compiled depth 577, in 48 parameterized units of 4,096 shots, compiled and executed with Qiskit~\cite{Javadi2024Qiskit}. Counts are weighted by their multiplicities. Marginal occupations, number histograms and spin-sector counts use all 196,608 shots; conditioning is applied to measured bits and carries its own denominator. Wilson intervals~\cite{Wilson1927} describe individual Bernoulli marginals and are neither simultaneous intervals nor estimates of calibration drift.

\subsection*{Selection and perturbative recovery}
Cartesian selection pools spin strings by electron count into sets $\mathcal S_n$, giving $D=\sum_n|\mathcal S_n||\mathcal S_{14-n}|$ determinants; frequency ordering and single-excitation expansion define the tested variants. Natural-orbital repair uses a state-averaged density, and for complex CI coefficients the real density contains both $\gamma[\Re c]$ and $\gamma[\Im c]$, with the electron-number trace checked before amplitudes are prepared. Tempering applies a fixed antisymmetric orbital generator at amplitudes $0,0.4,0.8,1.2$. Complete-block selection in the S26 model groups orbitals as $\{0,1\}$, $\{2,3\}$, $\{4\}$, $\{5,6,7\}$, $\{8,9\}$ and $\{10,11,12\}$; the initial unsampled support allows at most one ligand hole and holds 2,730 determinants, and sampled blocks may extend it to a 5,000-determinant ceiling. For Ritz states $(\theta_k,\psi_k)$ with full-space residuals $r_k=(H-\theta_k)\psi_k$, blocks are ranked by
\begin{equation}
g_{0a}=\frac{|r_{0a}|^2}{(H_{aa}-\theta_0)^2+\epsilon^2},\quad
g_{1a}=\frac{\sum_{k=1}^3|r_{ka}|^2}{(H_{aa}-\bar\theta_1)^2+\epsilon^2},\quad
w_a=\frac12\frac{g_{0a}}{\sum_bg_{0b}}+\frac12\frac{g_{1a}}{\sum_bg_{1b}},
\end{equation}
with $\epsilon=10^{-3}E_h$ and sums over the complement; reference energies enter scoring after selection, never the acquisition rule. For twelve retained roots the multi-state correction is
\begin{equation}
H^{\rm eff}_{ij}=\theta_i\delta_{ij}+\frac12\sum_{a\notin P}\langle\psi_i|H|a\rangle\langle a|H|\psi_j\rangle\left[\frac1{\theta_i-H_{aa}}+\frac1{\theta_j-H_{aa}}\right],
\label{eq:PT2}
\end{equation}
whose diagonal is the single-root Epstein--Nesbet correction and whose diagonalization gives the primary quasi-degenerate estimate~\cite{Lowdin1962}. The prospective family correction replaces each $\theta_i$ in a denominator by its target-group mean before symmetrization and clips $|H_{aa}-\bar\theta_i|$ below $10^{-3}E_h$ while preserving the sign of $H_{aa}-\bar\theta_i$; the acceptance guard independently requires $H_{aa}-\bar\theta_i>10^{-3}E_h$ for every active entry, the guard is a necessary diagonal-separation diagnostic and does not establish a bound on off-diagonal complement coupling. For the family correction the zero-based target groups are $\{0\}$, $\{1,2,3\}$ and $\{4,\ldots,11\}$ for $d^4$, and $\{0,1\}$, $\{2,\ldots,5\}$ and $\{6,\ldots,11\}$ for $d^5$. These group-mean denominators differ from the individual-Ritz-energy denominators in Eq.~\eqref{eq:PT2}.

\subsection*{Family tests and resource accounting}
The family selector closes spatial occupations over spin assignments and requires twelve-root projected residuals below $10^{-10}E_h$, with eleven trajectories per operator. The registered null grows matched-size supports and a separate post-hoc null grows complete occupation blocks. Saved eigenvectors are embedded at their indices in the common determinant basis, and near-coincident principal-angle sines are computed from $(I-UU^\dagger)V$ to avoid subtracting nearly equal cosines~\cite{BjorckGolub1973,DavisKahan1970}. The ten-operator confirmation applies paired perturbations $(s_{\rm SOC},c)=(0.9,+0.0005E_h)$ and $(1.1,-0.0005E_h)$, with the first five-orbital block receiving $c\,\mathrm{diag}(-2,-1,0,1,2)$ in the fixed active gauge; seeds, rung and sign exclusions were fixed before scoring, and primary outcomes use the worse of two starts. Native Hamiltonian products include starting solves and initial recontractions, and isolated-process time and peak memory include operator loading, checkpoint input/output and serialization.

\subsection*{Verified root counts and candidate moments}
The proof target is the Hermitian completion of a stored binary64 lower triangle with a real diagonal. At two shifts $s_0<s_1$, stored $LDL^\dagger$ factors~\cite{BunchKaufman1977} define matrices $F_j$ whose one- and two-dimensional pivot signs are counted in exact binary-rational arithmetic. Outward bounds $\|H-s_jI-F_j\|_2\le e_j$ with inertia $(k,0,n-k)$ imply $\lambda_k(H)<s_0+e_0$ and $\lambda_{k+1}(H)>s_1-e_1$, so disjoint endpoints establish both the root-free interval and the count below it. For $T=H-\sigma I$ and $Z=TY$, the generalized pencil $(-S,B)$ is the Rayleigh--Ritz restriction of $T^{-1}$ to the range of $Z$; with exactly $k$ roots below $\sigma$ and $S\succ0$ its ordered values obey $\mu_j\ge(\lambda_{k+1-j}(H)-\sigma)^{-1}$, and reciprocation on the negative half-line gives the lower half of Eq.~\eqref{eq:certificate}. The moment calculation assumes round-to-nearest binary64 products without overflow or unsupported underflow, with $u=2^{-53}$ and $\gamma_m=mu/(1-mu)$~\cite{Higham2002}; product allowances include $\gamma_{8n+32}|A_0|_1|Y|_1+|A-A_0|_1|Y|_1$ where $A=H-\sigma I$ and $|M|_1=|\Re M|+|\Im M|$ entrywise. Diagonal subtractions are evaluated exactly and subsequent envelopes round outward, and nonfinite products are rejected explicitly.

\subsection*{Complete-parent and response calculations}
The complete bromide CAS solves keep orbitals, geometry, embedding and spin--orbit convention fixed and include all allowed spin sectors, with twelve roots tested at a $3\times10^{-12}E_h$ residual tolerance and repeated from independent diagonal-plus-noise starts; a separate spin-restricted calculation isolates the omitted septet sector. Magnetic response uses $M_a=L_a+g_eS_a$, and in the nondegenerate zero-temperature case the Sternheimer vectors satisfy $Q_0(H-E_0)Q_0|x_a\rangle=Q_0M_a|0\rangle$ with $Q_0=I-|0\rangle\langle0|$~\cite{Sternheimer1954}; their contractions give the susceptibility tensor, whose powder value is one third of the Cartesian trace. The scattering example is a finite-temperature fast-collision response of a cubic $t_{2g}$ hole coupled to two $E_g$ phonons, with nine Cartesian polarization channels containing the $2p_{3/2}$ intermediate projector and canonical populations weighting transitions before Lorentzian convolution. Cutoff, detailed-balance, sum-rule, gauge and zero-coupling tests check the implementation.

\subsection*{Code availability}
Analysis, selection, recovery, certification, replay and plotting scripts have been uploaded with the data to the private Zenodo draft under reserved DOI \href{https://doi.org/10.5281/zenodo.23973884}{10.5281/zenodo.23973884}~\cite{Yildirim2026PaperBData}. Public access begins when the deposit is published. OpenMolcas, ORCA, Quantum ESPRESSO, WEST, PySCF and Qiskit are obtained from their developers under their respective licences.

\section*{Data availability}
Measured counts, circuit specifications, operator inputs, reference spectra, certificates, numerical source tables, source mappings and file hashes have been uploaded to a private Zenodo draft under reserved DOI \href{https://doi.org/10.5281/zenodo.23973884}{10.5281/zenodo.23973884}~\cite{Yildirim2026PaperBData}. Public access begins when the deposit is published.

\section*{Acknowledgements}
The principal electronic-structure calculations reported in this paper were fully performed using the EuroHPC Joint Undertaking (EuroHPC JU) supercomputer MareNostrum 5, hosted by the Barcelona Supercomputing Center (BSC). Access to MareNostrum 5 was provided through a national access call coordinated by the Scientific and Technological Research Council of Turkey (T\"UB\.{I}TAK). We gratefully acknowledge BSC, T\"UB\.{I}TAK, and the EuroHPC JU for providing access to these resources and supporting this research.

We acknowledge IBM Quantum services and the IBM Kingston processor used for the quantum-computing experiments. The conclusions are the author's and should not be interpreted as an official IBM or IBM Quantum team position.

\section*{Competing interests}
The author declares no competing interests.

\section*{Tool Use}
OpenMolcas was used to generate the active-space integrals and spin--orbit inputs; Qiskit was used to compile and run the thirty-qubit IBM Kingston circuit. Custom numerical software and analysis scripts were used for configuration-interaction references, selected-space recovery, eigenvalue certificates, statistical summaries and figures. Computational procedures and software references are given in Methods and the Supplementary Information.

During the preparation of this manuscript, the author used generative artificial-intelligence assistants for language editing, text organization, reference checking. These tools were not a source of measured data, and no numerical result was accepted solely from their output. Numerical results were obtained using the computational methods and IBM hardware described in this work. The author takes full responsibility for the content.

\clearpage
\section*{Supplementary Information}
\setcounter{section}{0}\setcounter{figure}{0}\setcounter{table}{0}\setcounter{equation}{0}
\renewcommand{\theHsection}{S.\arabic{section}}
\renewcommand{\theHsubsection}{S.\arabic{section}.\arabic{subsection}}
\renewcommand{\theHfigure}{S.\arabic{figure}}
\renewcommand{\theHtable}{S.\arabic{table}}
\renewcommand{\theHequation}{S.\arabic{equation}}
\renewcommand{\thesection}{\arabic{section}}
\makeatletter
\renewcommand{\@seccntformat}[1]{\ifcsname format@#1\endcsname\csname format@#1\endcsname\else\csname the#1\endcsname\quad\fi}
\newcommand{\format@section}{Supplementary Note \thesection.\quad}
\makeatother
\renewcommand{\thefigure}{S\arabic{figure}}
\renewcommand{\thetable}{S\arabic{table}}
\renewcommand{\theequation}{S\arabic{equation}}

\section{Operators, labels and reference precision}\label{SI-sec:operators}
We use S20, S26 and S30 for the 20-, 26- and 30-spin-orbital LiIrF$_6$ spaces. The benchmark uses fourteen electrons and one source triple: the integral dump, the atomic mean-field spin--orbit matrices and the orbital coefficients with their ordering. The ten-, thirteen- and fifteen-orbital spaces keep ligand $\sigma$ orbitals 0--4, Ir $5d$ orbitals 5--9 and zero, three or five correlating $5d'$ orbitals, with all allowed $(N_\alpha,N_\beta)$ sectors at $N=14$ and dimensions 38,760, 9,657,700 and 145,422,675. Cutting through one of the declared near-degenerate orbital groups changes the projected operator and is not an equivalent smaller representation.

Independent reference audits give largest absolute residuals of $2.51\times10^{-8}$, $2.48\times10^{-8}$ and $2.84\times10^{-8}E_h$ for the three models, and the restarted S30 spectrum differs from the primary result by at most $8\times10^{-7}$~meV. Family operators use separately identified embedded-cluster sources; the bromide inputs have fourteen electrons in ten orbitals for K$_2$OsBr$_6$ and fifteen for K$_2$IrBr$_6$. A common scalar shift is subtracted for numerical stability, and energy differences always use the same shift for ground and excited states.

For a normalized approximate eigenpair, $\|(H-\theta)y\|_2=r$ bounds the distance from $\theta$ to some eigenvalue of $H$; attaching that eigenvalue to a particular ordered root needs spectral information as well. Conditional on the root matching, the residual sums relevant to the three observables are
\begin{equation}
b_\Delta=r_0+\frac{r_1+r_2+r_3}{3},\qquad b_s=r_1+\frac{r_2+r_3}{2},\qquad b_E=r_2+r_3 .
\end{equation}
Table~\ref{SI-tab:refprec} lists these diagnostics. They use computed norms without outward arithmetic, so they are precision diagnostics rather than formal enclosures, and a small change between independent restarts measures repeatability rather than these conservative sums. For the S30 reference $b_E=0.001333$~meV exceeds the 0.001~meV pair target even though the restarted excitation spectrum agrees to $6.70\times10^{-7}$~meV: the successful recovery there is agreement with a repeatable numerical reference, not a formal certificate. The formal certificates of Supplementary Note~\ref{SI-sec:certificate} apply only to the stored bromide matrices.

\begin{table}[h]\centering\small
\caption{Reference residual diagnostics. The last three columns are converted with $1E_h=27211.386245988$~meV. The final row is a separate tighter S20 calculation.}\label{SI-tab:refprec}
\begin{tabular}{lrrrr}\toprule
Reference&$\max_{0\le i<12}r_i$ ($E_h$)&$b_\Delta$ (meV)&$b_s$ (meV)&$b_E$ (meV)\\\midrule
20 spin orbitals&$2.512\times10^{-8}$&0.000970&0.000748&0.000857\\
26 spin orbitals&$2.475\times10^{-8}$&0.001041&0.000754&0.000798\\
30 spin orbitals&$2.840\times10^{-8}$&0.001356&0.001202&0.001333\\
20, tighter check&$9.542\times10^{-11}$&$2.716\times10^{-6}$&$2.286\times10^{-6}$&$2.515\times10^{-6}$\\\bottomrule
\end{tabular}
\end{table}

For the $d^4$ target the axial assignment maximizes the spin-transition fraction along the declared local axis, and the remaining two states form the transverse pair; for $d^5$, ordered Kramers-doublet centroids define the quartet splitting. Since the K$_2$OsBr$_6$ structural input leaves the axial direction open, every assignment enters its certified interval.

\subsection{Determinant counting and source-specific levels}
For $L$ spatial orbitals at fixed $N=14$, $n_\alpha$ ranges from $\max(0,14-L)$ to $\min(14,L)$, with $n_\beta=14-n_\alpha$. The identity
\[
\sum_{n_\alpha}\binom{L}{n_\alpha}\binom{L}{14-n_\alpha}=\binom{2L}{14}
\]
counts all spin-projection sectors coupled by the atomic mean-field spin--orbit operator~\cite{Hess1996}. It is the determinant dimension used by the relativistic references, not a single-spin-sector dimension.
\begin{table}[tbp]\centering\small
\caption{Exact spin-sector content of the LiIrF$_6$ source hierarchy. Each integer in the specified range gives one $(n_\alpha,14-n_\alpha)$ sector.}\label{SI-tab:sectors}
\begin{tabular}{lrrrr}\toprule
Space & Spatial orbitals $L$ & $n_\alpha$ range & Sectors & Determinants\\\midrule
S20 & 10 & 4--10 & 7 & 38,760\\
S26 & 13 & 1--13 & 13 & 9,657,700\\
S30 & 15 & 0--14 & 15 & 145,422,675\\\bottomrule
\end{tabular}\end{table}
\begin{table}[tbp]\centering\scriptsize
\caption{Lowest eight excitation energies of the source-matched VTZP references, in meV. The first three are the low triplet; the next five form the higher $J=2$-derived manifold. The entries are numerical reference values, with precision diagnostics in Table~\ref{SI-tab:refprec}.}\label{SI-tab:eightlevels}
\begin{tabular}{lrrrrrrrr}\toprule
Space & $E_1-E_0$ & $E_2-E_0$ & $E_3-E_0$ & $E_4-E_0$ & $E_5-E_0$ & $E_6-E_0$ & $E_7-E_0$ & $E_8-E_0$\\\midrule
S20 & 523.8540 & 529.6240 & 529.6243 & 923.9702 & 924.5087 & 924.5090 & 951.1770 & 951.1775 \\
S26 & 513.9581 & 517.1621 & 517.1625 & 898.9556 & 901.4545 & 901.4548 & 927.6062 & 927.6067 \\
S30 (primary) & 519.5658 & 522.6819 & 522.6823 & 906.2726 & 908.6280 & 908.6282 & 934.6980 & 934.6985 \\

\bottomrule\end{tabular}\end{table}
The LiIrF$_6$ VTZP source in these tables is distinct from the PBEh025 family context of Table~\ref{SI-tab:familycontext}. The three defining bromide files are the RASSCF integral dump, the SEWARD OneInt atomic mean-field components and the RasOrb coefficients/order, from OpenMolcas~\cite{Galvan2019}. The original, staging and analysis copies have matching file hashes. The bromide active Hamiltonians contain the bare active-space integrals; the separate MS- and XMS-CASPT2 energies do not replace them with an effective correlated matrix.

\subsection{Comparison with the companion material sources}

A basis-independent check further separates the two operators. The Frobenius norm of the complete fifteen-orbital two-electron integral tensor is $5.4884625814E_h$ for the benchmark VTZP source and $5.4473217237E_h$ for the companion VTZP source. A unitary rotation within the same active space preserves this norm. Their difference therefore excludes a change of orbital coordinates alone as an explanation; it does not isolate the effect of the different embedding or orbital optimization.
\label{SI-sec:source-crosswalk}
The VTZP hierarchy is built from a saved embedded-cluster source, with central Ir and six F coordinates identical at the input precision to those in the companion material calculation. The embedding constructions and orbital spaces differ, however (Table~\ref{SI-tab:source-crosswalk}). The quoted source is identifiable through the three original files, whose SHA-256 prefixes are \texttt{13c06847a8de51b3} (integrals), \texttt{2fcd7509efc70e817} (AMFI) and \texttt{abde2da5158ccd4d} (orbitals). All three match the inputs used for the thirty-qubit preparation and the reference hierarchy. Full hashes and defining inputs accompany the source crosswalk.

\begin{table}[tbp]\centering\footnotesize
\caption{Verified differences between the finite VTZP benchmark and the companion material sources. ``VTZP'' labels a basis family, not a unique physical Hamiltonian. The native charge entries describe different explicit boundary constructions; all three active problems contain fourteen electrons.}\label{SI-tab:source-crosswalk}
\begin{tabular}{lll}\toprule
Item & This paper, VTZP hierarchy & Companion material sources\\\midrule
\parbox[t]{.18\linewidth}{Central cage}
&\parbox[t]{.35\linewidth}{Ir and six F at saved experimental coordinates}
&\parbox[t]{.35\linewidth}{Same central coordinates, checked directly}\\[5pt]
\parbox[t]{.18\linewidth}{Basis/boundary}
&\parbox[t]{.35\linewidth}{Ir/F ANO-RCC-VTZP; six Li Seijo AIMPs; 264 AO functions; \texttt{embed\_r25.pc.molcas}}
&\parbox[t]{.35\linewidth}{Ir/F ANO-RCC-VTZP or VQZP; explicit nearest-Li 2s functions; additional F orthogonality potentials and F/Li AIMPs; \texttt{xfield.pc}}\\[5pt]
\parbox[t]{.18\linewidth}{Native charge}
& 5 & $-59$\\[5pt]
\parbox[t]{.18\linewidth}{Orbital construction}
&\parbox[t]{.35\linewidth}{Saved RASSCF average orbitals; fixed TypeIndex order; integral export uses \texttt{CIOnly}}
&\parbox[t]{.35\linewidth}{45-triplet state-averaged CAS(4,5); corresponding occupied-ligand subspace and atomic-natural-orbital correlating selection}\\[5pt]
\parbox[t]{.18\linewidth}{Correlation space}
&\parbox[t]{.35\linewidth}{All determinants for 14 electrons in 10, 13 or 15 orbitals}
&\parbox[t]{.35\linewidth}{Complete 2h0p sector: at most two ligand holes, empty correlating group; 12,180 determinants}\\[5pt]
\parbox[t]{.18\linewidth}{Relativity/SOC}
&\parbox[t]{.35\linewidth}{DKH2 input; transformed AMFI, factor $-2$}
&\parbox[t]{.35\linewidth}{DKH2 input; source-specific orbitals and AMFI in the same convention}\\[5pt]
\parbox[t]{.18\linewidth}{Splitting $s$ (meV)}
&\parbox[t]{.35\linewidth}{5.77016 / 3.20420 / 3.11634}
&\parbox[t]{.35\linewidth}{11.46918 (VTZP); 11.52240 (VQZP)}\\\bottomrule
\end{tabular}\end{table}

For the benchmark, FCIDUMP indices 1--15 map to zero-based RasOrb columns $(46,47,49,50,51)$, $(64,65,66,67,68)$ and $(69,70,71,72,73)$ in the ligand, valence-$d$ and correlating groups, respectively. The one-electron integrals include the inactive contraction and a common core term. The dump does not reoptimize orbitals; its \texttt{CIRoot=1 1 1} is an export setting and must not be interpreted as the state averaging that originally generated them. The upstream optimization weights are not inferred from that export. The companion VTZP source is \texttt{Li\_r70o\_AE2s\_VTZP\_\_ma}; its input explicitly specifies \texttt{Spin=3}, \texttt{nActEl=4 0 0} and \texttt{CIRoot=45 45 1}. The companion VQZP source uses the corresponding native selection and enlarged Ir/F basis.

The 3.1--5.8~meV hierarchy is consequently a fixed-operator quantum-selection benchmark, distinct from the companion complete-2h0p embedded prediction near 11.5~meV~\cite{YildirimMaterial1}. This source comparison identifies simultaneous differences; it does not assign the entire splitting difference to one boundary or orbital choice. A unitary gauge transformation of one complete operator preserves its spectrum. Separating those contributions requires changing one construction at a time with the other inputs held fixed. The PBEh025 family context in Table~\ref{SI-tab:familycontext} is a third source and is not substituted for either VTZP operator.

\paragraph{Fixed-operator correlation-space control.}
To isolate the determinant-space restriction, we solve the benchmark operator with at most two ligand holes and with all allowed ligand holes, keeping the integral, orbital and SOC inputs fixed (Table~\ref{SI-tab:spacecontrol}). Matching the companion's two-hole restriction gives $s=5.639501$~meV, compared with $5.770160$~meV in complete S20. The difference is $0.130659$~meV; the matched two-hole result remains $5.829683$~meV below the companion VTZP result. Thus the additional ligand-hole sectors do not explain that source discrepancy. The remaining difference concerns the distinct active operators; this comparison does not separate boundary potentials from orbital optimization.

\begin{table}[tbp]\centering\small
\caption{Controlled space restriction on the same benchmark VTZP operator. All energies are relative to its own ground state. Twelve roots satisfy the unchanged computed residual and orthogonality tolerances. The complete S20 excitation energies reproduce the eight source-table entries within $4.27\times10^{-7}$~meV (table values are rounded to six decimals).}\label{SI-tab:spacecontrol}
\begin{tabular}{lrrrr}\toprule
Space & Determinants & $\Delta$ (meV) & $s$ (meV) & $d_E$ (meV)\\\midrule
At most two ligand holes & 12,180 & 526.270827 & 5.639501 & 0.000337265\\
All ligand holes (S20) & 38,760 & 527.700775 & 5.770160 & 0.000338361\\\bottomrule
\end{tabular}
\end{table}
The computed low-energy span is orthonormalized by QR decomposition and its Hermitian projected Hamiltonian is diagonalized by Rayleigh--Ritz refinement. The resulting maximum Gram defect is below $2.24\times10^{-15}$, with all twelve full-space residuals below $1.94\times10^{-13}E_h$. Both calculations satisfy the same residual, orthogonality and Hermiticity criteria.

\section{Executed circuit and measured counts}\label{SI-sec:circuit}
The thirty-qubit circuit uses separate fifteen-qubit spin registers and a spin-free $(8,6)$ reference. Its interaction sets are nearest neighbours within each register and $(p\alpha,p\beta)$ pairs at $p=0,4,8,12$, with one Jastrow repetition. The UHF/UCCSD amplitudes define the fixed measured proposal, and their coupled-cluster iteration did not converge; the relativistic spin--orbit Hamiltonian enters only the classical stage. The executed record is IBM Kingston job \texttt{dbcaalgc77vs7385rtk0}, with 48 circuit units of 4,096 shots, 782 CZ, 2,252 $\sqrt X$, 2,083 $R_z$ and 101 $X$ gates at compiled depth 577, and 61 seconds of recorded runtime. Logical spin-orbital occupations come from the final classical-bit mapping rather than from routed physical-qubit labels.

Every occurrence contributes to the count-weighted histograms. Conditioning on $N=14$ retains 36,577 of 196,608 shots, conditioning on $(8,6)$ retains 15,270, and requiring both fourteen electrons and an empty correlating window retains 3,633. These are different ensembles with different denominators. The device measures diagonal number observables in the fixed active-orbital basis; off-diagonal coherences and eigenenergies are not inferred from the occupation histograms, and the spectral estimates come from the subsequent classical diagonalization. Projecting the measured and noiseless supports into the S20 space, the measured closed space with 2,802 determinants has a splitting error near 71.0~meV, which 33,020 determinants reduce to about 0.15~meV; the noiseless sampler supplies 84 distinct configurations against 715 in the measured set.

\subsection{Logical construction and the executed native circuit}
The LUCJ layer~\cite{Motta2023} uses separate spin registers and orbital rotations compiled through number-conserving Givens networks~\cite{Kivlichan2018}. The four-orbital diagrams illustrate the construction; gate counts and physical wires below describe the actual fifteen-spatial-orbital execution.
\begin{figure}[tbp]\centering
{\small\textbf{a} One LUCJ layer, drawn for four orbitals.}\\[3pt]
\resizebox{.96\textwidth}{!}{% LUCJ sampling circuit, drawn for norb = 4 with the interaction pattern used for norb = 15 on hardware:
% alpha-alpha and beta-beta pairs (p, p+1); alpha-beta pairs (p, p) for p = 0 mod 4.
% Controlled phases on disjoint pairs are drawn in separate columns so that no two gates share a vertical line.
\begin{quantikz}[row sep={0.42cm,between origins}, column sep=0.2cm, font=\footnotesize]
\lstick{$\alpha_0$} & \gate{X}\gategroup[8,steps=1,style={dashed,rounded corners,inner xsep=1pt},label style={label position=above,yshift=-0.05cm}]{$|\mathrm{HF}\rangle$} & \gate[4]{\mathcal{U}_\alpha(-K)} & \ctrl{1}\gategroup[8,steps=4,style={dashed,rounded corners,inner xsep=1pt},label style={label position=above,yshift=-0.05cm}]{$e^{\,i\mathcal{J}}$ (local pairs)} & & & \ctrl{4} & \gate[4]{\mathcal{U}_\alpha(K)\,\mathcal{U}^{\mathrm{f}}_\alpha\,R(\eta)} & \meter{} \\
\lstick{$\alpha_1$} & \gate{X} & & \control{} & & \ctrl{1} & & & \meter{} \\
\lstick{$\alpha_2$} & & & & \ctrl{1} & \control{} & & & \meter{} \\
\lstick{$\alpha_3$} & & & & \control{} & & & & \meter{} \\
\lstick{$\beta_0$} & \gate{X} & \gate[4]{\mathcal{U}_\beta(-K)} & \ctrl{1} & & & \control{} & \gate[4]{\mathcal{U}_\beta(K)\,\mathcal{U}^{\mathrm{f}}_\beta\,R(\eta)} & \meter{} \\
\lstick{$\beta_1$} & \gate{X} & & \control{} & & \ctrl{1} & & & \meter{} \\
\lstick{$\beta_2$} & & & & \ctrl{1} & \control{} & & & \meter{} \\
\lstick{$\beta_3$} & & & & \control{} & & & & \meter{}
\end{quantikz}
}\\[6pt]
{\small\textbf{b} Givens network for an orbital rotation.}\\[3pt]
\resizebox{.66\textwidth}{!}{% One orbital rotation U(K) = exp(sum_pq K_pq a+_p a_q) on four modes as a Givens network (depth 2 norb - 3 = 5).
\begin{quantikz}[row sep={0.42cm,between origins}, column sep=0.22cm, font=\footnotesize]
\lstick{$0$} & & & \gate[2]{G_{01}} & & & \gate{e^{i\varphi_0}} & \\
\lstick{$1$} & & \gate[2]{G_{12}} & & \gate[2]{G_{12}'} & & \gate{e^{i\varphi_1}} & \\
\lstick{$2$} & \gate[2]{G_{23}} & & \gate[2]{G_{23}'} & & \gate[2]{G_{23}''} & \gate{e^{i\varphi_2}} & \\
\lstick{$3$} & & & & & & \gate{e^{i\varphi_3}} &
\end{quantikz}
}\\[8pt]
\includegraphics[width=\textwidth]{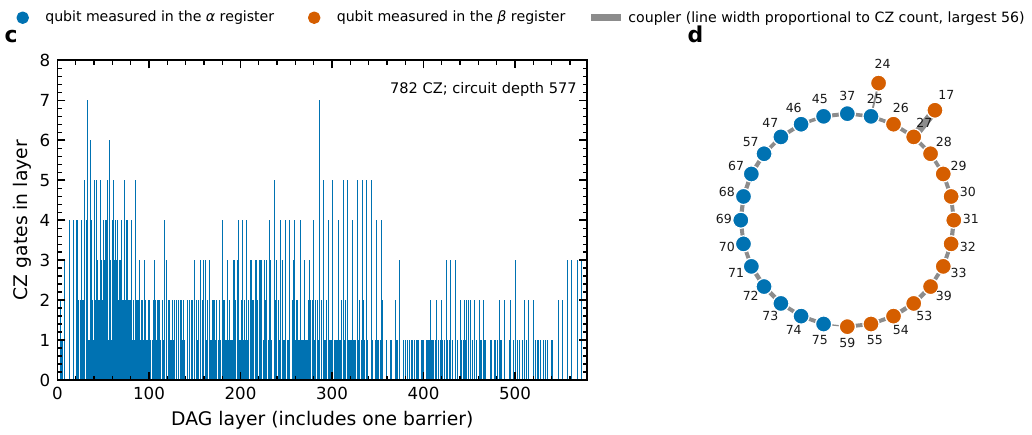}
\caption{Logical construction and executed thirty-qubit sampling circuit. \textbf{a}, A LUCJ layer acts on two spin registers. The optional $R(\eta)$ rotation belongs to the classically sampled tempering ensemble; execution uses $\eta=0$. \textbf{b}, Number-conserving Givens network. \textbf{c}, CZ gates per DAG layer, summing to 782. The 578 DAG layers include one barrier; the circuit depth is 577. \textbf{d}, Used physical couplers and terminal measurement registers (blue $\alpha$, orange $\beta$), with line width proportional to CZ count. The circular arrangement displays connectivity, not physical positions or a moving logical layout. Panels \textbf{a,b} illustrate four orbitals; \textbf{c,d} describe the executed fifteen-orbital circuit. The first eighteen native layers are shown separately in Fig.~\ref{SI-fig:isa}.}\label{SI-fig:lucj}\label{SI-fig:layout}
\end{figure}
\begin{table}[tbp]\centering\small
\caption{Executed native circuit on IBM Kingston. These counts describe the single compiled preparation distributed over 48 circuit units; the units do not establish independent execution episodes.}\label{SI-tab:gatecounts}
\begin{tabular}{rrrrrrr}\toprule
CZ & Depth & $\sqrt X$ & $R_z$ & $X$ & Shots & Runtime (s)\\\midrule
782 & 577 & 2,252 & 2,083 & 101 & 196,608 & 61\\\bottomrule
\end{tabular}\end{table}

The initial layout and final permutation do not by themselves recover logical labels at intermediate gates: $\mathrm{SWAP}_{01}\mathrm{CZ}_{12}\mathrm{SWAP}_{01}$ has the identity final permutation but acts as $\mathrm{CZ}_{02}$. A moving-layout trace is needed before assigning intermediate gate overhead to an orbital interaction. The executed circuit and operation schedule are included in the accompanying data and code.

\begin{figure}[tbp]\centering
\includegraphics[width=.94\textwidth]{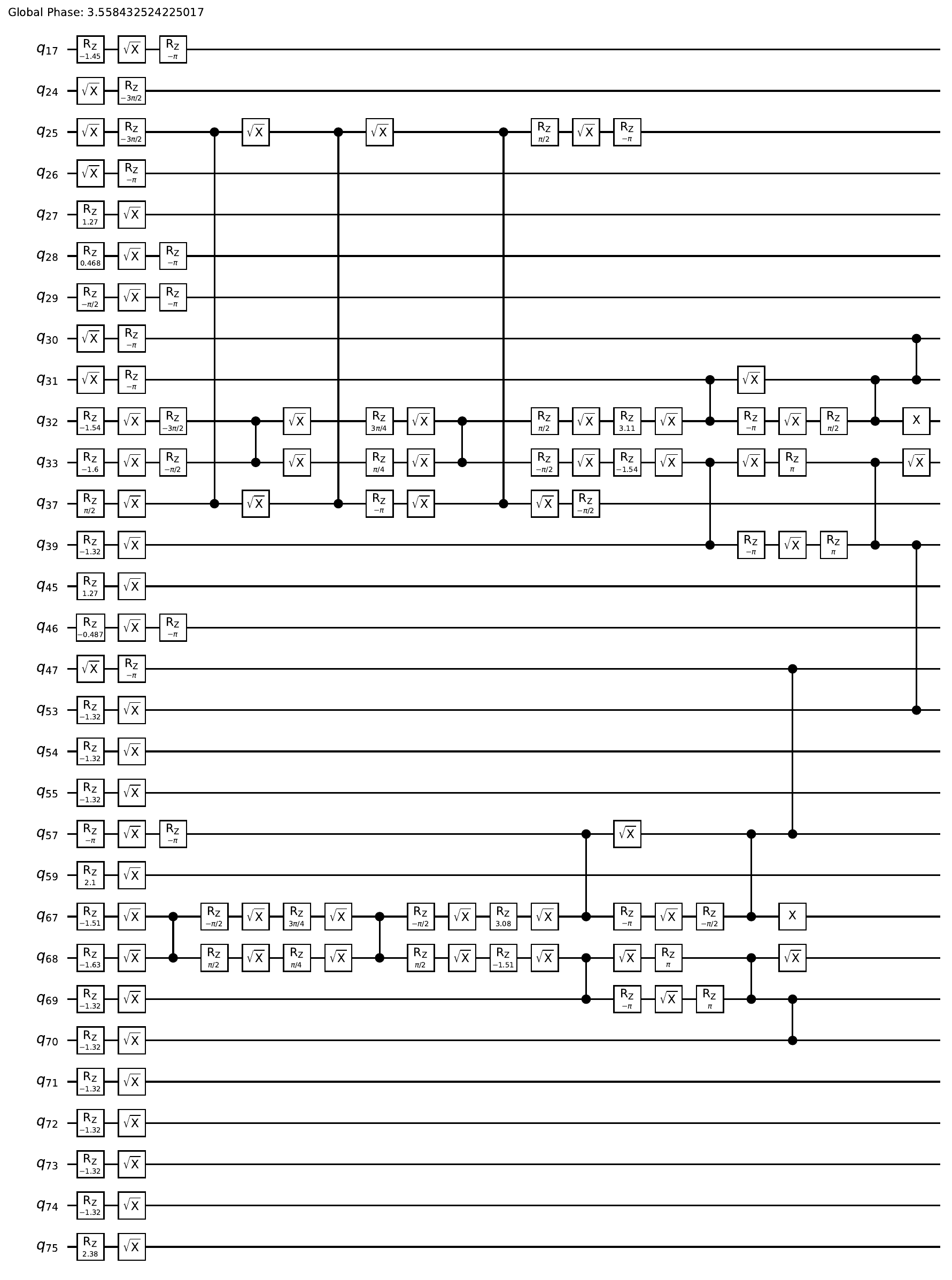}
\caption{First eighteen layers of the executed native circuit, with unused backend wires hidden. The backend register contains 156 wire slots, of which thirty are used. The full 782-CZ instruction schedule is supplied separately; this labelled excerpt is not the full circuit.}\label{SI-fig:isa}
\end{figure}

\begin{table}[tbp]\centering\small
\caption{Measured selection rates from the same original 196,608 shots. Intervals are nominal pointwise Wilson 95\% intervals under an independent Bernoulli-shot model, not drift- or calibration-corrected confidence statements.}
\label{SI-tab:rates}
\begin{tabular}{lrrr}\toprule
Condition & Retained shots & Fraction (\%) & Wilson interval (\%)\\\midrule
$N=14$ & 36,577 & 18.6040 & 18.4326--18.7766\\
$(N_\alpha,N_\beta)=(8,6)$ & 15,270 & 7.7667 & 7.6492--7.8859\\
$N=14$ and S20 support & 3,633 & 1.8478 & 1.7892--1.9083\\\bottomrule
\end{tabular}
\end{table}

\begin{table}[tbp]\centering\small
\caption{Executed IBM30 final measurement mapping. The spatial-orbital index $p$ is one-based; logical/classical and physical qubit indices are zero-based. Classical bits $p-1$ and $p+14$ retain the original logical orbital labels.}
\label{SI-tab:mapping}
\begin{tabular}{rrrrr}\toprule
$p$ & $\alpha$ logical/classical & $\alpha$ physical & $\beta$ logical/classical & $\beta$ physical\\\midrule
1 & 0 & 75 & 15 & 59 \\
2 & 1 & 74 & 16 & 55 \\
3 & 2 & 73 & 17 & 54 \\
4 & 3 & 72 & 18 & 53 \\
5 & 4 & 71 & 19 & 39 \\
6 & 5 & 70 & 20 & 33 \\
7 & 6 & 69 & 21 & 32 \\
8 & 7 & 68 & 22 & 31 \\
9 & 8 & 67 & 23 & 30 \\
10 & 9 & 57 & 24 & 29 \\
11 & 10 & 47 & 25 & 28 \\
12 & 11 & 46 & 26 & 27 \\
13 & 12 & 45 & 27 & 17 \\
14 & 13 & 37 & 28 & 26 \\
15 & 14 & 25 & 29 & 24 \\
\bottomrule\end{tabular}\end{table}

Counts retain their recorded multiplicity $c_b$. With bit zero at the right of a printed string,
\[
\widehat n_j={1\over S}\sum_b c_b b_j,\qquad
\widehat P(N=n)={1\over S}\sum_b c_b\mathbf1_{\sum_jb_j=n},\qquad S=196608.
\]
The Jordan--Wigner ordering is $\alpha_1,\ldots,\alpha_{15},\beta_1,\ldots,\beta_{15}$, while Qiskit prints $c_{29}\cdots c_0$. The terminal mapping is checked against the executed payload, and thirty one-hot tests verify the decoding. Occupations sum to $\langle N\rangle=14.4105987549$ and to exactly fourteen after conditioning. The measured number variance is 4.8877593705. These labels refer to the frozen VTZP active-orbital gauge, including the final UHF orbital rotation; they are not spin--orbit eigenstate populations.

Wilson intervals~\cite{Wilson1927} are pointwise Bernoulli-shot intervals. The aggregate count file contains no per-unit timestamps or complete contemporaneous assignment matrix, so these intervals do not quantify drift, shot correlation or detector-assignment uncertainty. Loss from the measured $N=14$ sector combines preparation, gate, relaxation and readout effects; it cannot be attributed solely to physical leakage. The terminal S20 filter sets the ten correlating-window bits to zero in addition to requiring $N=14$. It is a restriction on the recorded ensemble, not another hardware execution.
\begin{figure}[tbp]\centering\includegraphics[width=.86\textwidth]{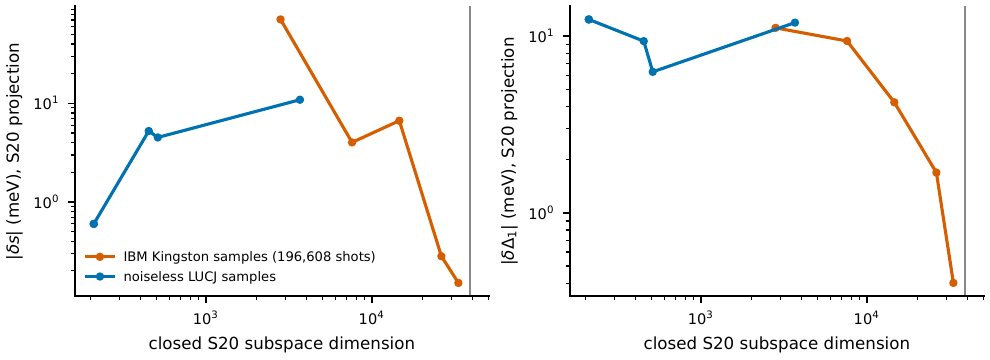}
\caption{Classically reconstructed S20 spectra from measured and noiseless sampler configurations. The full S20 dimension is marked. The errors are evaluated after selection, separately from the direct number observables in the main text.}\label{SI-fig:projection}
\end{figure}
{\scriptsize
\begin{longtable}{lrrrrrr}
\caption{Projection ladders in S20 from the executed and noiseless-sampler configurations. Energy errors are signed meV; each row uses the same source-matched VTZP reference.}\label{SI-tab:projectionladder}\\
\toprule
Samples & $D$ & $D/D_{20}$ & Configurations & $\delta\Delta$ & $\delta s$ & $\delta E_0$\\\midrule\endfirsthead
\toprule
Samples & $D$ & $D/D_{20}$ & Configurations & $\delta\Delta$ & $\delta s$ & $\delta E_0$\\\midrule\endhead
\bottomrule\endfoot
hardware & 2,802 & 0.0723 & 35 & $-$11.161 & 71.005 & 306.62 \\
 & 7,554 & 0.1949 & 71 & $-$9.401 & 4.015 & 81.29 \\
 & 14,552 & 0.3754 & 178 & $-$4.226 & 6.668 & 20.51 \\
 & 26,088 & 0.6731 & 357 & $-$1.691 & 0.281 & 6.14 \\
 & 33,020 & 0.8519 & 715 & $-$0.401 & 0.151 & 1.86 \\
\midrule
noiseless & 210 & 0.0054 & 4 & 12.456 & $-$0.599 & 947.78 \\
 & 210 & 0.0054 & 8 & 12.456 & $-$0.599 & 947.78 \\
 & 450 & 0.0116 & 21 & 9.385 & $-$5.242 & 916.00 \\
 & 510 & 0.0132 & 42 & 6.290 & 4.509 & 832.92 \\
 & 3,666 & 0.0946 & 84 & $-$11.944 & 10.880 & 151.96 \\

\end{longtable}
}

{\scriptsize
\begin{longtable}{lrrrrrrrr}
\caption{Direct measured-sample supports in S30 before full-space recovery. Energy errors and defects are in meV; residuals are in Hartree. The configuration counts include the declared core configurations.}\label{SI-tab:directsupports}\\
\toprule
Selection & Configurations & Shots & $D$ & $\delta\Delta$ & $\delta s$ & $d_E$ & $\delta E_0$ & $r_{\max}$\\\midrule\endfirsthead
\toprule
Selection & Configurations & Shots & $D$ & $\delta\Delta$ & $\delta s$ & $d_E$ & $\delta E_0$ & $r_{\max}$\\\midrule\endhead
\bottomrule\endfoot
$\ge15$ shots & 81 & 2,605 & 3,510 & $-$9.99 & 82.43 & 64.69 & 1175 & $3.0\times10^{-8}$ \\
$\ge10$ shots & 174 & 3,679 & 14,386 & $-$16.10 & 85.95 & 31.99 & 1015 & $2.8\times10^{-8}$ \\

\end{longtable}
}

\section{Selection controls and correction ladders}\label{SI-sec:ladders}
\paragraph{Complete-block ladder.} Table~\ref{SI-tab:ladder} gives the variational ladder for the S26 operator. The sampled starts become identical at 119,996 determinants and the unsampled start joins them at 479,999, so the repeated final results represent one common deterministic space rather than five independent confirmations of a sampling effect.

\begin{table}[h]\centering\small
\caption{Variational complete-block recovery for the S26 operator. Signed errors in meV; the sampled trajectory represents all five seeds from 119,996 determinants onward.}\label{SI-tab:ladder}
\begin{tabular}{rrrrr}\toprule
Determinants&$\delta\Delta$&$\delta s$&$\delta d_E$&$\delta E_0$\\\midrule
4,874&$-11.298$&13.135&0.3688&497.3\\
14,995&$-4.618$&1.092&0.2480&98.30\\
29,998&0.739&0.257&0.0542&47.49\\
59,998&$-0.544$&1.801&0.0437&26.34\\
119,996&$-0.301$&0.429&0.0146&12.81\\
239,996&$-0.189$&0.0092&0.0077&3.751\\
359,999&$-0.0359$&0.0424&0.0024&2.118\\
479,999&$-0.0494$&0.0335&0.0011&1.155\\
719,998&$-0.004287$&0.007720&0.000411&0.504\\\bottomrule
\end{tabular}
\end{table}

\begin{figure}[tbp]\centering\includegraphics[width=.65\textwidth]{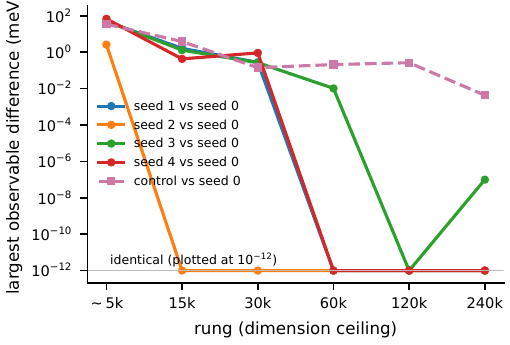}
\caption{Maximum observable difference from the first sampled trajectory at each S26 rung. Exact equality is shown at the $10^{-12}$ plotting floor. The no-sample control reaches the same final support.}\label{SI-fig:seed}
\end{figure}
\paragraph{Second-order corrections.} The twelve-root quasi-degenerate correction is the primary second-order estimator, with the diagonal Epstein--Nesbet form and energy extrapolation as secondary diagnostics. Table~\ref{SI-tab:pt2} shows that neither estimator improves every observable monotonically. Diagonal corrections preserve the diagonal entries of the effective matrix while the matrix estimate uses its eigenvalues; for an isolated two-state block an off-diagonal element increases the gap relative to the diagonal-only difference, since
\begin{equation}
\sqrt{(H^{\rm eff}_{11}-H^{\rm eff}_{22})^2+4|H^{\rm eff}_{12}|^2}\ \ge\ |H^{\rm eff}_{11}-H^{\rm eff}_{22}| ,
\end{equation}
but coupling to further roots can reverse this for a selected pair. For the computed matrices the isolated-block prediction agrees with the full corrected pair gap to $7\times10^{-5}$~meV, and no denominator magnitude below $0.84E_h$ occurs across the tested ladders.

\begin{table}[h]\centering\small
\caption{Source-matched second-order corrections for the S26 operator. Signed errors in meV relative to the same reference. EN: diagonal corrections; QD: diagonalized twelve-root effective matrix.}\label{SI-tab:pt2}
\begin{tabular}{rrrrr}\toprule
Determinants&Estimator&$\delta\Delta$&$\delta s$&$\delta d_E$\\\midrule
59,998&EN&$-0.023390$&$-0.098855$&$-0.000094$\\
59,998&QD&$-0.025167$&$-0.103397$&$+0.019824$\\
119,996&EN&$-0.039048$&$-0.018139$&$+0.006185$\\
119,996&QD&$-0.038779$&$-0.018167$&$+0.009733$\\
239,996&EN&$-0.012529$&$+0.010173$&$+0.000064$\\
239,996&QD&$-0.012408$&$+0.010152$&$+0.001265$\\
359,999&EN&$-0.012067$&$-0.002656$&$-0.000292$\\
359,999&QD&$-0.012063$&$-0.002660$&$+0.000396$\\
479,999&EN&$-0.002354$&$+0.006610$&$-0.000318$\\
479,999&QD&$-0.002353$&$+0.006608$&$-0.000239$\\
719,998&EN&$-0.000078$&$-0.000172$&$-0.000119$\\
719,998&QD&$-0.000078$&$-0.000172$&$-0.000114$\\\bottomrule
\end{tabular}
\end{table}

\paragraph{Representability and practical selection.} A compactness control uses the known four-state span: with its state matrix $V$, form $Q=V(V^\dagger V)^{-1/2}$, projector $P_\star=QQ^\dagger$ and determinant score $w_I=(P_\star)_{II}/4$, which removes the overlap defect of near-degenerate vectors and is invariant under rotations inside their span. Direct selection retains a prefix until the smallest eigenvalue of $Q^\dagger\Pi_SQ$ reaches a prescribed weight (Table~\ref{SI-tab:compact}). At 25,734 direct determinants the centroid and splitting error magnitudes are 0.014719 and 0.002645~meV, against 0.34904 and 0.003114~meV for a 26,580-determinant complete-ligand-hole member; at 31,472 they fall to 0.001475 and 0.000453~meV. Exact-reference information enters this selection, so it measures representability only.

\begin{table}[h]\centering\small
\caption{Reference-assisted compression at twenty spin orbitals. Signed centroid and splitting errors and the absolute pair defect, in meV. The selection target is omitted projector weight, not an energy guarantee.}\label{SI-tab:compact}
\begin{tabular}{lrrrrr}
\toprule
Selector & $1-\lambda_{\rm target}$ & $D$ & $\delta\Delta_1$ & $\delta s$ & $d_E$ \\
\midrule
Cartesian & 1e-05 & 29979 & 0.013839 & -0.161692 & 0.006996 \\
Cartesian & 1e-06 & 35457 & 0.005217 & -0.025105 & 0.001215 \\
Cartesian & 1e-07 & 37460 & 0.000525 & -0.002117 & 0.000371 \\
Direct & 1e-05 & 17915 & -0.139221 & 0.048523 & 0.012010 \\
Direct & 1e-06 & 25734 & -0.014719 & 0.002645 & 0.000893 \\
Direct & 1e-07 & 31472 & -0.001475 & 0.000453 & 0.000710 \\
\bottomrule
\end{tabular}

\end{table}

A separate practical control ranks blocks from approximate residuals alone. For $R=QHV$, minimax selection uses $\Tr(\Pi_{\max}R_b^\dagger R_b)/|b|$, where $\Pi_{\max}$ projects onto the largest-eigenvalue eigenspace of $R^\dagger R$ and is updated during greedy acquisition; the trace comparator uses $\Tr(R_b^\dagger R_b)/|b|$. Both start from 2,730 determinants with ceilings 6,000, 12,000, 24,000 and 36,000, and both first meet the joint target at 36,000 determinants, using 2,750 and 2,733 Hamiltonian products with signed errors of $(-5.10\times10^{-4},-3.65\times10^{-5},-2.04\times10^{-4})$ and $(-6.51\times10^{-4},-7.46\times10^{-5},-3.22\times10^{-5})$~meV.

\begin{figure}[tbp]\centering\includegraphics[width=.95\textwidth]{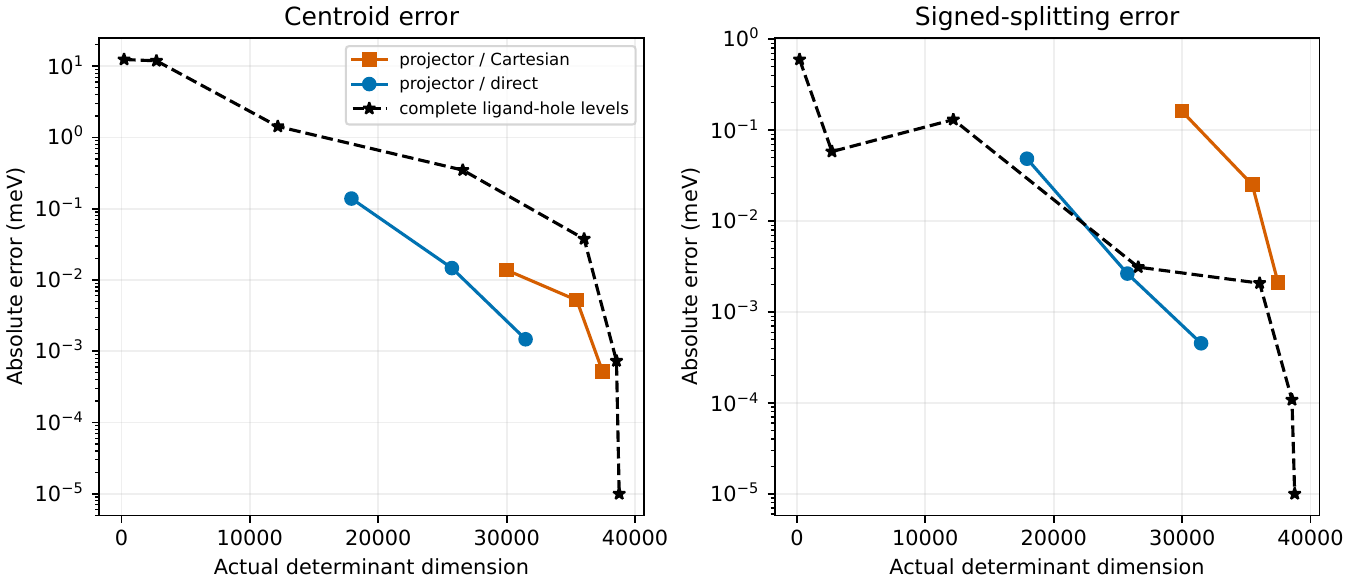}
\caption{S20 compact representability using exact-reference-assisted selection. The direct wrapper still applies the full S20 operator; retained determinant count alone does not measure end-to-end work. The plotting floor is $10^{-5}$ meV.}\label{SI-fig:compact}
\end{figure}\begin{figure}[tbp]\centering\includegraphics[width=\textwidth]{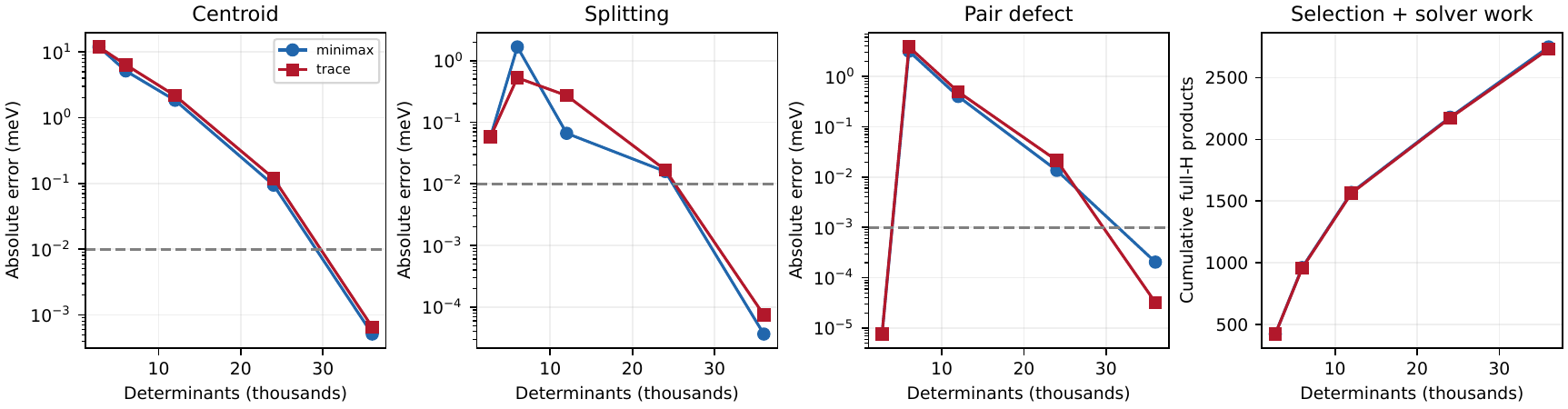}
\caption{Reference-independent residual acquisition. Nested spaces have decreasing variational ground energies, but the fine observables are nonmonotonic. Both rules first meet the joint target at 36,000 determinants, 7.12\% below the full space.}\label{SI-fig:independent}
\end{figure}
\paragraph{Exact-state Born controls.} The exact-state control uses five seeds and 192,512 samples per seed for ground-only and balanced four-state proposals. Balanced supports coincide with the circuit supports at 119,996 and 239,996 determinants, while two ground-only seeds do not. Ground-only and balanced medians tie at the 30k rung. The five-operator audit checks all 55 result records and 385 selected-index checkpoints, with mandatory cores of 2,730 and 2,352 determinants and first sampled ceilings of 3,999 and 2,996; Table~\ref{SI-tab:born} retains two cases in which the same added configurations help the centroid and worsen the splitting.

\begin{table}[h]\centering\small
\caption{First-rung absolute errors in meV. Each Born entry is the median balanced exact-state proposal. Both examples compare a 2,352-determinant unsampled core with a 2,996-determinant Born-selected space.}\label{SI-tab:born}
\begin{tabular}{lrrrr}\toprule
&\multicolumn{2}{c}{Centroid}&\multicolumn{2}{c}{Splitting}\\
Operator&No samples&Born&No samples&Born\\\midrule
K$_2$IrF$_6$&20.80517&3.94381&1.56110&10.95870\\
K$_2$IrCl$_6$&34.18248&8.97121&0.00012509&3.01660\\\bottomrule
\end{tabular}
\end{table}

\begin{figure}[tbp]\centering
\includegraphics[width=\textwidth]{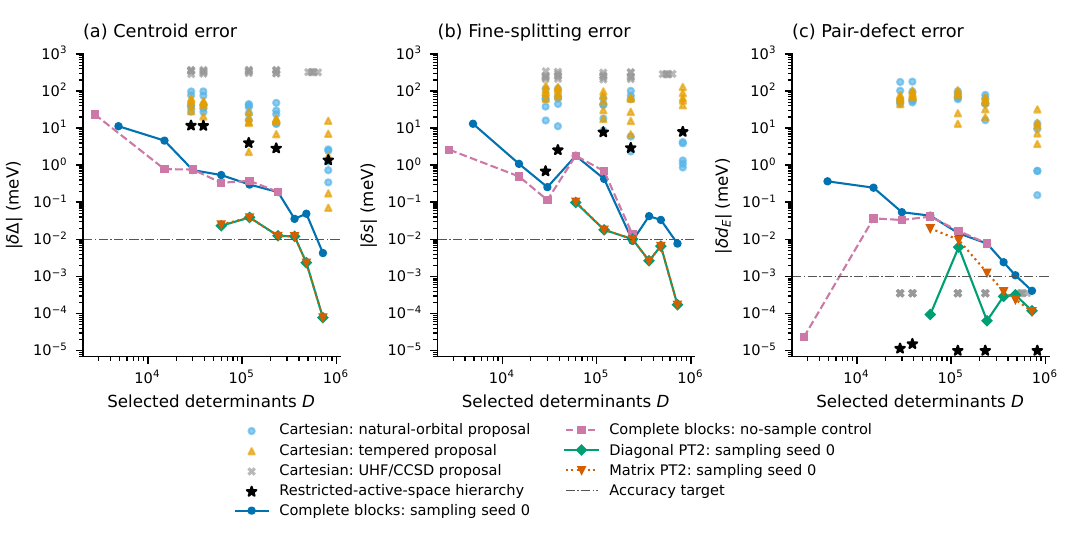}
\caption{Detailed S26 accuracy comparison corresponding to the upper row of main Fig.~\ref{fig:recovery}. The sampled points are the expanded Cartesian proposals; raw and random-control summaries are separately tabulated. Every plotted point and target endpoint lies within the displayed axes. The $10^{-5}$ meV floor is a display convention and does not assert resolved accuracy below that value.}\label{SI-fig:accuracy-detail}
\end{figure}

\subsection{Proposal definition and five-seed records}
For root $k$ and spin sector $s$, the repaired real spin-summed density uses weights $w_k=(1/2,1/6,1/6,1/6)$ and unnormalized sector blocks $v_{ks}$:
\[
\bar\gamma_s={\sum_{k=0}^3w_k\operatorname{Re}\gamma[v_{ks}]\over\sum_{k=0}^3w_k\|v_{ks}\|^2},\qquad
\operatorname{Re}\gamma[x+iy]=\gamma[x]+\gamma[y].
\]
The identity preserves phase invariance; the real conjugation-averaged density is an initializer, not the full complex SOC density. Its eigenvalues lie in $[0,2]$ and its trace is fourteen. The separately defined sector sampling weights are 0.3231292189, 0.3537142000 and 0.3231565811 for $(6,8),(7,7),(8,6)$, allocating 62,206, 68,094 and 62,212 of the 192,512 samples. These weights are not identified with the density weights.

UHF permits 800 iterations at $10^{-11}$ convergence with DIIS space twelve and up to six stability follow-ups. UCCSD permits 600 iterations at $10^{-9}$, with level shifts $(0,0.2,0.5,1.0)$ tried in that order; the independent repaired sectors converge at zero shift. The $(8,6)$ amplitudes follow by spin exchange of the $(6,8)$ amplitudes. Tempering applies $\exp(\eta K)$ to the final orbital rotations, with a seed-11 real antisymmetric Gaussian generator normalized in Frobenius norm and $\eta=0,0.4,0.8,1.2$. It is an orbital ensemble, not a material temperature. Largest-remainder allocation preserves 192,512 samples per replicate; member seeds are $10000r+97m+13$ for replicate $r$ and ensemble member $m$.

The Cartesian RAS$(h,p)$ comparator limits holes in orbitals 0--4 and particles in 10--12 separately in each spin string. It differs from a bound on total holes after combining both spin strings. Expansion adds single occupied-to-virtual replacements with the fixed random ordering. Actual dimensions can overshoot a nominal ceiling by one string; repeated exhausted-pool rows are identical selections, not independent samples. The original exact-dimension comparisons lacked the required matched five-seed groups and remain unevaluated. Subsequent actual-dimension comparisons are descriptive.
\begin{table}[tbp]\centering\scriptsize
\caption{Deterministic S26 RAS comparators. The elapsed seconds are solver timings from their source jobs, not complete preparation costs or a platform-normalized benchmark. Energy errors and pair defects are in meV.}\label{SI-tab:ras}
\begin{tabular}{lrrrrrr}
\toprule
RAS & $D$ & $\delta\Delta_1$ & $\delta s$ & $d_E$ & Matvecs & Seconds \\
\midrule
RAS(2,0) & 28680 & 11.746854 & -0.691181 & 0.000342 & 494 & 92.2 \\
RAS(5,0) & 38760 & 11.606540 & 2.565955 & 0.000338 & 535 & 114.5 \\
RAS(1,1) & 117555 & 3.989695 & -7.797043 & 0.000358 & 434 & 156.5 \\
RAS(1,2) & 229839 & 2.857004 & -2.938526 & 0.000354 & 435 & 236.0 \\
RAS(2,1) & 820035 & 1.373947 & -7.965047 & 0.000363 & 453 & 474.2 \\
\bottomrule
\end{tabular}

\end{table}

{\scriptsize
\begin{longtable}{lllrrrrrr}
\caption{Five-seed Cartesian summaries. Fixed, natural-orbital and tempered proposals are denoted v1, nat and temp in the source records. Dimensions are actual median dimensions; reached counts attainment of the nominal dimension, not spectral success.}\label{SI-tab:cartesian}\\
\toprule
Proposal & Variant & Target & $D$ & Median $|\delta s|$ & Range & Median $|\delta\Delta|$ & $d_E$ range & Reached\\\midrule\endfirsthead
\toprule
Proposal & Variant & Target & $D$ & Median $|\delta s|$ & Range & Median $|\delta\Delta|$ & $d_E$ range & Reached\\\midrule\endhead
\bottomrule\endfoot
nat & expanded & RAS(2,0) & 28,736 & 61.407 & 16.146--112.657 & 40.701 & 45.158--175.970 & 5/5 \\
nat & expanded & RAS(5,0) & 38,804 & 64.348 & 11.288--115.832 & 42.765 & 49.469--179.797 & 5/5 \\
nat & expanded & RAS(1,1) & 117,728 & 42.518 & 8.613--63.448 & 36.998 & 60.304--99.005 & 5/5 \\
nat & expanded & RAS(1,2) & 230,217 & 60.283 & 2.346--101.413 & 23.811 & 16.424--79.046 & 5/5 \\
nat & expanded & RAS(2,1) & 820,339 & 1.345 & 0.870--4.219 & 1.259 & 0.157--13.319 & 5/5 \\
nat & raw & RAS(2,0) & 5,205 & 105.603 & 1.951--135.230 & 57.108 & 51.571--177.504 & 0/5 \\
nat & raw & RAS(5,0) & 5,205 & 105.603 & 1.951--135.230 & 57.108 & 51.571--177.504 & 0/5 \\
nat & raw & RAS(1,1) & 5,205 & 105.603 & 1.951--135.230 & 57.108 & 51.571--177.504 & 0/5 \\
nat & raw & RAS(1,2) & 5,205 & 105.603 & 1.951--135.230 & 57.108 & 51.571--177.504 & 0/5 \\
nat & raw & RAS(2,1) & 5,205 & 105.603 & 1.951--135.230 & 57.108 & 51.571--177.504 & 0/5 \\
temp & expanded & RAS(2,0) & 28,826 & 91.210 & 62.599--139.787 & 52.279 & 44.579--78.396 & 5/5 \\
temp & expanded & RAS(5,0) & 38,885 & 105.809 & 72.138--129.148 & 48.107 & 67.296--103.928 & 5/5 \\
temp & expanded & RAS(1,1) & 117,740 & 54.337 & 17.659--98.188 & 14.637 & 13.191--105.520 & 5/5 \\
temp & expanded & RAS(1,2) & 229,997 & 27.561 & 6.845--67.418 & 16.861 & 19.666--69.667 & 5/5 \\
temp & expanded & RAS(2,1) & 820,268 & 65.450 & 41.309--128.751 & 1.758 & 3.728--32.180 & 5/5 \\
temp & raw & RAS(2,0) & 28,792 & 73.500 & 46.712--105.985 & 12.107 & 71.986--118.698 & 5/5 \\
temp & raw & RAS(5,0) & 38,845 & 77.157 & 73.278--91.015 & 5.013 & 108.348--130.260 & 5/5 \\
temp & raw & RAS(1,1) & 117,725 & 39.876 & 29.154--45.604 & 11.611 & 27.198--56.241 & 5/5 \\
temp & raw & RAS(1,2) & 230,116 & 82.820 & 13.736--99.043 & 5.564 & 32.285--71.720 & 5/5 \\
temp & raw & RAS(2,1) & 459,672 & 98.055 & 3.340--136.863 & 4.862 & 11.484--49.562 & 0/5 \\
v1 & expanded & RAS(2,0) & 28,712 & 241.774 & 210.839--342.259 & 352.775 & 0.000--0.000 & 5/5 \\
v1 & expanded & RAS(5,0) & 38,890 & 258.510 & 212.984--332.132 & 341.618 & 0.000--0.000 & 5/5 \\
v1 & expanded & RAS(1,1) & 117,684 & 254.468 & 205.478--314.711 & 344.313 & 0.000--0.000 & 5/5 \\
v1 & expanded & RAS(1,2) & 229,994 & 246.374 & 209.223--324.781 & 349.708 & 0.000--0.000 & 5/5 \\
v1 & expanded & RAS(2,1) & 559,036 & 286.581 & 282.301--291.240 & 322.904 & 0.000--0.000 & 0/5 \\
v1 & raw & RAS(2,0) & 2,870 & 263.938 & 217.742--302.702 & 337.999 & 0.000--0.000 & 0/5 \\
v1 & raw & RAS(5,0) & 2,870 & 263.938 & 217.742--302.702 & 337.999 & 0.000--0.000 & 0/5 \\
v1 & raw & RAS(1,1) & 2,870 & 263.938 & 217.742--302.702 & 337.999 & 0.000--0.000 & 0/5 \\
v1 & raw & RAS(1,2) & 2,870 & 263.938 & 217.742--302.702 & 337.999 & 0.000--0.000 & 0/5 \\
v1 & raw & RAS(2,1) & 2,870 & 263.938 & 217.742--302.702 & 337.999 & 0.000--0.000 & 0/5 \\

\end{longtable}
}

{\scriptsize
\begin{longtable}{lrrrrrrr}
\caption{Complete-block S26 ladders for every sampling seed and the unsampled control through the 240k rung. Signed energy errors are in meV. CSR counts the stored sparse selected Hamiltonian, not the complete workflow peak memory.}\label{SI-tab:allseeds}\\
\toprule
Start & $D$ & $\delta\Delta$ & $\delta s$ & $\delta d_E$ & $\delta E_0$ & $r_{\max}$ ($E_h$) & CSR (GB)\\\midrule\endfirsthead
\toprule
Start & $D$ & $\delta\Delta$ & $\delta s$ & $\delta d_E$ & $\delta E_0$ & $r_{\max}$ ($E_h$) & CSR (GB)\\\midrule\endhead
\bottomrule\endfoot
seed0 & 4,874 & $-$11.2982 & 13.1353 & 0.36876 & 497.309 & $9.3\times10^{-10}$ & 0.02 \\
 & 14,995 & $-$4.6179 & 1.0920 & 0.24800 & 98.304 & $7.4\times10^{-10}$ & 0.09 \\
 & 29,998 & 0.7390 & 0.2569 & 0.05415 & 47.495 & $8.7\times10^{-10}$ & 0.22 \\
 & 59,998 & $-$0.5443 & 1.8006 & 0.04366 & 26.339 & $7.9\times10^{-10}$ & 0.53 \\
 & 119,996 & $-$0.3010 & 0.4286 & 0.01462 & 12.808 & $7.8\times10^{-10}$ & 1.28 \\
 & 239,996 & $-$0.1893 & 0.0092 & 0.00774 & 3.751 & $1.0\times10^{-9}$ & 3.23 \\
\midrule
seed1 & 4,707 & $-$6.4173 & 61.8369 & 0.60763 & 569.157 & $8.3\times10^{-10}$ & 0.02 \\
 & 14,993 & $-$3.0008 & 1.3348 & 0.25639 & 97.960 & $7.3\times10^{-10}$ & 0.09 \\
 & 30,000 & 1.0145 & 0.0658 & 0.05315 & 47.389 & $8.1\times10^{-10}$ & 0.22 \\
 & 59,998 & $-$0.5443 & 1.8006 & 0.04366 & 26.339 & $7.7\times10^{-10}$ & 0.53 \\
 & 119,996 & $-$0.3010 & 0.4286 & 0.01462 & 12.808 & $7.8\times10^{-10}$ & 1.28 \\
 & 239,996 & $-$0.1893 & 0.0092 & 0.00774 & 3.751 & $8.2\times10^{-10}$ & 3.23 \\
\midrule
seed2 & 4,866 & $-$10.7685 & 10.5287 & 0.31143 & 505.788 & $7.3\times10^{-10}$ & 0.02 \\
 & 14,995 & $-$4.6179 & 1.0920 & 0.24800 & 98.304 & $7.7\times10^{-10}$ & 0.09 \\
 & 29,998 & 0.7390 & 0.2569 & 0.05415 & 47.495 & $8.7\times10^{-10}$ & 0.22 \\
 & 59,998 & $-$0.5443 & 1.8006 & 0.04366 & 26.339 & $8.1\times10^{-10}$ & 0.53 \\
 & 119,996 & $-$0.3010 & 0.4286 & 0.01462 & 12.808 & $7.8\times10^{-10}$ & 1.28 \\
 & 239,996 & $-$0.1893 & 0.0092 & 0.00774 & 3.751 & $8.9\times10^{-10}$ & 3.23 \\
\midrule
seed3 & 4,674 & $-$4.3104 & 63.8709 & 0.58716 & 642.115 & $6.7\times10^{-10}$ & 0.02 \\
 & 14,996 & $-$3.3189 & 1.9348 & 0.17312 & 96.395 & $9.6\times10^{-10}$ & 0.09 \\
 & 29,996 & 1.0035 & 0.0695 & 0.05349 & 47.395 & $8.2\times10^{-10}$ & 0.22 \\
 & 60,000 & $-$0.5440 & 1.8109 & 0.04363 & 26.344 & $8.1\times10^{-10}$ & 0.53 \\
 & 119,996 & $-$0.3010 & 0.4286 & 0.01462 & 12.808 & $9.7\times10^{-10}$ & 1.28 \\
 & 239,996 & $-$0.1893 & 0.0092 & 0.00774 & 3.751 & $7.5\times10^{-10}$ & 3.23 \\
\midrule
seed4 & 4,866 & $-$4.7669 & $-$54.7188 & 0.34312 & 564.716 & $9.3\times10^{-10}$ & 0.02 \\
 & 14,993 & $-$4.7724 & 0.6640 & 0.24058 & 98.034 & $6.0\times10^{-10}$ & 0.09 \\
 & 29,996 & 0.8777 & $-$0.6565 & 0.05262 & 47.607 & $8.4\times10^{-10}$ & 0.22 \\
 & 59,998 & $-$0.5443 & 1.8006 & 0.04366 & 26.339 & $7.9\times10^{-10}$ & 0.53 \\
 & 119,996 & $-$0.3010 & 0.4286 & 0.01462 & 12.808 & $7.9\times10^{-10}$ & 1.28 \\
 & 239,996 & $-$0.1893 & 0.0092 & 0.00774 & 3.751 & $8.0\times10^{-10}$ & 3.23 \\
\midrule
control & 2,730 & 23.5259 & 2.6241 & $-$0.00002 & 1225.979 & $6.6\times10^{-10}$ & 0.01 \\
control & 14,990 & $-$0.7855 & 0.4989 & 0.03691 & 121.177 & $7.6\times10^{-10}$ & 0.09 \\
control & 29,996 & 0.7662 & 0.1155 & 0.03341 & 48.941 & $8.0\times10^{-10}$ & 0.22 \\
control & 59,997 & $-$0.3362 & 1.8101 & 0.04107 & 26.352 & $8.7\times10^{-10}$ & 0.53 \\
control & 119,999 & $-$0.3804 & 0.6921 & 0.01690 & 12.696 & $8.0\times10^{-10}$ & 1.27 \\
control & 239,997 & $-$0.1912 & 0.0135 & 0.00776 & 3.756 & $8.7\times10^{-10}$ & 3.24 \\

\end{longtable}
}

{\scriptsize
\begin{longtable}{lrrrrrrr}
\caption{Continuation of the complete-block ladders. All five seeds remain recorded even when their selected arrays coincide; they are not counted as independent material instances.}\label{SI-tab:continuation}\\
\toprule
Start & $D$ & $\delta\Delta$ & $\delta s$ & $\delta d_E$ & $\delta E_0$ & $r_{\max}$ ($E_h$) & CSR (GB)\\\midrule\endfirsthead
\toprule
Start & $D$ & $\delta\Delta$ & $\delta s$ & $\delta d_E$ & $\delta E_0$ & $r_{\max}$ ($E_h$) & CSR (GB)\\\midrule\endhead
\bottomrule\endfoot
seed0 & 359,999 & $-0.035867$ & $0.042429$ & $0.002425$ & $2.118324$ & $8.03\times10^{-10}$ & 5.61 \\
seed0 & 479,999 & $-0.049361$ & $0.033545$ & $0.001077$ & $1.154579$ & $9.40\times10^{-10}$ & 7.96 \\
seed0 & 719,998 & $-0.004287$ & $0.007720$ & $0.000411$ & $0.504430$ & $8.18\times10^{-10}$ & 13.32 \\
seed1 & 359,999 & $-0.035867$ & $0.042429$ & $0.002425$ & $2.118324$ & $8.30\times10^{-10}$ & 5.61 \\
seed1 & 479,999 & $-0.049361$ & $0.033545$ & $0.001077$ & $1.154579$ & $9.11\times10^{-10}$ & 7.96 \\
seed1 & 719,998 & $-0.004287$ & $0.007720$ & $0.000411$ & $0.504430$ & $8.19\times10^{-10}$ & 13.32 \\
seed2 & 359,999 & $-0.035867$ & $0.042429$ & $0.002425$ & $2.118324$ & $7.97\times10^{-10}$ & 5.61 \\
seed2 & 479,999 & $-0.049361$ & $0.033545$ & $0.001077$ & $1.154579$ & $7.61\times10^{-10}$ & 7.96 \\
seed2 & 719,998 & $-0.004287$ & $0.007720$ & $0.000411$ & $0.504430$ & $8.23\times10^{-10}$ & 13.32 \\
seed3 & 359,999 & $-0.035867$ & $0.042429$ & $0.002425$ & $2.118324$ & $8.28\times10^{-10}$ & 5.61 \\
seed3 & 479,999 & $-0.049361$ & $0.033545$ & $0.001077$ & $1.154579$ & $9.54\times10^{-10}$ & 7.96 \\
seed3 & 719,998 & $-0.004287$ & $0.007720$ & $0.000411$ & $0.504430$ & $8.15\times10^{-10}$ & 13.32 \\
seed4 & 359,999 & $-0.035867$ & $0.042429$ & $0.002425$ & $2.118324$ & $8.29\times10^{-10}$ & 5.61 \\
seed4 & 479,999 & $-0.049361$ & $0.033545$ & $0.001077$ & $1.154579$ & $7.49\times10^{-10}$ & 7.96 \\
seed4 & 719,998 & $-0.004287$ & $0.007720$ & $0.000411$ & $0.504430$ & $8.13\times10^{-10}$ & 13.32 \\
baseline & 359,997 & $-0.036393$ & $0.041739$ & $0.002425$ & $2.118815$ & $9.44\times10^{-10}$ & 5.61 \\
baseline & 479,999 & $-0.049361$ & $0.033545$ & $0.001077$ & $1.154579$ & $7.80\times10^{-10}$ & 7.96 \\
baseline & 719,998 & $-0.004287$ & $0.007720$ & $0.000411$ & $0.504430$ & $8.26\times10^{-10}$ & 13.32 \\

\end{longtable}
}

{\scriptsize
\begin{longtable}{rrrrrrr}
\caption{Pair gaps in meV: the full twelve-root diagonalization versus $\sqrt{d^2+4|c|^2}$ for its isolated two-state block. The isolated-block inequality is not a theorem about an arbitrary pair coupled to other roots.}\label{SI-tab:pairblock}\\
\toprule
$D$ & EN gap & QD gap & Isolated-pair gap & Difference & $|c|$ & EN$-$diagonal\\\midrule\endfirsthead
\toprule
$D$ & EN gap & QD gap & Isolated-pair gap & Difference & $|c|$ & EN$-$diagonal\\\midrule\endhead
\bottomrule\endfoot
59,998 & $2.593\times10^{-4}$ & $2.018\times10^{-2}$ & $2.024\times10^{-2}$ & $6.7\times10^{-5}$ & $1.012\times10^{-2}$ & 0 \\
119,996 & $6.539\times10^{-3}$ & $1.009\times10^{-2}$ & $1.006\times10^{-2}$ & $3.0\times10^{-5}$ & $3.820\times10^{-3}$ & 0 \\
239,996 & $4.175\times10^{-4}$ & $1.618\times10^{-3}$ & $1.609\times10^{-3}$ & $9.4\times10^{-6}$ & $7.769\times10^{-4}$ & 0 \\
359,999 & $6.131\times10^{-5}$ & $7.494\times10^{-4}$ & $7.498\times10^{-4}$ & $4.0\times10^{-7}$ & $3.737\times10^{-4}$ & 0 \\
479,999 & $3.565\times10^{-5}$ & $1.140\times10^{-4}$ & $1.141\times10^{-4}$ & $6.7\times10^{-8}$ & $5.419\times10^{-5}$ & 0 \\
719,998 & $2.341\times10^{-4}$ & $2.390\times10^{-4}$ & $2.390\times10^{-4}$ & $1.2\times10^{-8}$ & $2.409\times10^{-5}$ & 0 \\

\end{longtable}
}

For example, a three-state matrix with diagonal $(0,1,2)$ and coupling 0.9 only between the second and third states has lowest gap 0.47044, below its diagonal gap of one. This counterexample separates the valid isolated-pair identity from the measured twelve-root agreement. Source-matched Table~\ref{SI-tab:pt2}, rather than an inconsistent older intermediate table, defines the adopted correction errors.

\section{Family cohorts, projectors and resources}\label{SI-sec:family}
The cohorts overlap as listed in Table~\ref{SI-tab:cohorts}, so trajectories, perturbed operators and distinct compounds are counted separately. The two additional compounds of the prospective confirmation are algorithm holdouts rather than blinded material predictions. An independent source check on centred one-electron spectra gives differences of $0.00511055E_h$ between Cs$_2$IrF$_6$ and K$_2$IrF$_6$, and $0.0487055$ and $0.184543E_h$ between K$_2$OsCl$_6$ and the two $d^4$ development compounds, which excludes a common orbital-unitary-plus-scalar identification of those one-electron matrices.

\begin{table}[h]\centering\small
\caption{Relationship between the family datasets. Spin--orbit (SOC) and crystal-field (CF) perturbations generate operator variants of the same compounds.}\label{SI-tab:cohorts}
\begin{tabular}{p{.19\textwidth}p{.49\textwidth}p{.22\textwidth}}\toprule
Study & Operators & Role and size\\\midrule
Spectral and projector recovery & Ba$_2$YIrO$_6$, K$_2$RuCl$_6$, K$_2$IrF$_6$, K$_2$IrCl$_6$ & Four operators, 44 trajectories\\
Exact-Born proposals & The same four compounds plus LiIrF$_6$ at twenty spin orbitals & Five operators, 55 trajectories\\
Prospective correction & The four recovery compounds at $(0.9,+0.0005E_h)$ and $(1.1,-0.0005E_h)$, plus K$_2$OsCl$_6$ and Cs$_2$IrF$_6$ unperturbed & Ten operators, two starts each\\
Candidate endpoints & K$_2$OsBr$_6$ and K$_2$IrBr$_6$ & Two operators, four starts\\\bottomrule
\end{tabular}
\end{table}

For equal-rank projectors $P=UU^\dagger$ and $Q=VV^\dagger$ the principal angles~\cite{BjorckGolub1973,DavisKahan1970} give
\begin{align}
\|P-Q\|_2&=\max_i\sin\theta_i, & 1-\Tr(PQ)/r&=r^{-1}\textstyle\sum_i\sin^2\theta_i,\nonumber\\
D(P/r,Q/r)&=r^{-1}\textstyle\sum_i\sin\theta_i, & F(P/r,Q/r)&=\big(r^{-1}\textstyle\sum_i\cos\theta_i\big)^2 ,
\end{align}
with low-manifold ranks four for $d^4$ and six for $d^5$; ground and first-excited manifolds are also checked separately. The minimum mean low-manifold overlap is 0.9999998008, the worst exact-reference projector distance 0.00050858 and the worst final pair distance 0.00016045. The registered between-seed Jaccard-distance ratios are 0.018049, 0.032498, 0.016521 and 0.0034361 for the four operators, and a post-hoc null preserving complete occupation blocks gives 0.018044, 0.032484, 0.016536 and 0.0034325 over 200 realizations per operator.

First spectral-passing enrichment work counts are 618, 534, 821 and 684 native products, while the final saved vectors correspond to 666, 642, 821 and 696 products, so the independently checked final projectors belong to the saved endpoints rather than to the cheaper first-passing intermediates. The ten-operator confirmation recontracts 120 exact-reference vectors; its repair endpoints were not saved, which is why the bromide experiment stores and recontracts 96 endpoint and 24 reference vectors. In that experiment the fixed four-block, matrix PT2, diagonal PT2 and 93\%-selected routes each pass four of four cases against none of four for the raw 62\% starts, and the variational endpoint uses at most sixty additional products per start with the full common prefix charged to every route.

\subsection{Local family spectra and their distinct source lineage}
\begin{table}[tbp]\centering\small
\caption{Nine-compound PBEh025 local development set, in meV. These are separate operators from the VTZP LiIrF$_6$ quantum-sampling hierarchy. For $d^4$ the signed contrast uses the declared axis convention; for $d^5$ it is the ordered separation of two excited doublets. Near-zero defects are left as calculated, without imposing cubic symmetry.}\label{SI-tab:familycontext}
\begin{tabular}{llrr}
\toprule
Compound & Filling & Excitation centroid (meV) & Fine splitting (meV) \\
\midrule
$\mathrm{Ba_2YIrO_6}$ & $d^4$ & 411.95877 & -0.000260 \\
$\mathrm{K_2OsCl_6}$ & $d^4$ & 349.97924 & -0.000287 \\
$\mathrm{K_2OsBr_6}$ & $d^4$ & 342.53435 & 0.000285 \\
$\mathrm{K_2RuCl_6}$ & $d^4$ & 78.58176 & -0.000328 \\
$\mathrm{LiIrF_6}$ & $d^4$ & 481.32612 & 12.275597 \\
$\mathrm{K_2IrF_6}$ & $d^5$ & 890.09668 & 7.042285 \\
$\mathrm{Cs_2IrF_6}$ & $d^5$ & 896.15519 & 8.724665 \\
$\mathrm{K_2IrCl_6}$ & $d^5$ & 726.64364 & 0.001542 \\
$\mathrm{K_2IrBr_6}$ & $d^5$ & 706.22433 & 0.001111 \\
\bottomrule
\end{tabular}

\end{table}
The set contains eight halides and the oxide Ba$_2$YIrO$_6$. Its nine compounds provide local spectral context, not nine independent hardware executions or nine blind algorithm tests. In particular, the $78.58$ meV Ru excitation motivates interaction modelling but alone does not establish a collective instability. The tiny convention-selected OsBr contrast does not establish a physical axial sign.

\begin{figure}[tbp]\centering
\includegraphics[width=.93\textwidth]{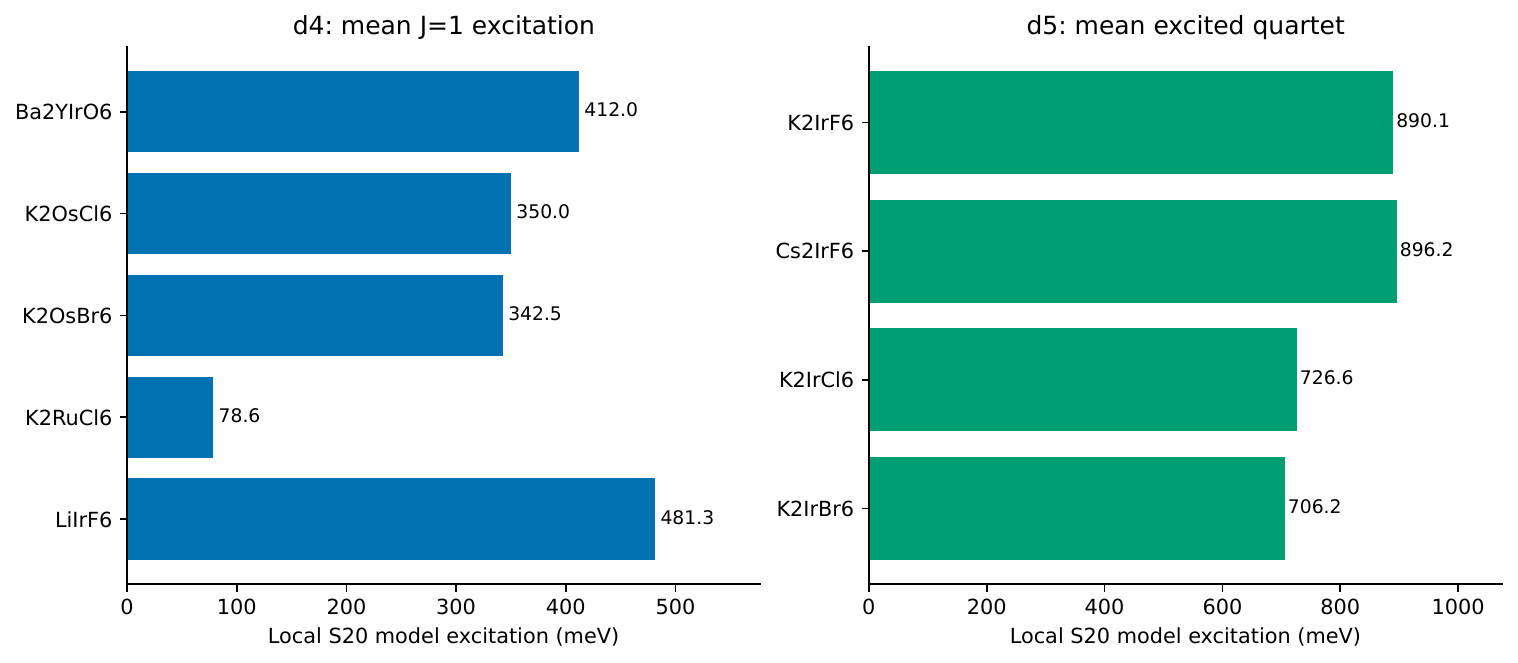}
\caption{PBEh025 family excitation context. The $d^4$ and $d^5$ panels describe different local manifolds and splitting definitions. The VTZP LiIrF$_6$ reference hierarchy used for the IBM reconstruction is tabulated separately.}\label{SI-fig:familycontext}
\end{figure}
\begin{figure}[tbp]\centering\includegraphics[width=\textwidth]{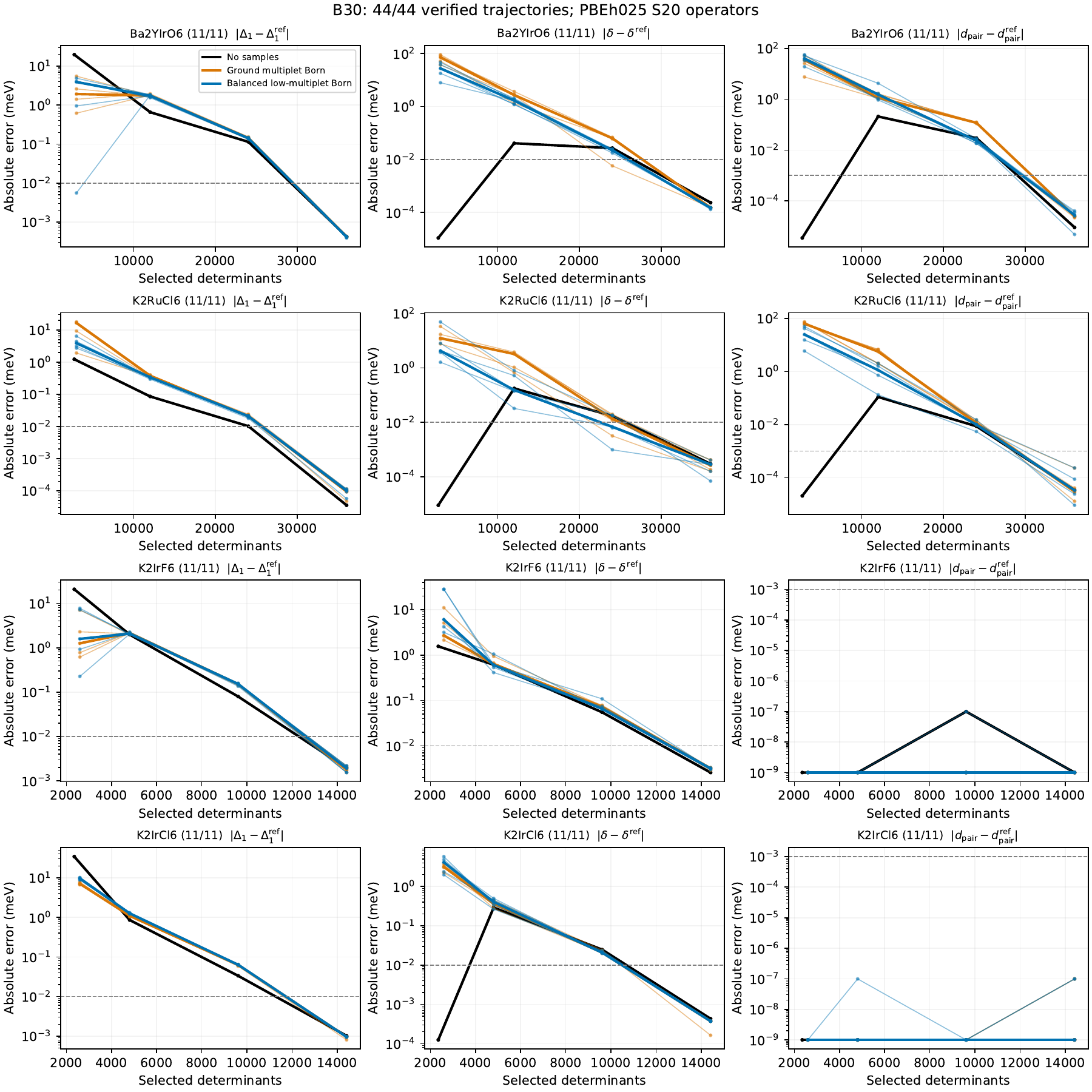}
\caption{Family spectral recovery for all 44 trajectories. Individual starts and their medians are shown against the same three tolerances used for LiIrF$_6$. Every final case passes; the plotted lower rungs retain their measured errors. Determinant dimensions describe selected supports, not the dense vectors used by the alternative enrichment route.}\label{SI-fig:family_accuracy}
\end{figure}\begin{figure}[tbp]\centering\includegraphics[width=\textwidth]{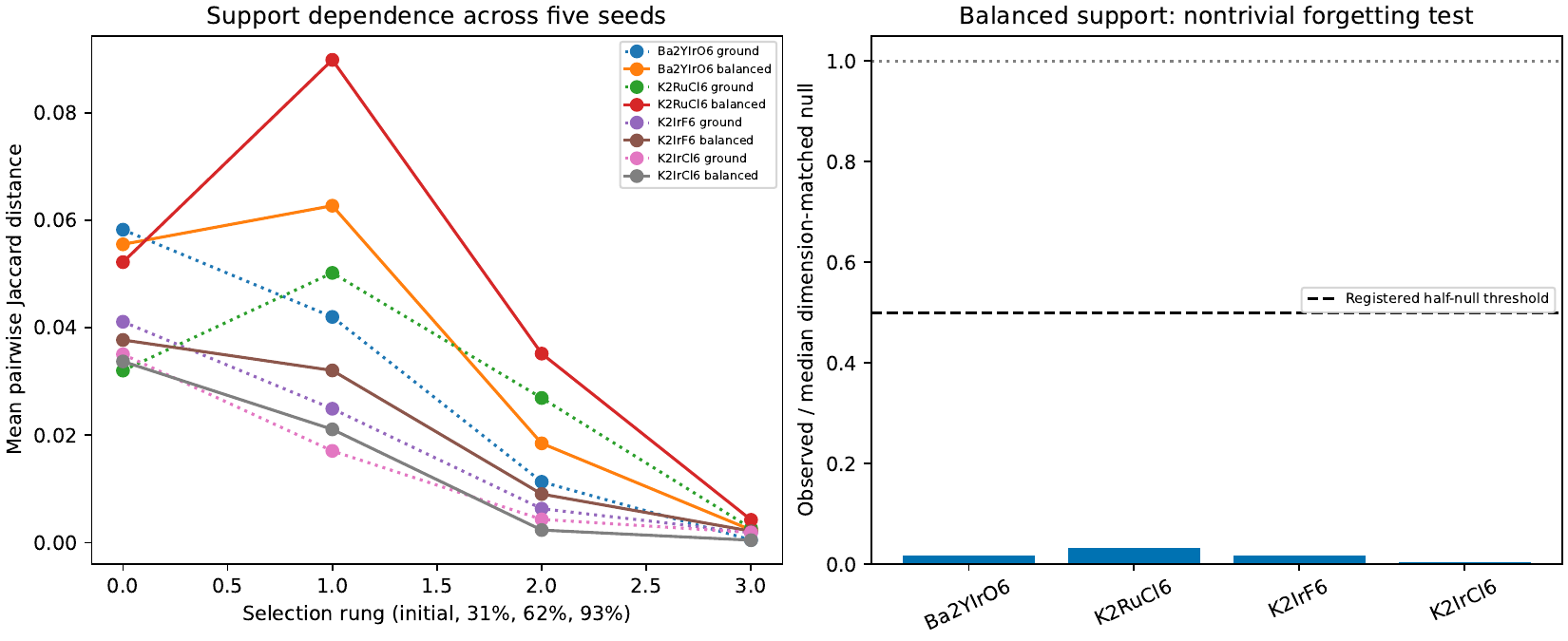}
\caption{Support distances and the registered matched-growth null. The high overlap is quantified against a null with the same nominal size. It is subsequently tested using the physical low-energy projectors rather than equated with state fidelity.}\label{SI-fig:supportnull}
\end{figure}\begin{figure}[tbp]\centering\includegraphics[width=.96\textwidth]{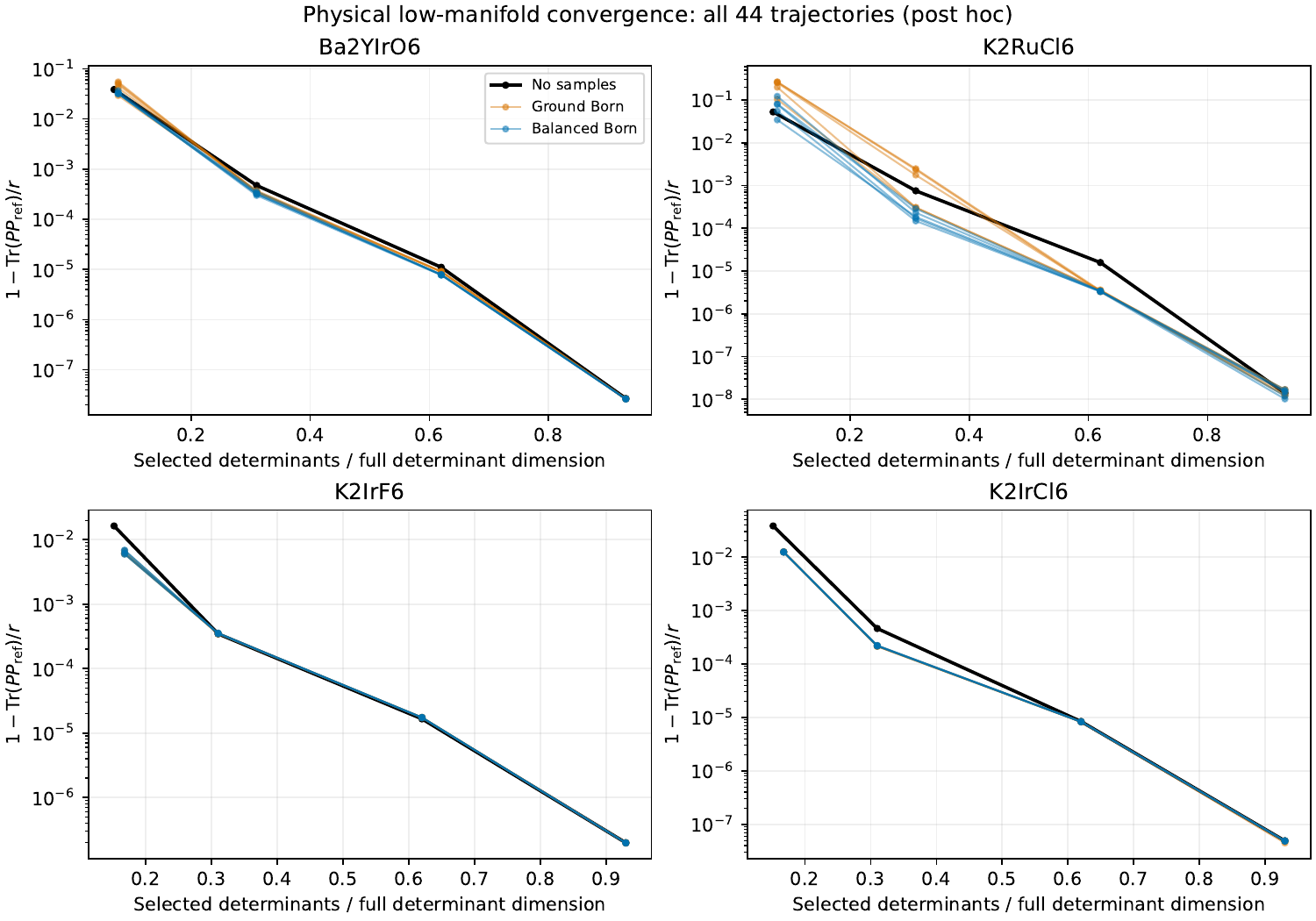}
\caption{Whole-manifold projector convergence in all 44 trajectories. Eigenvectors are embedded into the same full determinant basis before comparison. Internal phase choices inside nearly degenerate manifolds do not affect these metrics.}\label{SI-fig:projectorprogress}
\end{figure}\begin{figure}[tbp]\centering\includegraphics[width=\textwidth]{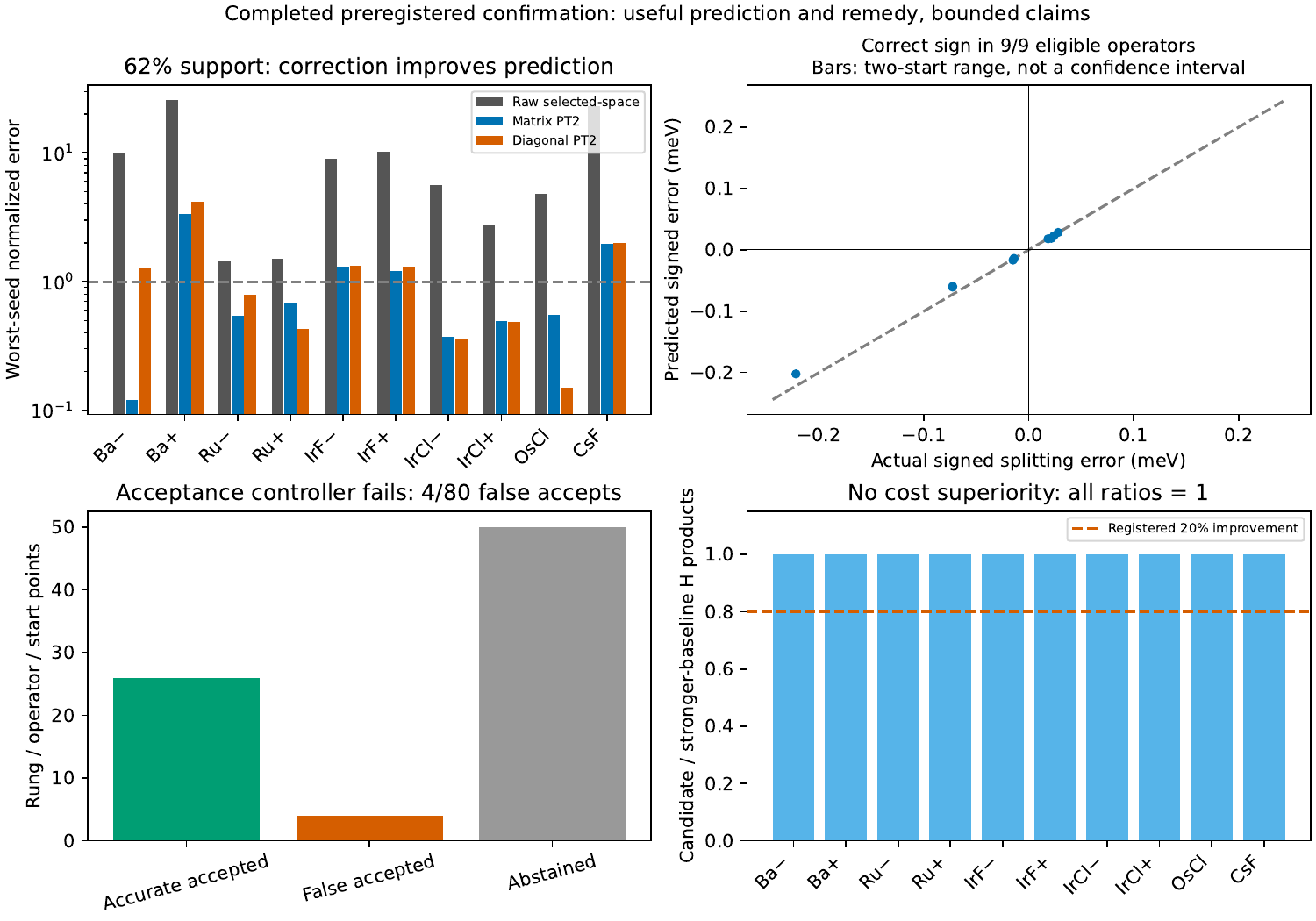}
\caption{Ten-operator confirmation of the complement-correction model. Primary scores use the worse of two starts. Ranges between starts are not confidence intervals. The correction improves the normalized spectral errors and predicts the eligible splitting-error signs; the approximate acceptance rule has four false accepts, and the proposed repair ties its stronger classical cost comparator.}\label{SI-fig:prediction}
\end{figure}
The exact-state Born study checks nine roots for $d^4$ and twelve for $d^5$ at a declared $10^{-8}E_h$ residual tolerance; its observed maxima are $6.3\times10^{-11}$ and $5.7\times10^{-11}E_h$. The four-operator recovery study checks twelve roots at $10^{-10}E_h$. The Born study counts selected sparse products, whereas the matched work table counts full native-Hamiltonian products. Those units cannot be pooled. Starts and nested rungs share data, so descriptive pooled sign counts are not independent-material significance tests.

\subsection{Resource ledger and comparison boundaries}\label{SI-sec:resource-ledger}
\begin{table}[tbp]\centering\footnotesize
\caption{Recorded resources and boundaries of the comparisons. Hamiltonian products act on the stated native operator. No combined end-to-end quantum-versus-classical wall-time advantage is inferred from different platforms or omitted workloads.}\label{SI-tab:resource-ledger}
\begin{tabular}{lll}\toprule
Stage & Recorded work & Included/excluded work\\\midrule
\parbox[t]{.21\linewidth}{IBM proposal}
&\parbox[t]{.34\linewidth}{196,608 shots; 782 CZ; depth 577; 61 s runtime; $N=14$: 36,577 shots (18.6040\%)}
&\parbox[t]{.33\linewidth}{Measured execution. Classical proposal optimization, reference construction and certification are separate.}\\[6pt]
\parbox[t]{.21\linewidth}{S26 block selection}
&\parbox[t]{.34\linewidth}{719,998 selected determinants; 7.46\% of 9,657,700}
&\parbox[t]{.33\linewidth}{Support size, not total cost; variational and PT2 results are distinguished.}\\[6pt]
\parbox[t]{.21\linewidth}{S30 continuation}
&\parbox[t]{.34\linewidth}{36 dense Ritz vectors and 36 $H$ products; vectors plus images: 167.53 GB}
&\parbox[t]{.33\linewidth}{Vector-storage estimate excludes further workspace. Selection prefix and full reference are additional workloads.}\\[6pt]
\parbox[t]{.21\linewidth}{Four-family comparison}
&\parbox[t]{.34\linewidth}{Selected: 2,476--3,389 $H$ products; enrichment: 534--821}
&\parbox[t]{.33\linewidth}{Starting solves included; reference construction, quantum preparation and certificate production excluded.}\\[6pt]
\parbox[t]{.21\linewidth}{Bromide fixed-budget test}
&\parbox[t]{.34\linewidth}{Continuation/selected ratios: $H$ work 0.730--0.755; wall time 0.716--0.724; peak memory 1.004--1.091}
&\parbox[t]{.33\linewidth}{Same starting checkpoint; prefix, input/output and loading included. Reference and proof production are separate.}\\[6pt]
\parbox[t]{.21\linewidth}{Complete end-to-end comparison}
&\parbox[t]{.34\linewidth}{A common-platform aggregate time and peak-memory total is not recorded.}
&\parbox[t]{.33\linewidth}{No estimated total substitutes for the missing measurement.}\\\bottomrule
\end{tabular}\end{table}
The matched-resource statements concern the stated pairs of classical recovery routes. The hardware supplies a measured occupation proposal, whereas the final relativistic energies and proof objects are computed classically. A retained fraction or a compact support is therefore not itself a measure of the total computational saving.

\section{Spectral verification and exact counterexamples}\label{SI-sec:certificate}
\paragraph{Root counts and intervals.} The K$_2$IrBr$_6$ source matrix has dimension 15,504, and its six-root cut satisfies $\lambda_6<-33.60335425654699E_h$ and $\lambda_7>-33.56933187109327E_h$. The K$_2$OsBr$_6$ matrix has dimension 38,760, with every row covered at two shifts, giving the empty interval
\begin{equation}
[-27.6683173350871,\,-27.663824556967924]\,E_h
\end{equation}
and factor-residual bounds of about $1.430\times10^{-7}$ and $3.326\times10^{-7}E_h$. This is a four-root formal count, distinct from the numerical convergence of twelve complete-parent eigenpairs.

Candidate moments are evaluated in row blocks, and if $\zeta\ge\|Z-Z_0\|_F$ the second-moment allowance includes $2\|Z_0\|_F\zeta+\zeta^2$ in addition to product rounding. Storing a lower triangle with exact conjugate completion avoids an untracked floating symmetrization, and small-pencil brackets use exact binary-rational inertia with outward perturbation padding: for a pencil $(C,D)$ with centre $(C_0,D_0)$, norm allowances $d_C,d_D$ and $g_0\le\lambda_{\min}(D_0)$ with $g_0>d_D$,
\begin{equation}
|\lambda_i(C,D)-\lambda_i(C_0,D_0)|\le\frac{d_C+Md_D}{g_0-d_D},\qquad M\ge\max_i|\lambda_i(C_0,D_0)| .
\end{equation}
The inverse-Ritz intervals use the hypotheses of Refs.~\cite{ZimmermannMertins1995,PollakMartinazzo2021Lower,Ireland2022Lower}. The true Gram and shifted first-moment metrics must stay positive, and nonfinite values cause rejection. The osmium centroid, all-label splitting and pair intervals propagate every permitted axial assignment, so the union splitting interval contains zero and no sign is resolved by the pass.

\begin{table}[tbp]\centering\small
\caption{Candidate-specific certificates for the two stored bromide matrices, in meV. IrBr entries are interval half-widths; OsBr entries are worst-case errors for the saved candidate, with every allowed axial assignment included. Upper bounds are rounded upwards. These are numerical statements for the specified Hermitian matrices under the verifier's arithmetic assumptions, not experimental uncertainties or certification of an axial label.}\label{SI-tab:bromide-certificates}
\begin{tabular}{llrl}\toprule
Matrix & Observable & Bound (meV) & Bound type\\\midrule
K$_2$IrBr$_6$ & Quartet centroid & $9.963\times10^{-6}$ & Interval half-width\\
K$_2$IrBr$_6$ & Ordered doublet separation & $9.963\times10^{-6}$ & Interval half-width\\
K$_2$IrBr$_6$ & Ground Kramers-pair defect & $9.963\times10^{-6}$ & Interval half-width\\
K$_2$IrBr$_6$ & First excited pair defect & $9.963\times10^{-6}$ & Interval half-width\\
K$_2$IrBr$_6$ & Second excited pair defect & $9.963\times10^{-6}$ & Interval half-width\\
K$_2$OsBr$_6$ & Triplet centroid & $2.495\times10^{-5}$ & Worst-case error\\
K$_2$OsBr$_6$ & Splitting, all axial assignments & $5.291\times10^{-4}$ & Worst-case error\\
K$_2$OsBr$_6$ & Pair diagnostic & $2.588\times10^{-4}$ & Worst-case error\\
\bottomrule\end{tabular}
\end{table}

\paragraph{Verifier validation and cost.} The implementation checks root indexing against exact rational full-matrix inertia on small synthetic and adversarial cases, and thirteen thin-moment cases cover nonorthogonal vectors, complex products, degeneracy and scalar shifts, supplying 39 exact moment-error comparisons and 100 independently checked ordered endpoints. Wrong counts, nonpositive metrics, source mismatches and nonfinite products are explicit rejection cases. For the 38,760-dimensional target the completed retained-factor verification and thin-moment batch comprise nineteen jobs totalling 4.635833 single-node job-hours and 608.004444 allocated logical-CPU hours, with at most four concurrent workers. Operator construction, initial factorization, reference calculations and candidate generation are separate costs, and this batch is excluded from the recovery ratios of the main text.

\paragraph{Why residual tests need spectral information.}\label{SI-sec:counterexamples} For $H=\mathrm{diag}(0,2,0.5,1)$ and $X_0=\mathrm{span}\{e_1,e_2\}$ both selected eigenvectors have zero full residual, yet their first gap is 2 while the exact first gap is 0.5; a verified low-root count rules out this incorrect attachment. A second example shows why a large norm bound cannot prove a large splitting error. With $d=2^{-20}$ and
\begin{equation}
H=\begin{pmatrix}0&0&1&0\\0&d&0&1\\1&0&10&0\\0&1&0&10+d\end{pmatrix},\qquad Y=(e_1,e_2),
\end{equation}
the selected residuals each have norm one, but after permuting indices the two $2\times2$ blocks differ by $dI$, so the selected and exact lower-level separations are both $d$ and the splitting error is exactly zero. The 0.190480~meV minimum allowance over eighty selected checkpoints is therefore an abstention of the tested sufficient bound rather than an impossibility statement about selected-space certification.

Positive diagonal denominators also do not ensure resolvent accuracy. If $D_0$ approximates the complement $D$, with $g_0=\lambda_{\min}(D_0)-\mu$, $f=\|D-D_0\|$, $b=\|B\|$ and $|E-\mu|\le w$, then for $g_0>w+f$ the resolvent identity gives
\begin{equation}
\|B(E-D)^{-1}B^\dagger-B(\mu-D_0)^{-1}B^\dagger\|\le\frac{b^2(w+f)}{g_0(g_0-w-f)} .
\end{equation}
The empirical controller does not establish these resolvent premises. The separate candidate certificate instead uses a full-operator root count and verified candidate moments; it does not infer this complement bound from the full-Hamiltonian gap.

\subsection{Analytic observable imbalance and verified spectral separation}
\begin{figure}[tbp]\centering
\includegraphics[width=\textwidth]{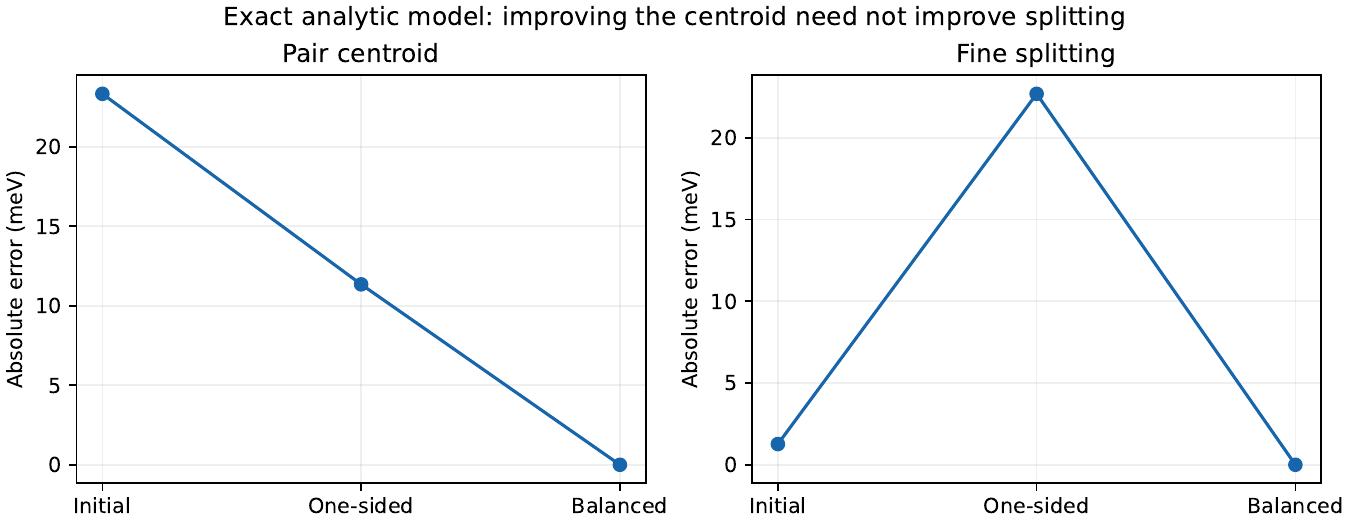}
\caption{Exactly solvable counterexample to simultaneous improvement of centroid and splitting. The unbalanced nested space lowers both variational levels unevenly; completing the balanced space restores both differences.}\label{SI-fig:trace-shape}
\end{figure}

For a constant Hermitian correction $K$ on an $m$-state target, the mean eigenvalue shift is $\operatorname{Tr}K/m$, whereas any ordered spacing changes by at most $\lambda_{\max}(K)-\lambda_{\min}(K)$. In the exact four-state example of Fig.~\ref{SI-fig:trace-shape}, an unbalanced nested enlargement lowers the centroid error from 23.329 to 11.348 meV while raising the splitting error from 1.267 to 22.695 meV; balanced inclusion recovers both. This algebraic example isolates the mechanism and contains no measured material or QPU data.

\begin{figure}[tbp]\centering
\includegraphics[width=\textwidth]{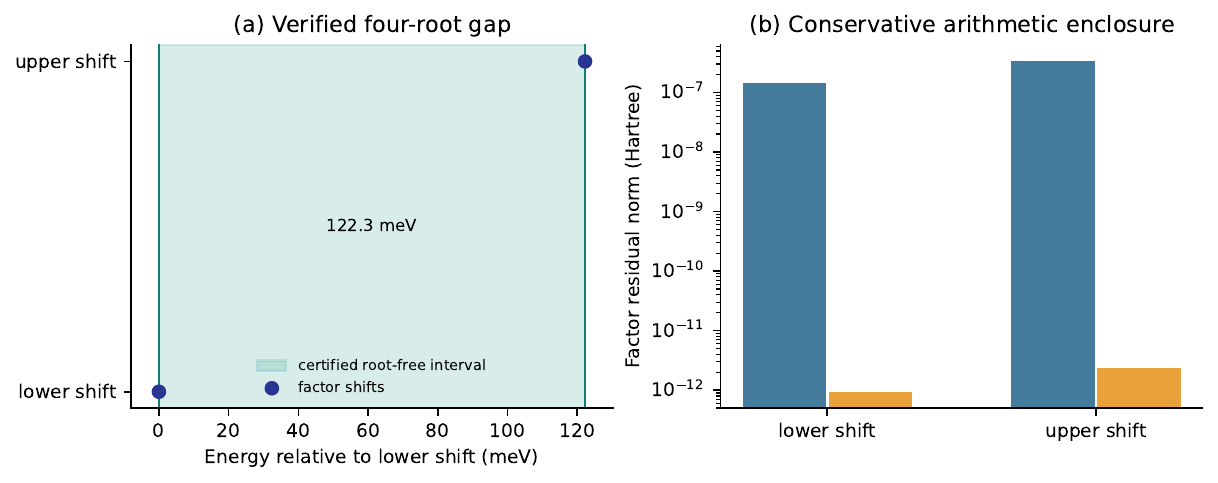}
\caption{Verified OsBr four-root separation. Left: source-bound root-free interval above the fourth eigenvalue. Right: conservative factor-residual bounds and the smaller measured reconstruction norms. The measured norms are not substituted for certified bounds. The result concerns the stored Hermitian matrix under the stated arithmetic assumptions, not all twelve roots of a chemically exact operator.}\label{SI-fig:gap}
\end{figure}

A floating-factorization control is also necessary: an exactly positive $4\times4$ matrix can yield a negative computed pivot even when the factorization returns a zero status code. Exact positive principal minors establish the counterexample. In that case the transformed residual bound $1.7130064\times10^{-15}$ exceeds the factor separation $8.8514265\times10^{-16}$, so the verified method abstains. Small-matrix validation checks both successful intervals and deliberate rejection cases; a successful factorization status is never used as a root-count proof~\cite{BunchKaufman1977,Higham2002}.

\section{Representation, sensitivities and response controls}\label{SI-sec:response}
\paragraph{Spin closure.} Native K$_2$OsBr$_6$ windows contain 215, 430 and 860 spin--orbit states, and the matched correlated window holds 34 singlet, 32 triplet and 17 quintet spin-free roots; native K$_2$IrBr$_6$ correlated calculations use 44 doublet, 29 quartet and one sextet roots. Completing these finite lists differs from completing all allowed spins: the fourteen-electron, ten-orbital parent contains 210 septet spin-free states absent from the native windows. All twelve adopted complete-parent roots meet a $3\times10^{-12}E_h$ residual limit and independent starts agree to $6.2\times10^{-9}$~meV. The doubled-to-quadrupled native centre changes remain 1.446~meV for the next osmium triplet and 4.098~meV for the iridium quartet, both above the 1~meV diagnostic. For the osmium powder susceptibility the native 215 and 430 sums give $1.113044\times10^{-3}$ and $1.112736\times10^{-3}$~emu/mol and the 860 sum $1.125486\times10^{-3}$, against a complete result of $1.123618\times10^{-3}$ and a twelve-root sum of $1.085576\times10^{-3}$~emu/mol; tightening the ground-state calculation changes the complete value by $3.5\times10^{-11}$ relative.

\subsection{Native windows and complete-parent convergence}
\begin{table}[tbp]\centering\small
\begin{tabular}{lrrr}\hline
OsBr representation & Dimension & First centre (meV) & Next centre (meV)\\\hline
Native $\times1$ & 215 & 338.912183 & 645.307583\\
Native $\times2$ & 430 & 341.965056 & 650.127689\\
Native $\times4$ & 860 & 341.609238 & 648.681707\\
Complete CAS & 38760 & 342.534343908 & 648.203844186\\
\hline
IrBr representation & Dimension & Quartet centre (meV) & Doublet spacing (meV)\\\hline
Native $\times1$ & 210 & 702.475515 & 0.000979355\\
Native $\times2$ & 420 & 709.754720 & 3.171823567\\
Native $\times4$ & 840 & 705.656527 & 0.008371440\\
Complete CAS & 15504 & 706.224318062 & 0.001111716\\
\hline\end{tabular}
\caption{Completed native spin-free windows and the tightly converged
full-spin-sector CAS references. Native dimensions count retained
spin-free spin components; complete-parent dimensions count spin-orbital
determinants. These are different bases, not a matched-resource speed test.
Values are deterministic model results; no experimental fit is used.}
\label{SI-tab:completed-native-windows}
\end{table}
The finite-window centre-change criterion is 1 meV. The doubled-to-quadrupled next OsBr triplet changes by $-1.445983$ meV and the IrBr quartet by $-4.098192$ meV, so those finite ladders fail that criterion. The complete-CAS calculations remove the finite spin-state cutoff for the same active Hamiltonians, with the separate residual and restart evidence in Table~\ref{SI-tab:complete-parent-convergence}. No CASPT2-window convergence is inferred from completing the CAS operator.
\begin{table}[tbp]\centering\small
\begin{tabular}{llrr}\hline
Material & Solve & Maximum residual ($E_h$) & Maximum gap change (meV)\\\hline
OsBr & Saved baseline & $2.627\times10^{-10}$ & $6.187\times10^{-9}$\\
OsBr & Tightening 1 & $2.714\times10^{-11}$ & $5.414\times10^{-9}$\\
OsBr & Tightening 2 & $2.718\times10^{-12}$ & $0.000\times10^{0}$\\
OsBr & Separate start & $1.953\times10^{-12}$ & $2.610\times10^{-9}$\\
IrBr & Saved baseline & $2.684\times10^{-10}$ & $5.027\times10^{-9}$\\
IrBr & Tightening 1 & $2.926\times10^{-11}$ & $2.707\times10^{-9}$\\
IrBr & Tightening 2 & $2.962\times10^{-12}$ & $0.000\times10^{0}$\\
IrBr & Separate start & $2.626\times10^{-12}$ & $6.187\times10^{-9}$\\
\hline\end{tabular}
\caption{Independent numerical convergence within the complete parent.
Gap changes are measured against the final tightly refined solution.
The separate-start low-twelve subspace has computed minimum overlap singular value
above $1-2\times10^{-15}$ for both compounds. All twelve target residuals
pass $3\times10^{-12}E_h$. Working Ritz spaces contain at most 96 vectors
for refinement and 144 for the separate-start test; these are dense
full-dimensional vectors, not selected determinants. This is a numerical
ordering/subspace check, not a new formal root-completeness theorem.}
\label{SI-tab:complete-parent-convergence}
\end{table}
For ten spatial orbitals the spin-free multiplicity count follows from
\[
D_M=\binom{10}{N/2+M}\binom{10}{N/2-M},\qquad n_S=D_S-D_{S+1}.
\]
For $N=14$, 4,950 singlets, 6,930 triplets, 2,310 quintets and 210 septets yield 38,760 spin components. The largest native OsBr window includes 136/128/68/0 of those spin-free roots. For $N=15$, 3,300 doublets, 1,848 quartets and 252 sextets yield 15,504 components. Every multiplicity occurs in the native IrBr window, but most roots do not.

The exact OsBr septet projector, with $\hbar=1$, is
\[
Q_3={S^2(S^2-2I)(S^2-6I)\over720},\qquad P=I-Q_3.
\]
Its normalized complex-probe idempotence error is below $3.3\times10^{-17}$. A separate complete $S\le2$ control has dimension 37,290, twelve residuals below $2.6\times10^{-12}E_h$, and excluded-spin norms below $4.3\times10^{-17}$. It raises the ground energy by 0.210252 meV and shifts first/next triplet centroids by $+0.026956/-0.095270$ meV relative to the full parent. Thus completing the originally represented multiplicities has a different limit. The full-parent low-twelve septet weights, $5.15\times10^{-6}$ to $2.51\times10^{-5}$, are active-space spin components; their smallness alone is not an error bound.

The independent starts use 24 diagonal-selected occupation vectors with a small fixed complex random component. All twelve target roots, rather than the twelve buffer roots, enter the convergence check. At most 96 dense Ritz vectors are retained in refinement and 144 for the separate-start test. These dimensions describe dense full-space vectors, not determinant selection. Fresh-export checks match active coefficients exactly, low-eight spin-free gaps to $2.8\times10^{-6}$ meV and native SOC blocks to $6.5\times10^{-5}$ meV. Numerical parent convergence and source-export agreement remain distinct from basis, correlation and material uncertainties.

\paragraph{Matched model interventions.} Table~\ref{SI-tab:sensitivity} separates controlled changes of basis, embedding, active space and correlation. These are deterministic differences between calculations, not statistical confidence intervals, and they are not folded into the numerical certificate.

\begin{table}[h]\centering\small
\caption{Source-matched model changes, in meV. A blank splitting entry denotes a centroid-only comparison. Each row changes the stated item while matching the other source conditions.}\label{SI-tab:sensitivity}
\begin{tabular}{p{.62\textwidth}rr}\toprule
Controlled comparison&Centroid change&Splitting change\\\midrule
K$_2$IrBr$_6$: complete CAS to native spin--orbit window&$-3.748803$&---\\
K$_2$IrBr$_6$: same-window CAS to XMS at zero shift&$-60.963866$&---\\
K$_2$IrBr$_6$: XMS shift $0.25E_h$ to zero&$-1.782500$&---\\
LiIrF$_6$: 72-centre embedded VTZP to VQZP&$+1.592559$&$+0.149479$\\
LiIrF$_6$: 30-centre VQZP CAS to two-hole extension&$-13.977509$&$+0.611847$\\
LiIrF$_6$: VQZP isolated to embedded&$+5.284402$&$+7.102908$\\
CsIrF$_6$: VQZP isolated to embedded&$+1.294437$&$-14.080319$\\\bottomrule
\end{tabular}
\end{table}

\paragraph{Vibronic coupling, temperature and resolution.} The vibronic coupling $g$ and a magnetic $g$ factor describe different operators. Ligand-mass scaling of a chloride parameter gives $1.2(M_{\rm Br}/M_{\rm Cl})^{1/4}=1.4703$, rounded to 1.5, while a separate ab initio estimate gives 1.03; the phonon energy is set externally to 24.5~meV. Neither quantity is fitted to the measured components. At the complete-CAS electronic centroid the zero-temperature proxy main lines lie at 706.224, 701.144 and 696.560~meV for $g=0,1.03,1.5$, with a second strong line at 727.585~meV for $g=1.5$; cutoffs twelve and fourteen agree to $3\times10^{-12}$~meV for these lines. The published phenomenological $\lambda=395$~meV also differs from the effective gap-derived $706.224318/(3/2)=470.816$~meV, so the resulting uncoupled gaps differ by 113.724~meV. The fast-collision construction follows the scattering framework of Ref.~\cite{Ament2011}; the external vibronic model follows Refs.~\cite{IwaharaFurukawa2023Vibronic,Plotnikova2016}. With energy transfer $\varepsilon$ and eigenstates of the vibronic Hamiltonian,
\begin{align}
I(\varepsilon,T)&\propto\sum_{m,n}p_m(T)\,\frac19\sum_{a,b=x,y,z}|\langle n|O_{ab}\otimes I_{\rm ph}|m\rangle|^2\,L_\Gamma(\varepsilon-E_n+E_m),\nonumber\\
p_m(T)&=\frac{e^{-E_m/(k_BT)}}{\sum_je^{-E_j/(k_BT)}},\qquad L_\Gamma(x)=\frac{\Gamma/(2\pi)}{x^2+(\Gamma/2)^2},
\end{align}
where $\Gamma$ is the Lorentzian full width. In the time-reversed spin-hole convention $O_{ab}=U_h(D_aP_{2p_{3/2}}D_b^\dagger)^TU_h^\dagger$ with $U_h=I_3\otimes i\sigma_y$ and Cartesian dipole matrices $D_a$; common radial and fast-collision factors cancel in the normalized curves. Initial states with individual probability below $10^{-14}$ are omitted only after checking that their combined thermal mass is below $10^{-10}$, and the displayed band restricts the transition sum to 400--1000~meV before convolution with normalization over 450--850~meV. Increasing the phonon cutoff from twelve to sixteen changes the spectrum by less than $9.73\times10^{-5}$ in relative integrated absolute difference, and reducing the linewidth from 40 to 5~meV resolves individual lines and thermal hot bands without changing the Hamiltonian or the populations.

\begin{figure}[tbp]\centering\includegraphics[width=\textwidth]{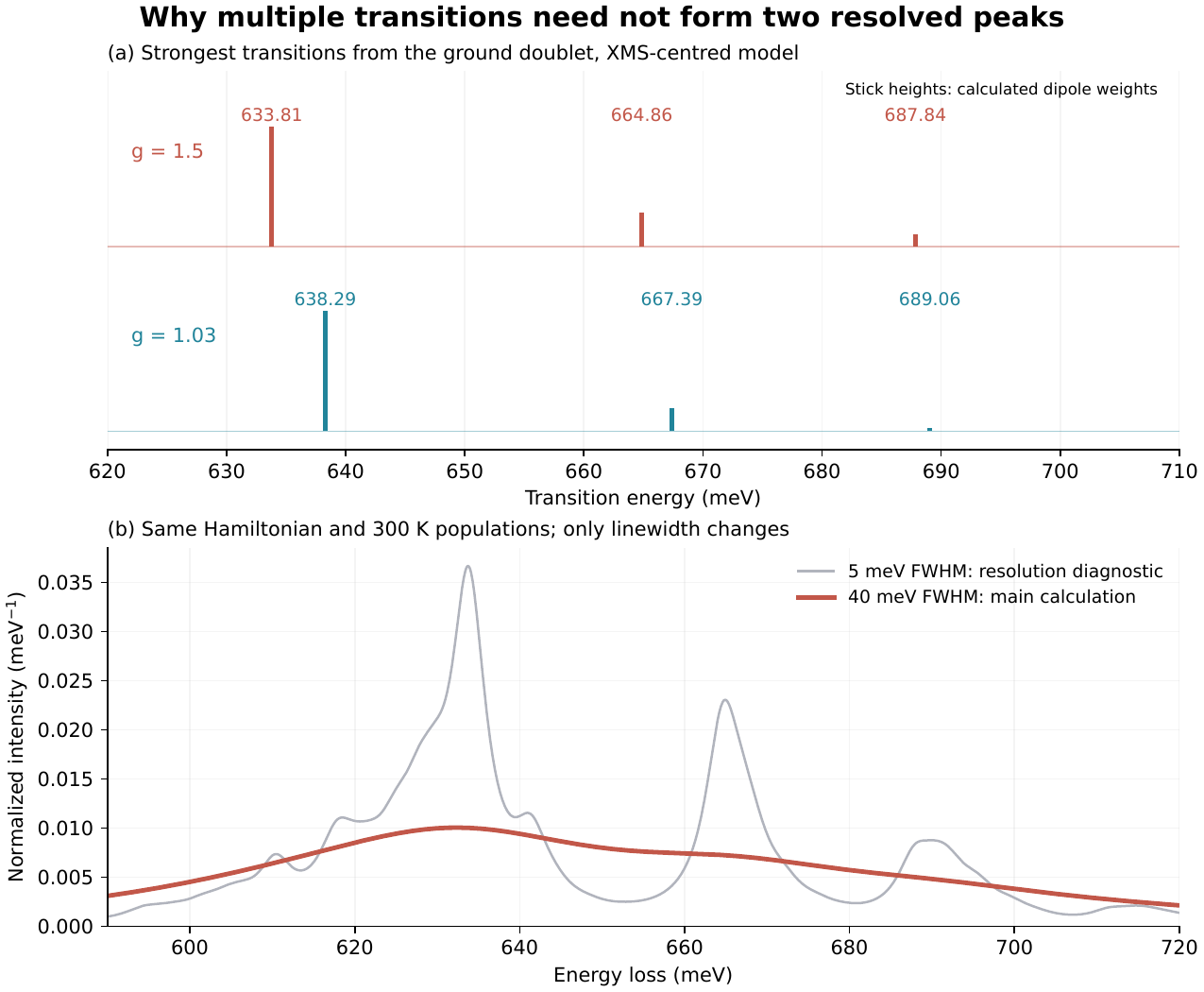}
\caption{External-coupling reduced-model IrBr response. Ground-doublet transition weights and the 300 K spectrum are shown for the XMS-centred cubic model. Changing Lorentzian FWHM from 40 to 5 meV exposes lines and thermal hot bands without changing the Hamiltonian or populations. The narrower linewidth is a resolution diagnostic. It does not supply a fitted experimental spectrum or a native correlated transition tensor.}\label{SI-fig:rixsresolution}
\end{figure}
\paragraph{Osmium response and assignments.} The input's octahedral coordinate symmetry does not extend to its fitted charge values, so with a nearly cubic first triplet different axis choices select different states and all assignments are retained in the numerical interval. The correlated first and next triplet spreads are 4.170 and 4.462~meV for MS and 4.874 and 5.055~meV for XMS, and they need their own window and model tests before being read as physical anisotropy. The initially supplied sum-over-states datasets did not contain populated transition matrices; reconstruction from spin-free angular momenta and spin--orbit vectors agrees with freshly populated native operators to $3.59\times10^{-15}\mu_B$, with spectra replaying to $1.72\times10^{-10}$~meV. First-triplet weights of 16.0498 and 16.6105~$\mu_B^2$ and next-triplet weights of $5.982\times10^{-4}$ and $9.562\times10^{-4}\mu_B^2$ refer to the magnetic operator $L+g_eS$ with $g_e=2.00231930436256$; they are not optical oscillator strengths or scattering intensities. The corresponding retained-window low-temperature powder susceptibilities are $1.02615\times10^{-3}$ and $1.07949\times10^{-3}$~emu/mol, distinct from the complete-CAS response above.

\begin{figure}[tbp]\centering
\includegraphics[width=.95\textwidth]{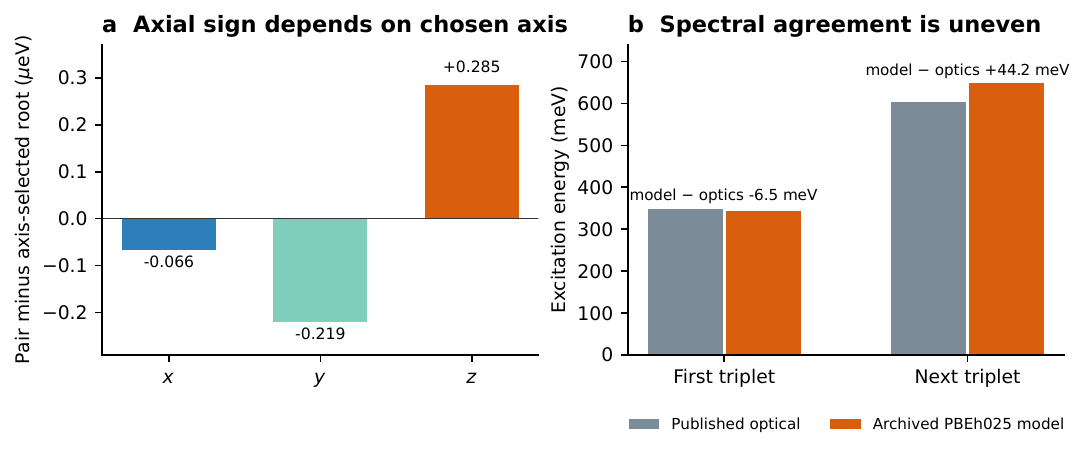}
\caption{Axis and observable scope for the same OsBr source candidate. Left: selecting the Cartesian axis changes the assigned axial root and signed contrast; values are in $\mu$eV. Right: first and next triplet centres versus published optical-derived energies~\cite{Warzanowski2023}. The next triplet is outside the four-root certificate. Differences in structural temperature, transition mechanism and model uncertainty are not included in the numerical intervals.}\label{SI-fig:osaxis}
\end{figure}

The 250 K structural input~\cite{Bertin2024Rotations} has 15 explicit atoms and 2,136 embedding positions invariant under all 48 octahedral operations at printed precision; the position--charge pairs retain only identity, with charge differences up to $1.164\times10^{-3}e$. Cubic orbit averaging would change any charge by at most $6.1663\times10^{-4}e$, but that derived field is not the operator used for the certified candidate. The resulting all-assignment first-triplet interval is $[-0.000244,+0.000310]$ meV. A unique physical axis and its sign therefore cannot be inferred from the positive convention-selected entry in Table~\ref{SI-tab:familycontext}.

\section{Reproducibility scope}\label{SI-sec:repro}
The supporting data separate operator inputs, exact references and certificates, quantum circuits and counts, classical recovery and resource comparisons, and material-response controls, with source hashes binding the numerical comparisons. Compact tables and short replay scripts reproduce the numerical summaries and figures after relocation, and saved checkpoint arrays support the stated independent selector and family endpoint checks. Some large intermediate eigenvector arrays of the S26 ladder are not part of the compact files; their source hashes remain in the outcome records. Reproducing every many-body solve requires the relevant scientific software, the full operator inputs and substantial memory and recomputation, whereas the figure and table replays operate on the supplied records.

\clearpage
\bibliographystyle{naturemag}
\bibliography{references}

@article{Barison2025,
  author = {Barison, Stefano and Robledo Moreno, Javier and Motta, Mario},
  title = {{Quantum-centric computation of molecular excited states with extended sample-based quantum diagonalization}},
  journal = {Quantum Science and Technology},
  year = {2025},
  volume = {10},
  pages = {025034},
  doi = {10.1088/2058-9565/adb781},
  number = {2},
}

@article{Dash2021Balanced,
  author = {Dash, Monika and Moroni, Saverio and Filippi, Claudia and Scemama, Anthony},
  title = {{Tailoring {CIPSI} expansions for {QMC} calculations of electronic excitations: The case study of thiophene}},
  journal = {Journal of Chemical Theory and Computation},
  year = {2021},
  volume = {17},
  pages = {3426--3434},
  doi = {10.1021/acs.jctc.1c00212},
  number = {6},
}

@article{Davidson1975,
  author = {Davidson, Ernest R.},
  title = {{The iterative calculation of a few of the lowest eigenvalues and corresponding eigenvectors of large real-symmetric matrices}},
  journal = {Journal of Computational Physics},
  year = {1975},
  volume = {17},
  pages = {87--94},
  doi = {10.1016/0021-9991(75)90065-0},
  number = {1},
}

@article{Epstein1926,
  author = {Epstein, Paul S.},
  title = {{The {Stark} effect from the point of view of {Schroedinger}'s quantum theory}},
  journal = {Physical Review},
  year = {1926},
  volume = {28},
  pages = {695--710},
  doi = {10.1103/PhysRev.28.695},
  number = {4},
}

@article{Galvan2019,
  author = {Fdez. Galv{\'a}n, Ignacio and Vacher, Morgane and Alavi, Ali and Angeli, Celestino and Aquilante, Francesco and Autschbach, Jochen and Bao, Jie J. and Bokarev, Sergey I. and Bogdanov, Nikolay A. and Carlson, Rebecca K. and Chibotaru, Liviu F. and Creutzberg, Joel and Dattani, Nike and Delcey, Micka{\"e}l G. and Dong, Sijia S. and Dreuw, Andreas and Freitag, Leon and Frutos, Luis Manuel and Gagliardi, Laura and Gendron, Fr{\'e}d{\'e}ric and Giussani, Angelo and Gonz{\'a}lez, Leticia and Grell, Gilbert and Guo, Meiyuan and Hoyer, Chad E. and Johansson, Marcus and Keller, Sebastian and Knecht, Stefan and Kova{\v c}evi{\'c}, Goran and K{\"a}llman, Erik and Li Manni, Giovanni and Lundberg, Marcus and Ma, Yingjin and Mai, Sebastian and Malhado, Jo{\~a}o Pedro and Malmqvist, Per {\AA}ke and Marquetand, Philipp and Mewes, Stefanie A. and Norell, Jesper and Olivucci, Massimo and Oppel, Markus and Phung, Quan Manh and Pierloot, Kristine and Plasser, Felix and Reiher, Markus and Sand, Andrew M. and Schapiro, Igor and Sharma, Prachi and Stein, Christopher J. and S{\o}rensen, Lasse Kragh and Truhlar, Donald G. and Ugandi, Mihkel and Ungur, Liviu and Valentini, Alessio and Vancoillie, Steven and Veryazov, Valera and Weser, Oskar and Weso{\l}owski, Tomasz A. and Widmark, Per-Olof and Wouters, Sebastian and Zech, Alexander and Zobel, J. Patrick and Lindh, Roland},
  title = {{{OpenMolcas}: From source code to insight}},
  journal = {Journal of Chemical Theory and Computation},
  year = {2019},
  volume = {15},
  pages = {5925--5964},
  doi = {10.1021/acs.jctc.9b00532},
  number = {11},
}

@article{Hess1996,
  author = {He{\ss}, Bernd A. and Marian, Christel M. and Wahlgren, Ulf and Gropen, Odd},
  title = {{A mean-field spin-orbit method applicable to correlated wavefunctions}},
  journal = {Chemical Physics Letters},
  year = {1996},
  volume = {251},
  pages = {365--371},
  doi = {10.1016/0009-2614(96)00119-4},
  number = {5-6},
}

@article{Holmes2016,
  author = {Holmes, Adam A. and Tubman, Norm M. and Umrigar, C. J.},
  title = {{Heat-bath configuration interaction: An efficient selected configuration interaction algorithm inspired by heat-bath sampling}},
  journal = {Journal of Chemical Theory and Computation},
  year = {2016},
  volume = {12},
  pages = {3674--3680},
  doi = {10.1021/acs.jctc.6b00407},
  number = {8},
}

@article{Huron1973,
  author = {Huron, B. and Malrieu, J. P. and Rancurel, P.},
  title = {{Iterative perturbation calculations of ground and excited state energies from multiconfigurational zeroth-order wavefunctions}},
  journal = {The Journal of Chemical Physics},
  year = {1973},
  volume = {58},
  pages = {5745--5759},
  doi = {10.1063/1.1679199},
  number = {12},
}

@article{IwaharaFurukawa2023Vibronic,
  author = {Iwahara, Naoya and Furukawa, Wataru},
  title = {{Vibronic effect on resonant inelastic x-ray scattering in cubic iridium hexahalides}},
  journal = {Physical Review B},
  year = {2023},
  volume = {108},
  pages = {075136},
  doi = {10.1103/PhysRevB.108.075136},
  number = {7},
}

@article{Kanno2023,
  author = {Kanno, Keita and Kohda, Masaya and Imai, Ryosuke and Koh, Sho and Mitarai, Kosuke and Mizukami, Wataru and Nakagawa, Yuya O.},
  title = {{Quantum-selected configuration interaction: Classical diagonalization of Hamiltonians in subspaces selected by quantum computers}},
  journal = {Physical Review Research},
  year = {2026},
  volume = {8},
  pages = {023268},
  doi = {10.1103/dmn4-snfx},
  number = {2},
}

@article{Khaliullin2013,
  author = {Khaliullin, Giniyat},
  title = {{Excitonic Magnetism in {Van Vleck}-type $d^4$ {Mott} Insulators}},
  journal = {Physical Review Letters},
  year = {2013},
  volume = {111},
  pages = {197201},
  doi = {10.1103/PhysRevLett.111.197201},
  number = {19},
}

@article{Kivlichan2018,
  author = {Kivlichan, Ian D. and McClean, Jarrod and Wiebe, Nathan and Gidney, Craig and Aspuru-Guzik, Al{\'a}n and Chan, Garnet Kin-Lic and Babbush, Ryan},
  title = {{Quantum Simulation of Electronic Structure with Linear Depth and Connectivity}},
  journal = {Physical Review Letters},
  year = {2018},
  volume = {120},
  pages = {110501},
  doi = {10.1103/PhysRevLett.120.110501},
  number = {11},
}

@article{LiLi2005Perturbed,
  author = {Li, Chi-Kwong and Li, Ren-Cang},
  title = {{A note on eigenvalues of perturbed Hermitian matrices}},
  journal = {Linear Algebra and its Applications},
  year = {2005},
  volume = {395},
  pages = {183--190},
  doi = {10.1016/j.laa.2004.08.026},
}

@inproceedings{Miura2026Active,
  author = {Miura, Rinka},
  title = {{Active Sampling Sample-Based Quantum Diagonalization from Finite-Shot Measurements}},
  booktitle = {2026 International Conference on Quantum Communications, Networking, and Computing (QCNC)},
  year = {2026},
  pages = {1065--1070},
  doi = {10.1109/QCNC69040.2026.00163},
}

@article{Motta2023,
  author = {Motta, Mario and Sung, Kevin J. and Whaley, K. Birgitta and Head-Gordon, Martin and Shee, James},
  title = {{Bridging physical intuition and hardware efficiency for correlated electronic states: the local unitary cluster Jastrow ansatz for electronic structure}},
  journal = {Chemical Science},
  year = {2023},
  volume = {14},
  pages = {11213--11227},
  doi = {10.1039/D3SC02516K},
  number = {40},
}

@article{Nesbet1955,
  author = {Nesbet, R. K.},
  title = {{Configuration interaction in orbital theories}},
  journal = {Proceedings of the Royal Society of London. Series A. Mathematical and Physical Sciences},
  year = {1955},
  volume = {230},
  pages = {312--321},
  doi = {10.1098/rspa.1955.0134},
  number = {1182},
}

@article{Olsen1990,
  author = {Olsen, Jeppe and J{\o}rgensen, Poul and Simons, Jack},
  title = {{Passing the one-billion limit in full configuration-interaction (FCI) calculations}},
  journal = {Chemical Physics Letters},
  year = {1990},
  volume = {169},
  pages = {463--472},
  doi = {10.1016/0009-2614(90)85633-N},
  number = {6},
}

@article{PollakMartinazzo2021Lower,
  author = {Pollak, Eli and Martinazzo, Rocco},
  title = {{Lower Bounds for Coulombic Systems}},
  journal = {Journal of Chemical Theory and Computation},
  year = {2021},
  volume = {17},
  pages = {1535--1547},
  doi = {10.1021/acs.jctc.0c01301},
  number = {3},
}

@article{ReigIPlessis2020IrHalides,
  author = {Reig-i-Plessis, D. and Johnson, T. A. and Lu, K. and Chen, Q. and Ruff, J. P. C. and Upton, M. H. and Williams, T. J. and Calder, S. and Zhou, H. D. and Clancy, J. P. and Aczel, A. A. and MacDougall, G. J.},
  title = {{Structural, electronic, and magnetic properties of nearly ideal $J_{\rm eff}=1/2$ iridium halides}},
  journal = {Physical Review Materials},
  year = {2020},
  volume = {4},
  pages = {124407},
  doi = {10.1103/PhysRevMaterials.4.124407},
  number = {12},
}

@article{Reinholdt2025,
  author = {Reinholdt, Peter and Ziems, Karl Michael and Kjellgren, Erik Rosendahl and Coriani, Sonia and Sauer, Stephan P. A. and Kongsted, Jacob},
  title = {{Critical Limitations in Quantum-Selected Configuration Interaction Methods}},
  journal = {Journal of Chemical Theory and Computation},
  year = {2025},
  volume = {21},
  pages = {6811--6822},
  doi = {10.1021/acs.jctc.5c00375},
  number = {14},
}

@article{Reinholdt2025LR,
  author = {Reinholdt, Peter and Kjellgren, Erik and Kongsted, Jacob},
  title = {{Linear Response Selected Configuration Interaction}},
  journal = {arXiv:2510.02949},
  year = {2025},
  doi = {10.48550/arXiv.2510.02949},
}

@article{Robledo2025,
  author = {Robledo-Moreno, Javier and Motta, Mario and Haas, Holger and Javadi-Abhari, Ali and Jurcevic, Petar and Kirby, William and Martiel, Simon and Sharma, Kunal and Sharma, Sandeep and Shirakawa, Tomonori and Sitdikov, Iskandar and Sun, Rong-Yang and Sung, Kevin J. and Takita, Maika and Tran, Minh C. and Yunoki, Seiji and Mezzacapo, Antonio},
  title = {{Chemistry beyond the scale of exact diagonalization on a quantum-centric supercomputer}},
  journal = {Science Advances},
  year = {2025},
  volume = {11},
  pages = {eadu9991},
  doi = {10.1126/sciadv.adu9991},
  number = {25},
}

@article{Sahoo2026RelativisticQSCI,
  author = {Sahoo, Suprava and Kalam, Abdul and Sugisaki, Kenji and Prasannaa, V. S. and Das, B. P.},
  title = {{Resource-efficient quantum-selected configuration interaction for molecular properties}},
  journal = {arXiv:2607.27777},
  year = {2026},
  doi = {10.48550/arXiv.2607.27777},
}

@article{Sharma2017,
  author = {Sharma, Sandeep and Holmes, Adam A. and Jeanmairet, Guillaume and Alavi, Ali and Umrigar, C. J.},
  title = {{Semistochastic Heat-Bath Configuration Interaction Method: Selected Configuration Interaction with Semistochastic Perturbation Theory}},
  journal = {Journal of Chemical Theory and Computation},
  year = {2017},
  volume = {13},
  pages = {1595--1604},
  doi = {10.1021/acs.jctc.6b01028},
  number = {4},
}

@article{Sun2020,
  author = {Sun, Qiming and Zhang, Xing and Banerjee, Samragni and Bao, Peng and Barbry, Marc and Blunt, Nick S. and Bogdanov, Nikolay A. and Booth, George H. and Chen, Jia and Cui, Zhi-Hao and Eriksen, Janus J. and Gao, Yang and Guo, Sheng and Hermann, Jan and Hermes, Matthew R. and Koh, Kevin and Koval, Peter and Lehtola, Susi and Li, Zhendong and Liu, Junzi and Mardirossian, Narbe and McClain, James D. and Motta, Mario and Mussard, Bastien and Pham, Hung Q. and Pulkin, Artem and Purwanto, Wirawan and Robinson, Paul J. and Ronca, Enrico and Sayfutyarova, Elvira R. and Scheurer, Maximilian and Schurkus, Henry F. and Smith, James E. T. and Sun, Chong and Sun, Shi-Ning and Upadhyay, Shiv and Wagner, Lucas K. and Wang, Xiao and White, Alec and Whitfield, James Daniel and Williamson, Mark J. and Wouters, Sebastian and Yang, Jun and Yu, Jason M. and Zhu, Tianyu and Berkelbach, Timothy C. and Sharma, Sandeep and Sokolov, Alexander Yu. and Chan, Garnet Kin-Lic},
  title = {{Recent developments in the {PySCF} program package}},
  journal = {The Journal of Chemical Physics},
  year = {2020},
  volume = {153},
  pages = {024109},
  doi = {10.1063/5.0006074},
  number = {2},
}

@article{Warzanowski2023,
  author = {Warzanowski, P. and Magnaterra, M. and Stein, P. and Schlicht, G. and Faure, Q. and Sahle, Ch. J. and Lorenz, T. and Becker, P. and Bohat{\'y}, L. and Moretti Sala, M. and Monaco, G. and van Loosdrecht, P. H. M. and Gr{\"u}ninger, M.},
  title = {{Electronic excitations in $5d^4$ $J=0$ {Os$^{4+}$} halides studied by resonant inelastic x-ray scattering and optical spectroscopy}},
  journal = {Physical Review B},
  year = {2023},
  volume = {108},
  pages = {125120},
  doi = {10.1103/PhysRevB.108.125120},
  number = {12},
}

@article{Weaving2025Compact,
  author = {Weaving, Tim and Mingare, Angus and Ralli, Alexis and Coveney, Peter V.},
  title = {{Selected Configuration Interaction Using Time-Evolved Population Statistics}},
  journal = {Journal of Chemical Theory and Computation},
  year = {2026},
  volume = {22},
  pages = {4315--4328},
  doi = {10.1021/acs.jctc.5c01994},
  number = {9},
}

@article{Bertin2024Rotations,
  author = {Bertin, A and Kiefer, L and Becker, P and Bohat{\'y}, L and Braden, M},
  title = {{Rotational phase transitions in antifluorite-type osmate and iridate compounds}},
  journal = {Journal of Physics: Condensed Matter},
  year = {2024},
  volume = {36},
  pages = {245402},
  doi = {10.1088/1361-648X/ad2fef},
  number = {24},
}

@article{Duriez2026BandGaps,
  author = {Duriez, Alan and Carvalho, Pamela C. and Barroca, Marco Antonio and Zipoli, Federico and Jaderberg, Ben and Neumann Barros Ferreira, Rodrigo and Sharma, Kunal and Mezzacapo, Antonio and Wunsch, Benjamin and Steiner, Mathias},
  title = {{Computing band gaps of periodic materials via sample-based quantum diagonalization}},
  journal = {npj Computational Materials},
  year = {2026},
  volume = {12},
  pages = {271},
  doi = {10.1038/s41524-026-02059-0},
  number = {1},
}

@article{Lang2025SpinICE,
  author = {Lang, Lucas and Chilkuri, Vijay Gopal and Neese, Frank},
  title = {{Treating Spin--Orbit Coupling and Spin--Spin Coupling in the Framework of the Iterative Configuration Expansion Selected CI}},
  journal = {Journal of Chemical Theory and Computation},
  year = {2025},
  volume = {21},
  pages = {6482--6504},
  doi = {10.1021/acs.jctc.5c00463},
  number = {13},
}

@article{ZimmermannMertins1995,
  author = {Zimmermann, S. and Mertins, U.},
  title = {{Variational Bounds to Eigenvalues of Self-Adjoint Eigenvalue Problems with Arbitrary Spectrum}},
  journal = {Zeitschrift f{\"u}r Analysis und ihre Anwendungen},
  year = {1995},
  volume = {14},
  pages = {327--345},
  doi = {10.4171/ZAA/677},
  number = {2},
}

@article{Ireland2022Lower,
  author = {Ireland, Robbie T. and Jeszenszki, Peter and M{\'a}tyus, Edit and Martinazzo, Rocco and Ronto, Miklos and Pollak, Eli},
  title = {{Lower Bounds for Nonrelativistic Atomic Energies}},
  journal = {ACS Physical Chemistry Au},
  year = {2022},
  volume = {2},
  pages = {23--37},
  doi = {10.1021/acsphyschemau.1c00018},
  number = {1},
}

@article{Khan2021IrBr,
  author = {Khan, Nazir and Prishchenko, Danil and Upton, Mary H. and Mazurenko, Vladimir G. and Tsirlin, Alexander A.},
  title = {{Towards cubic symmetry for {Ir$^{4+}$}: Structure and magnetism of the antifluorite {K$_2$IrBr$_6$}}},
  journal = {Physical Review B},
  year = {2021},
  volume = {103},
  pages = {125158},
  doi = {10.1103/PhysRevB.103.125158},
  number = {12},
}

@article{Khan2019IrCl,
  author = {Khan, Nazir and Prishchenko, Danil and Skourski, Yurii and Mazurenko, Vladimir G. and Tsirlin, Alexander A.},
  title = {{Cubic symmetry and magnetic frustration on the fcc spin lattice in {K$_2$IrCl$_6$}}},
  journal = {Physical Review B},
  year = {2019},
  volume = {99},
  pages = {144425},
  doi = {10.1103/PhysRevB.99.144425},
  number = {14},
}

@article{JackeliKhaliullin2009,
  author = {Jackeli, G. and Khaliullin, G.},
  title = {{Mott Insulators in the Strong Spin-Orbit Coupling Limit: From Heisenberg to a Quantum Compass and Kitaev Models}},
  journal = {Physical Review Letters},
  year = {2009},
  volume = {102},
  pages = {017205},
  doi = {10.1103/PhysRevLett.102.017205},
  number = {1},
}

@article{Kim2008Sr2IrO4,
  author = {Kim, B. J. and Jin, Hosub and Moon, S. J. and Kim, J.-Y. and Park, B.-G. and Leem, C. S. and Yu, Jaejun and Noh, T. W. and Kim, C. and Oh, S.-J. and Park, J.-H. and Durairaj, V. and Cao, G. and Rotenberg, E.},
  title = {{Novel $J_{\rm eff}=1/2$ {Mott} State Induced by Relativistic Spin-Orbit Coupling in {Sr$_2$IrO$_4$}}},
  journal = {Physical Review Letters},
  year = {2008},
  volume = {101},
  pages = {076402},
  doi = {10.1103/PhysRevLett.101.076402},
  number = {7},
}

@article{Ament2011,
  author = {Ament, Luuk J. P. and van Veenendaal, Michel and Devereaux, Thomas P. and Hill, John P. and van den Brink, Jeroen},
  title = {{Resonant inelastic x-ray scattering studies of elementary excitations}},
  journal = {Reviews of Modern Physics},
  year = {2011},
  volume = {83},
  pages = {705--767},
  doi = {10.1103/RevModPhys.83.705},
  number = {2},
}

@article{Holmes2017Excited,
  author = {Holmes, Adam A. and Umrigar, C. J. and Sharma, Sandeep},
  title = {{Excited states using semistochastic heat-bath configuration interaction}},
  journal = {The Journal of Chemical Physics},
  year = {2017},
  volume = {147},
  pages = {164111},
  doi = {10.1063/1.4998614},
  number = {16},
}

@article{Loos2018,
  author = {Loos, Pierre-Fran{\c c}ois and Scemama, Anthony and Blondel, Aymeric and Garniron, Yann and Caffarel, Michel and Jacquemin, Denis},
  title = {{A Mountaineering Strategy to Excited States: Highly Accurate Reference Energies and Benchmarks}},
  journal = {Journal of Chemical Theory and Computation},
  year = {2018},
  volume = {14},
  pages = {4360--4379},
  doi = {10.1021/acs.jctc.8b00406},
  number = {8},
}

@article{Tubman2016,
  author = {Tubman, Norm M. and Lee, Joonho and Takeshita, Tyler Y. and Head-Gordon, Martin and Whaley, K. Birgitta},
  title = {{A deterministic alternative to the full configuration interaction quantum Monte Carlo method}},
  journal = {The Journal of Chemical Physics},
  year = {2016},
  volume = {145},
  pages = {044112},
  doi = {10.1063/1.4955109},
  number = {4},
}

@article{Garniron2019,
  author = {Garniron, Yann and Applencourt, Thomas and Gasperich, Kevin and Benali, Anouar and Fert{\'e}, Anthony and Paquier, Julien and Pradines, Barth{\'e}l{\'e}my and Assaraf, Roland and Reinhardt, Peter and Toulouse, Julien and Barbaresco, Pierrette and Renon, Nicolas and David, Gr{\'e}goire and Malrieu, Jean-Paul and V{\'e}ril, Micka{\"e}l and Caffarel, Michel and Loos, Pierre-Fran{\c c}ois and Giner, Emmanuel and Scemama, Anthony},
  title = {{{Quantum Package} 2.0: An open-source determinant-driven suite of programs}},
  journal = {Journal of Chemical Theory and Computation},
  year = {2019},
  volume = {15},
  pages = {3591--3609},
  doi = {10.1021/acs.jctc.9b00176},
  number = {6},
}

@article{Finley1998,
  author = {Finley, James and Malmqvist, Per-{\AA}ke and Roos, Bj{\"o}rn O. and Serrano-Andr{\'e}s, Luis},
  title = {{The multi-state {CASPT2} method}},
  journal = {Chemical Physics Letters},
  year = {1998},
  volume = {288},
  pages = {299--306},
  doi = {10.1016/S0009-2614(98)00252-8},
  number = {2-4},
}

@article{Shiozaki2011,
  author = {Shiozaki, Toru and Gy{\H o}rffy, Werner and Celani, Paolo and Werner, Hans-Joachim},
  title = {{Communication: Extended multi-state complete active space second-order perturbation theory: Energy and nuclear gradients}},
  journal = {The Journal of Chemical Physics},
  year = {2011},
  volume = {135},
  pages = {081106},
  doi = {10.1063/1.3633329},
  number = {8},
}

@article{Granovsky2011,
  author = {Granovsky, Alexander A.},
  title = {{Extended multi-configuration quasi-degenerate perturbation theory: The new approach to multi-state multi-reference perturbation theory}},
  journal = {The Journal of Chemical Physics},
  year = {2011},
  volume = {134},
  pages = {214113},
  doi = {10.1063/1.3596699},
  number = {21},
}

@article{Ghigo2004,
  author = {Ghigo, Giovanni and Roos, Bj{\"o}rn O. and Malmqvist, Per-{\AA}ke},
  title = {{A modified definition of the zeroth-order Hamiltonian in multiconfigurational perturbation theory (CASPT$_{2}$)}},
  journal = {Chemical Physics Letters},
  year = {2004},
  volume = {396},
  pages = {142--149},
  doi = {10.1016/j.cplett.2004.08.032},
  number = {1-3},
}

@article{Lowdin1962,
  author = {L{\"o}wdin, Per-Olov},
  title = {{Studies in Perturbation Theory. IV. Solution of Eigenvalue Problem by Projection Operator Formalism}},
  journal = {Journal of Mathematical Physics},
  year = {1962},
  volume = {3},
  pages = {969--982},
  doi = {10.1063/1.1724312},
  number = {5},
}

@article{Temple1928,
  author = {Temple, George},
  title = {{The theory of Rayleigh's principle as applied to continuous systems}},
  journal = {Proceedings of the Royal Society of London. Series A, Containing Papers of a Mathematical and Physical Character},
  year = {1928},
  volume = {119},
  pages = {276--293},
  doi = {10.1098/rspa.1928.0098},
  number = {782},
}

@article{Kato1949,
  author = {Kato, Tosio},
  title = {{On the Upper and Lower Bounds of Eigenvalues}},
  journal = {Journal of the Physical Society of Japan},
  year = {1949},
  volume = {4},
  pages = {334--339},
  doi = {10.1143/JPSJ.4.334},
  number = {4-6},
}

@book{Parlett1998,
  publisher = {SIAM},
  address = {Philadelphia},
  author = {Parlett, Beresford N.},
  title = {{The Symmetric Eigenvalue Problem}},
  year = {1998},
  doi = {10.1137/1.9781611971163},
}

@article{BunchKaufman1977,
  author = {Bunch, James R. and Kaufman, Linda},
  title = {{Some stable methods for calculating inertia and solving symmetric linear systems}},
  journal = {Mathematics of Computation},
  year = {1977},
  volume = {31},
  pages = {163--179},
  doi = {10.1090/S0025-5718-1977-0428694-0},
  number = {137},
}

@book{Higham2002,
  publisher = {SIAM},
  address = {Philadelphia, 2nd edn},
  author = {Higham, Nicholas J.},
  title = {{Accuracy and Stability of Numerical Algorithms}},
  year = {2002},
  doi = {10.1137/1.9780898718027},
}

@article{DavisKahan1970,
  author = {Davis, Chandler and Kahan, W. M.},
  title = {{The Rotation of Eigenvectors by a Perturbation. III}},
  journal = {SIAM Journal on Numerical Analysis},
  year = {1970},
  volume = {7},
  pages = {1--46},
  doi = {10.1137/0707001},
  number = {1},
}

@article{BjorckGolub1973,
  author = {Bj{\"o}rck, {\.A}ke and Golub, Gene H.},
  title = {{Numerical methods for computing angles between linear subspaces}},
  journal = {Mathematics of Computation},
  year = {1973},
  volume = {27},
  pages = {579--594},
  doi = {10.1090/S0025-5718-1973-0348991-3},
  number = {123},
}

@article{Plotnikova2016,
  author = {Plotnikova, Ekaterina M. and Daghofer, Maria and van den Brink, Jeroen and Wohlfeld, Krzysztof},
  title = {{Jahn-Teller Effect in Systems with Strong On-Site Spin-Orbit Coupling}},
  journal = {Physical Review Letters},
  year = {2016},
  volume = {116},
  pages = {106401},
  doi = {10.1103/PhysRevLett.116.106401},
  number = {10},
}

@article{Sternheimer1954,
  author = {Sternheimer, R. M.},
  title = {{Electronic Polarizabilities of Ions from the Hartree-Fock Wave Functions}},
  journal = {Physical Review},
  year = {1954},
  volume = {96},
  pages = {951--968},
  doi = {10.1103/PhysRev.96.951},
  number = {4},
}

@article{JordanWigner1928,
  author = {Jordan, P. and Wigner, E.},
  title = {{{\"U}ber das {P}aulische {\"A}quivalenzverbot}},
  journal = {Zeitschrift f{\"u}r Physik},
  year = {1928},
  volume = {47},
  pages = {631--651},
  doi = {10.1007/BF01331938},
  number = {9-10},
}

@article{Wilson1927,
  author = {Wilson, Edwin B.},
  title = {{Probable Inference, the Law of Succession, and Statistical Inference}},
  journal = {Journal of the American Statistical Association},
  year = {1927},
  volume = {22},
  pages = {209--212},
  doi = {10.1080/01621459.1927.10502953},
  number = {158},
}

@article{Javadi2024Qiskit,
  author = {Javadi-Abhari, Ali and Treinish, Matthew and Krsulich, Kevin and Wood, Christopher J. and Lishman, Jake and Gacon, Julien and Martiel, Simon and Nation, Paul D. and Bishop, Lev S. and Cross, Andrew W. and Johnson, Blake R. and Gambetta, Jay M.},
  title = {{Quantum computing with {Qiskit}}},
  journal = {arXiv:2405.08810},
  year = {2024},
  doi = {10.48550/arXiv.2405.08810},
}

@article{Kim2023Utility,
  author = {Kim, Youngseok and Eddins, Andrew and Anand, Sajant and Wei, Ken Xuan and van den Berg, Ewout and Rosenblatt, Sami and Nayfeh, Hasan and Wu, Yantao and Zaletel, Michael and Temme, Kristan and Kandala, Abhinav},
  title = {{Evidence for the utility of quantum computing before fault tolerance}},
  journal = {Nature},
  year = {2023},
  volume = {618},
  pages = {500--505},
  doi = {10.1038/s41586-023-06096-3},
  number = {7965},
}

@article{Mathias1998,
  author = {Mathias, Roy},
  title = {{Quadratic Residual Bounds for the Hermitian Eigenvalue Problem}},
  journal = {SIAM Journal on Matrix Analysis and Applications},
  year = {1998},
  volume = {19},
  pages = {541--550},
  doi = {10.1137/S0895479896310536},
  number = {2},
}

@unpublished{YildirimMaterial1,
  author = {Y{\i}ld{\i}r{\i}m, Y{\"u}cel},
  title = {Crystal-controlled fine structure of spin-orbit excitons in {LiIrF$_6$} and {CsIrF$_6$}},
  note = {Unpublished manuscript},
  year = {2026}
}

@unpublished{YildirimMaterial2,
  author = {Y{\i}ld{\i}r{\i}m, Y{\"u}cel},
  title = {Symmetry and observable validation of correlated spin--orbit multiplets},
  note = {Unpublished manuscript},
  year = {2026}
}

@unpublished{YildirimQuantumDynamics2026,
  author = {Y{\i}ld{\i}r{\i}m, Y{\"u}cel and Polat, {\"O}zg{\"u}r and {\c S}en, Cengiz},
  title = {Phase-resolved spin--orbit exciton transfer with dressed quantum encodings},
  note = {Unpublished manuscript},
  year = {2026}
}

@misc{Yildirim2026PaperBData,
  author = {Y{\i}ld{\i}r{\i}m, Y{\"u}cel},
  title = {Data and code for: Which errors matter: recovering and certifying spin-orbit multiplets from quantum-selected spaces},
  howpublished = {Zenodo},
  year = {2026},
  note = {Version 1.0.2; private unpublished draft; DOI reserved},
  doi = {10.5281/zenodo.23973884},
  url = {https://doi.org/10.5281/zenodo.23973884}
}

@misc{GaberleJattana2026,
 author={Gaberle, Cedric and Jattana, Manpreet Singh},
 title={A Critical Assessment of the Sample-Based Quantum Diagonalization for Heisenberg and Hubbard Models},
 year={2026}, howpublished={arXiv:2605.02494}, note={Preprint},
 doi={10.48550/arXiv.2605.02494}, url={https://arxiv.org/abs/2605.02494}
}

@misc{vanRossum2026,
 author={van Rossum, Connor and Cohn, Jeffery and Shrapnel, Sally and Gupta, Riddhi},
 title={Improved quantum sampling methods for molecular simulations},
 year={2026}, howpublished={arXiv:2608.11569}, note={Preprint},
 doi={10.48550/arXiv.2608.11569}, url={https://arxiv.org/abs/2608.11569}
}
\end{document}